\documentclass[11pt,a4paper]{article}
\ifdefined\pdfinfoomitdate\pdfinfoomitdate=1\fi

\usepackage[T1]{fontenc}
\usepackage{lmodern}
\usepackage{amsmath,amsthm,mathtools}
\usepackage{amssymb}
\usepackage[margin=25mm,top=26mm,bottom=27mm]{geometry}
\usepackage{microtype,booktabs,array,enumitem}
\usepackage{cite}
\usepackage{tikz}
\usetikzlibrary{arrows.meta,calc}
\usepackage{pgfplots}
\pgfplotsset{compat=1.17}
\definecolor{ink}{HTML}{152C40}
\definecolor{accent}{HTML}{006457}
\definecolor{ochre}{HTML}{A54B23}
\usepackage[hyperfootnotes=false,hidelinks,bookmarksnumbered=true,pdfdisplaydoctitle=true]{hyperref}
\usepackage{bookmark}
\ifdefined\pdfglyphtounicode
  \pdfglyphtounicode{summationtext}{2211}
  \pdfglyphtounicode{summationdisplay}{2211}
  \pdfglyphtounicode{producttext}{220F}
  \pdfglyphtounicode{productdisplay}{220F}
  \pdfglyphtounicode{circleplustext}{2A01}
  \pdfglyphtounicode{circleplusdisplay}{2A01}
  \pdfglyphtounicode{circlemultiplytext}{2A02}
  \pdfglyphtounicode{circlemultiplydisplay}{2A02}
  \pdfglyphtounicode{uniontext}{22C3}
  \pdfglyphtounicode{uniondisplay}{22C3}
  \pdfglyphtounicode{intersectiontext}{22C2}
  \pdfglyphtounicode{intersectiondisplay}{22C2}
  \pdfglyphtounicode{integraltext}{222B}
  \pdfglyphtounicode{integraldisplay}{222B}
  \pdfglyphtounicode{parenleftbig}{0028}
  \pdfglyphtounicode{parenleftBig}{0028}
  \pdfglyphtounicode{parenleftbigg}{0028}
  \pdfglyphtounicode{parenleftBigg}{0028}
  \pdfglyphtounicode{parenrightbig}{0029}
  \pdfglyphtounicode{parenrightBig}{0029}
  \pdfglyphtounicode{parenrightbigg}{0029}
  \pdfglyphtounicode{parenrightBigg}{0029}
  \pdfglyphtounicode{bracketleftbig}{005B}
  \pdfglyphtounicode{bracketleftBig}{005B}
  \pdfglyphtounicode{bracketleftbigg}{005B}
  \pdfglyphtounicode{bracketleftBigg}{005B}
  \pdfglyphtounicode{bracketrightbig}{005D}
  \pdfglyphtounicode{bracketrightBig}{005D}
  \pdfglyphtounicode{bracketrightbigg}{005D}
  \pdfglyphtounicode{bracketrightBigg}{005D}
  \pdfglyphtounicode{braceleftbig}{007B}
  \pdfglyphtounicode{braceleftBig}{007B}
  \pdfglyphtounicode{braceleftbigg}{007B}
  \pdfglyphtounicode{braceleftBigg}{007B}
  \pdfglyphtounicode{bracerightbig}{007D}
  \pdfglyphtounicode{bracerightBig}{007D}
  \pdfglyphtounicode{bracerightbigg}{007D}
  \pdfglyphtounicode{bracerightBigg}{007D}
  \pdfglyphtounicode{floorleftbig}{230A}
  \pdfglyphtounicode{floorleftBig}{230A}
  \pdfglyphtounicode{floorleftbigg}{230A}
  \pdfglyphtounicode{floorleftBigg}{230A}
  \pdfglyphtounicode{floorrightbig}{230B}
  \pdfglyphtounicode{floorrightBig}{230B}
  \pdfglyphtounicode{floorrightbigg}{230B}
  \pdfglyphtounicode{floorrightBigg}{230B}
  \pdfglyphtounicode{radicalbig}{221A}
  \pdfglyphtounicode{radicalBig}{221A}
  \pdfglyphtounicode{radicalbigg}{221A}
  \pdfglyphtounicode{radicalBigg}{221A}
  \pdfglyphtounicode{parenlefttp}{239B}
  \pdfglyphtounicode{parenleftex}{239C}
  \pdfglyphtounicode{parenleftbt}{239D}
  \pdfglyphtounicode{parenrighttp}{239E}
  \pdfglyphtounicode{parenrightex}{239F}
  \pdfglyphtounicode{parenrightbt}{23A0}
  \pdfglyphtounicode{bracketlefttp}{23A1}
  \pdfglyphtounicode{bracketleftex}{23A2}
  \pdfglyphtounicode{bracketleftbt}{23A3}
  \pdfglyphtounicode{bracketrighttp}{23A4}
  \pdfglyphtounicode{bracketrightex}{23A5}
  \pdfglyphtounicode{bracketrightbt}{23A6}
  \pdfglyphtounicode{bracelefttp}{23A7}
  \pdfglyphtounicode{braceleftmid}{23A8}
  \pdfglyphtounicode{braceleftbt}{23A9}
  \pdfglyphtounicode{bracerighttp}{23AB}
  \pdfglyphtounicode{bracerightmid}{23AC}
  \pdfglyphtounicode{bracerightbt}{23AD}
  \pdfglyphtounicode{braceex}{23AA}
  \pdfglyphtounicode{hatwide}{0302}
  \pdfglyphtounicode{tildewide}{0303}
  \pdfglyphtounicode{vextenddouble}{2016}
  \pdfglyphtounicode{mapsto}{007C}
\fi
\def\FirstAuthor{Yang-Guang Yang}
\def\ArticleORCID{0000-0001-9236-7544}
\def\ArticleEmail{yangyangguang1991@gmail.com}
\def\SecondAuthor{Chen Qian}
\def\SecondEmail{qianchen@baqis.ac.cn}
\def\SecondAffiliation{Beijing Academy of Quantum Information Sciences, Beijing 100193, China}
\def\MetadataAuthors{\FirstAuthor\space and \SecondAuthor}

\def\TitleText{Generation of Bell facets and exact quantum bounds}
\hypersetup{pdftitle={\TitleText},pdfauthor={\MetadataAuthors},pdfsubject={Bell inequalities, local polytopes, and quantum correlations},
pdfkeywords={Bell inequalities, polyhedral combinatorics, secondary fans, quantum nonlocality, undecidability}}
\numberwithin{equation}{section}
\newtheorem{thm}{Theorem}[section]
\newtheorem{prop}[thm]{Proposition}
\newtheorem{lem}[thm]{Lemma}
\newtheorem{cor}[thm]{Corollary}
\theoremstyle{definition}

\newtheorem{ex}[thm]{Example}

\newcommand{\R}{\mathbb R}
\newcommand{\Z}{\mathbb Z}
\newcommand{\Ftwo}{\mathbb F_2}
\newcommand{\one}{\mathbf 1}
\newcommand{\pr}{\mathbb P}
\newcommand{\E}{\mathbb E}
\newcommand{\cP}{\mathcal P}

\newcommand{\cR}{\mathcal R}
\newcommand{\cS}{\mathcal S}
\newcommand{\Id}{I}
\newcommand{\ket}[1]{\lvert #1\rangle}
\newcommand{\bra}[1]{\langle #1\rvert}
\newcommand{\av}[1]{\langle #1\rangle}
\newcommand{\dd}{\mathrm d}
\newcommand{\ii}{\mathrm i}
\newcommand{\RR}{\operatorname{Re}}

\DeclareMathOperator{\rank}{rank}
\DeclareMathOperator{\col}{col}
\DeclareMathOperator{\Span}{span}
\DeclareMathOperator{\conv}{conv}
\DeclareMathOperator{\supp}{supp}
\DeclareMathOperator{\Tr}{Tr}
\DeclareMathOperator{\ran}{ran}

\DeclareMathOperator{\sgn}{sgn}
\newcommand{\ax}[1]{\href{https://arxiv.org/abs/#1}{arXiv:#1}}
\newcommand{\sect}[1]{Section~\ref{#1}}
\newcommand{\app}[1]{Appendix~\ref{#1}}
\newcommand{\Th}[1]{Theorem~\ref{#1}}
\newcommand{\Lem}[1]{Lemma~\ref{#1}}
\setlist{leftmargin=*,topsep=4pt,itemsep=2pt,parsep=0pt}
\title{\TitleText}
\author{%
  \href{https://orcid.org/\ArticleORCID}{\FirstAuthor}%
  \thanks{\href{mailto:\ArticleEmail}{\texttt{\ArticleEmail}}}%
  \quad and\quad
  \SecondAuthor\textsuperscript{1,}\setcounter{footnote}{6}%
  \thanks{\href{mailto:\SecondEmail}{\texttt{\SecondEmail}}}\\[4pt]
  \small\textsuperscript{1}\,\SecondAffiliation}
\date{}
\begin{document}
\pdfbookmark[1]{Title and abstract}{front}
\maketitle
\begin{abstract}
\noindent
We study how a facet of a local Bell polytope can be obtained from another facet by deterministic substitutions at one party. With the other measurement scenarios fixed, we prove that every reduced facet with at least two active settings at that party can be obtained from a positive circuit of a secondary fan through a sequence of facets. The tight responses of the target determine a polytope whose vertices parametrize all its circuit sources. If $s$ fixed responses have no tight completion, this polytope has dimension at least $s$. We characterize uniqueness and give an example with more than $5\times10^{15}$ inequivalent sources. We also prove a sharp bound on the number of settings for separate fixed parties and characterize the Collins--Gisin family by maximality under outcome extension. For bipartite experiments in which one party has two measurements with $2$ and $v$ outcomes, every nontrivial facet admits a two-qubit violation. For Pironio's $n$-outcome family, we determine the quantum boundary at fixed marginal. The maximal violation in the commuting-operator model is $(n-1)/(n+2\sqrt{n(n-1)})$ and is attained in local dimension $n$. Requiring equality for several expressions with shared measurements leads to an undecidable saturation problem. Finally, we classify the four-party two-valued scores whose quantum violation disappears when any party is fixed.
\end{abstract}
\begingroup
\small\setlength{\parskip}{0pt}
\makeatletter
\renewcommand*\l@section{\@dottedtocline{1}{0pt}{2.25em}}
\makeatother
\setlength{\baselineskip}{13.6pt}
\pdfbookmark[1]{Contents}{contents}
\tableofcontents
\endgroup
\clearpage
\section{Introduction}\label{intro}

\subsection{From joint probabilities to facets}

Bell's argument for the spin singlet used perfect anticorrelation at equal measurement directions to constrain the correlations allowed by a local hidden-variable model \cite{bell1964}. Clauser, Horne, Shimony and Holt (CHSH) obtained a bound involving two settings at each site without the assumption of perfect anticorrelation \cite{chsh1969}. Clauser and Horne subsequently expressed a locality constraint directly in terms of single and joint detection probabilities \cite{CH}. With $P_{ij}=P(11\mid ij)$ and one-party probabilities $P_i^A,P_j^B$ for outcome $1$, one form of their inequality is
\[
 P_{11}+P_{12}+P_{21}-P_{22}-P_1^A-P_1^B\le0 .
\]
For binary outcomes coded by $\pm1$ and consistent marginals the correlators satisfy $E_{ij}=4P_{ij}-2P_i^A-2P_j^B+1$. Thus four times the left side is $E_{11}+E_{12}+E_{21}-E_{22}-2$. The cancellation of the one-party terms in this expression is special. We retain all marginals throughout.

In a finite experiment, a local model is equivalent to a joint distribution of predetermined answers to all the settings. The observable marginals of such distributions form a polytope, the convex hull of the deterministic behaviours \cite{froissart,review}. Froissart used this description to derive Bell inequalities, including a three-setting inequality now known as $I_{3322}$ \cite[preprint, Eq.~(21)]{froissart}. For two binary settings at each site, Fine established the converse implication \cite{fine}. With consistent marginals and nonnegative probabilities, the relabelled CHSH bounds suffice for a joint distribution to exist. In geometric terms, positivity and CHSH exhaust the facets.

Werner's classification problem asks for all the Bell inequalities defining facets of local polytopes \cite{oqp1}. Already $I_{3322}$ illustrates the distinction between enumerating facets of one polytope and recognizing a family across scenarios. Pitowsky and Svozil \cite{pitowsky} and \'{S}liwa \cite{sliwa} studied the small binary scenarios by enumeration and symmetry. Collins and Gisin \cite{collins} placed $I_{3322}$ in a sequence $I_{nn22}$, and Avis and Ito \cite{avis} proved facetness for the entire sequence. In \sect{binary} we give an intrinsic characterization. Among binary bipartite facets with at least two active settings on each side, the members of this sequence are precisely those for which neither party can acquire a distinct new outcome while preserving the old scores, the local bound and facetness.

\subsection{Changing the measurement scenario}

Suppose that Alice has three binary measurements. Her eight deterministic responses are the vertices of a cube. Prescribing the three one-setting marginals and the normalization of a joint distribution leaves at most four degrees of freedom. Applying Helly's theorem to the sets of distributions compatible with Bob's individual measurements gives Zhang's five-setting bound \cite{zhang}. This argument limits the number of relevant settings, but gives no description of the different ways in which one inequality can produce another.

Pironio's lifting theorems \cite{lift} describe the addition of unused settings and duplicate outcomes. Such operations also enter classifications of Bell expressions \cite{rosset,localmaps} and the study of noncontextuality inequalities \cite{liftctx}. We call a facet \emph{reduced} after deleting unused settings and identifying outcomes with identical scores. Even a reduced facet may admit a further extension. For instance, one may replace a measurement by two active measurements, prescribing the old score whenever their answers agree. The existence of a facet with these diagonal values depends on the ties among the minimizing answers of the original inequality.

To see the role of ties, fix the deterministic responses of all parties except Bob. The slack is a constant plus a sum of functions of Bob's individual answers. Its minimizers therefore form a Cartesian product. When the minimum is zero, each tie imposes a linear relation on every functional vanishing on the tight face. In \sect{split} we use these relations to compute the codimension of that face and to describe the extensions of a measurement by the vertices of an auxiliary polytope. The same description gives a criterion for finiteness up to reduction when the number of parties may vary.

For fixed scenarios at the other sites, Zhang \cite[Theorem~2 and its proof]{zfinite} obtained a finite generating list by completing nonnegative lifts. The proof also gives an enumeration by minimal positive dependencies followed by regrouping. In the language of regular subdivisions \cite{herrmann,hjsplit}, the directions involved are the rays of the secondary fan of the fixed response configuration. For three binary measurements on the fixed side, \texttt{7fff-zip} \cite{zip41} enumerated $41$ reduced classes with at least two active settings at the other site. The enumerations of \texttt{7fff-zip} and \texttt{rongou} \cite{rongou} both give $15$ orbits of positive circuits. The latter uses the full cube even when some fixed responses admit no tight completion.

\subsection{The inverse problem}

A positive circuit determines a facet, which we call a \emph{circuit source}. When two measurements are grouped, the new supporting planes may be computed from the sum of their heights. A deterministic substitution imposes an additional requirement. Each new answer must select a pair of existing answers. The distinction is visible even for $I_{3322}$. Grouping two settings gives the heights of a facet with one binary and one ternary measurement, but no choice of the corresponding answers recovers its scores (\sect{cubecomplete}).

Our first main result is that every reduced facet with at least two active settings at the variable site can be reached by deterministic substitutions from a circuit source, with a facet at every intermediate step (\Th{generation}). The converse problem is to recover \emph{all} possible sources of a prescribed facet. We show that the tight deterministic responses of the target determine a face of a polytope of positive dependencies. The vertices of this face are precisely its circuit sources (\Th{anc}). A missing tight completion contributes at least one dimension to the face. If there are no missing completions, the face is projectively a product, with a factor for each measurement (\Th{productface}).

With the three-cube labels fixed, $40$ of the $41$ classes above have a unique source. The remaining class, $I_{3422}^{\,2}$, has four. The scarcity of sources in this example does not persist for larger cubes. Techniques for obtaining facets include triangular elimination \cite{triangular}, elimination of variables \cite{budroni}, polytope slices \cite{jesus}, nonsignalling distributions \cite{cope}, polyhedral sampling \cite{sampling}, optimization of quantum violations \cite{optfacet} and outcome equalities \cite{outcomeequalities}. For a facet from Staufenbiel's catalogue \cite{sampling}, with four binary measurements opposite five, we prove that more than $5\times10^{15}$ physically inequivalent sources occur. We determine the exact loss in passing from labelled sources to physical classes without evaluating the total number of sources. This separation rests on the geometry of the intersections of the source face with its relabelled copies.

The number of active measurements obeys a sharp bound of a different kind. Let $N$ be the number of joint deterministic responses of the fixed parties and $D$ the rank of their homogeneous evaluation matrix. In the bipartite case, Pironio's common-distribution construction \cite{pir} and Helly's theorem yield the bound $N-D+1$ \cite{zhang,sr}. Zambrini Cruzeiro and Gisin proved sharpness for facets and nonsignalling behaviours in the uniform bipartite case \cite{cgcut}. Quantum constructions in that setting are given in \cite{hecut,brox,delfin,nasser,levin2026comment,mksharp}. In \sect{cap} we establish sharpness for arbitrary finite outcome alphabets at one or more fixed sites, each with at least two nontrivial measurements. The fixed parties remain separate laboratories. Our quantum example lies in the relative interior of the smaller local polytope after any single setting deletion or merger of two outcomes at any site.

\subsection{Quantum violation and equality}

CHSH has local bound $2$ and quantum bound $2\sqrt2$ \cite{tsirelson}. Gill asked whether every proper facet has a quantum violation \cite[part~B]{oqp26}. For bipartite correlation inequalities, the study of games without a quantum advantage \cite{gamenov} led to a positive answer for nontrivial facets \cite{xor}. For full probabilities, every proper bipartite facet is violated by almost-quantum correlations \cite{almost}. Explicit two-qubit violations are known for several finite lists \cite{tkmt,omar23,omar34}. Pironio proved that, up to liftings and relabellings, CHSH is the only nontrivial facet when one party has two binary measurements \cite[Theorem~1]{pir}. We allow that party's second measurement to have $v$ outcomes. A threshold representation of the coefficients and a rank criterion then give a two-qubit violation for every nontrivial facet in this class (Sections~\ref{threshold} and~\ref{circuits}).

The dimension required to attain the maximum can grow even when two qubits suffice for a violation. Pironio's $n$-outcome family \cite[Theorem~4]{pir} includes a three-outcome dimension witness \cite{brunner2008dim,npa2008,nv2015,nfas}. For arbitrary $n$, Z.~He \cite[Theorem~1]{hegram} gave a simplex strategy and proved its optimality under a spectral balance condition. We determine the entire upper boundary at fixed marginal in the commuting-operator model, without a spectral assumption (\sect{trade}). The boundary is attained in local dimension $n$. For $n\ge3$ every pure spatial strategy attaining an interior point of this boundary has Schmidt rank at least $n$.

If several expressions share measurements, the equality conditions must hold on a common state. At a particular marginal the sum of the rows is the intermediate-state expression of Bechmann-Pasquinucci and Gisin \cite{bgshort,bglong}. Equality yields the compression relations for mutually unbiased measurements \cite{tavakoli,mum}. We prescribe overlaps between rows so that simultaneous equality is equivalent to a quantum three-colouring condition. Harris's results \cite{harris} then imply undecidability for explicit families of facets (\sect{cover}). The construction distinguishes attainment from equality of a supremum.

For three or more parties, even nontrivial facets may have no quantum violation \cite{gyni,upbfirst,upb}. We conclude with scores taking only two deterministic values. Full correlations with two binary settings per site have a complete description \cite{ww,zb}. We allow marginals of every order. If a quantum violation disappears upon fixing any party, the number of parties is a power of two and determines both quantum endpoints. For four parties there are precisely two reduced orbits. Their quantum endpoints coincide, but their restrictions to three parties distinguish them under nonsignalling tests (\sect{two}).

\section[The tight face and setting extensions]{The tight face and extensions of a setting}\label{split}

A facet inequality is determined up to positive scale by its tight deterministic responses. To compute the rank of these responses, it suffices to retain their projection onto the fixed parties and the ties among the answers at the remaining site. The same rank formula controls the numbers of settings and outcomes.
\subsection{Coordinates and conventions}

We use the full local polytope in marginal coordinates \cite{CH,review,pir}. The numbers of parties, settings and outcomes are finite. We discard settings with a single possible outcome and omit any party left with no settings. A \emph{setting} specifies a measurement and an \emph{answer} specifies one of its outcomes. A \emph{word} assigns an answer to every setting of a party, including settings that will not be measured together. A joint word is a tuple of local words. An admissible function of the words is a linear combination of a constant and products of answer indicators with at most one indicator from each party. Each product denotes a joint probability after taking expectations. We identify functions that agree on all words. We allow a positive change of scale and permutations of parties, settings and outcomes compatible with their alphabets.

Fix a party $B$ and write $X$ for all joint words of the remaining parties. For their setting sizes $q_{is}$ put
\begin{equation}\label{ND}
 N=|X|=\prod_{i,s}q_{is},\qquad
 D=\prod_i\left(1+\sum_s(q_{is}-1)\right).
\end{equation}
Choose a reference outcome $0$ at each setting. Evaluate all products of nonreference indicators, including the empty product. Write $\phi_x$ for the resulting row, $\Phi$ for the matrix of these rows and $V=\col\Phi\subseteq\R^X$. Each party's all-reference word and single changes give an invertible evaluation matrix. Tensoring these matrices proves $\rank\Phi=D$. It also proves that the deterministic points affinely span the normalization and nonsignalling space in these coordinates, since reference probabilities follow by summation. The rows are exposed points, as witnessed by the number of agreements with the chosen word.

We write an inequality as $F\ge0$ and call $F$ its \emph{slack}. Validity means nonnegativity on every joint word. A valid nonzero slack determines a facet exactly when the space of admissible functions vanishing on all its zeros has dimension one. Indeed this is the annihilator of the homogeneous tight rows. We write $\nu(F)$ for this dimension. Equivalently the slack spans an extreme ray of the cone of nonnegative admissible functions. Every such ray has a primitive integral representative by the integer evaluation matrix.

A setting is \emph{active} if changing its answer can change the score. Two outcomes at the same setting are equivalent if their substitution for one another never changes the score. Following the reduction of Bell expressions in \cite{rosset,localmaps}, we delete inactive settings and identify equivalent outcomes. Choosing one representative in each class leaves every distinction between the other answers intact. The order of reduction therefore does not matter. Reduction preserves extremality, since a nontrivial decomposition on the reduced words would pull back to one on the original words. For a facet, a party with a single active setting contributes an indicator of a single outcome times a facet of the remaining parties. This follows from the direct product of cones indexed by that outcome. With no active setting at a nontrivial party, multiplication by its answer indicators would split the slack into nonproportional nonnegative summands. To start the recursion, the empty product has one word, and its cone consists of the nonnegative constants. For a single party the extreme rays are the individual outcome indicators. Indeed one can subtract the minimum from the contribution of each setting and distribute a remaining nonnegative constant over the outcomes of one setting.

\subsection{A rank formula}
Let $B$ have settings $j=1,\ldots,m$ with alphabets $A_j$. Write the slack uniquely as
\begin{align}
 F(x,a)&=\phi_x b-\sum_j\phi_x g_{j,a_j},\qquad g_{j,0}=0,\label{slack}\\
 h_j(x)&=\max_{v\in A_j}\phi_xg_{j,v},\qquad
 r(x)=\phi_x b-\sum_jh_j(x).\nonumber
\end{align}
Validity is equivalent to $r\ge0$. Write $T=\{x:r(x)=0\}$ and $W_j(x)=\arg\max_v\phi_xg_{j,v}$. At $x\in T$ the tight answers are exactly $\prod_j W_j(x)$. Define
\begin{equation}\label{directions}
 U_j=\{(u_v)_{v\in A_j}: u_0=0,\ u_v\in\R^D,\
       \phi_x(u_v-u_w)=0\ \text{for } x\in T,\ v,w\in W_j(x)\},
 \qquad d_j=\dim U_j .
\end{equation}
For $x\in T$ and $u\in U_j$ put $(L_j u)(x)=\phi_xu_v$ for any $v\in W_j(x)$. Let $\bar L_j$ be its composition with the quotient by $\col\Phi_T$.

For the three-cube, the contact-rank argument and the nullity test of \cite{zip41,rongou,zain,xork} are instances of the following calculation. We include the rank defects from both the fixed rows and the individual settings so that the formula applies to arbitrary tight faces.

\begin{lem}[Tight-row formula]\label{ties}
\begin{equation}\label{nu}
 \nu(F)=D-\rank\Phi_T+\sum_jd_j-\rank[\,\bar L_1\ \cdots\ \bar L_m\,].
\end{equation}
If $F$ is a facet with $m\ge1$ active settings and no inactive ones at $B$, then
\begin{equation}\label{maxm}
 \rank\Phi_T=D,\qquad m\le \sum_jd_j\le |T|-D+1\le N-D+1.
\end{equation}
Under the same facet hypothesis, if $m\ge2$, every $C_{ja}=\{x\in T:a\in W_j(x)\}$ spans, meaning $\rank\Phi_{C_{ja}}=D$.
\end{lem}
\begin{proof}
Switching one winning answer in a tight response imposes precisely \eqref{directions} on an annihilator. One equation per $x\in T$ remains, namely $\Phi_T b'=\sum_j L_j u_j$. Its solution space has dimension \eqref{nu}. Each active setting contributes $d_j\ge1$ since its original coefficient array is a nonzero element of $U_j$. The tuple of these arrays lies in the quotient kernel. For a facet this vector spans the kernel, proving \eqref{maxm}. If some $C_{ja}$ failed to span, a nonzero plane vanishing there times the indicator of answer $a$ would give an annihilator independent of the score, since another setting is active.
\end{proof}
Consequently, when $m\ge2$, a reduced setting has at most $\binom ND$ answers. Each answer plane interpolates the same height $h_j$ on a spanning contact set. Distinct planes cannot share a basis of contacts. Conversely, duplicating an answer preserves a facet in this case, as in Pironio's outcome lifting for genuinely multipartite inequalities \cite[Theorem~5]{lift}. Restrict an annihilator to the old alphabet, subtract its forced multiple of the extended facet and use the spanning contacts for the new answer. Inactive settings can also be restored, using $\rank\Phi_T=D$. In the one-setting indicator case only zero branches can be duplicated in this way.

\paragraph{Relation to the one-sided Bell polytope.}
In the bipartite case the cone of Steffinlongo and Renner \cite[Eq.~(A2)]{sr}, in the reference coordinates for one setting $j$, is
\[
 \mathcal C_j=\{(u,z):u_0=0,\quad z(x)\ge\phi_x u_a\ \ (x\in X,\ a\in A_j)\}.
\]
For $m\ge1$, consider $(g_j,h_j+r/m)$, where $g_j=(g_{j,a})_a$. The minimal face containing this point has dimension $d_j+N-|T|$. Indeed the active constraints identify the change in $z(x)$ with the common change in the winning scores for $x\in T$. This leaves $U_j$ for the score perturbations and one free coordinate for each $x\notin T$. In particular, when $T=X$, the test $d_j=1$ is exactly the extreme-ray test in that cone for an active setting. For several settings the remaining constraint is the cancellation of their height changes modulo $\col\Phi_T$, as in \eqref{nu}.

\subsection{Extensions with a prescribed diagonal}
Replace one active setting $j$ by two with the same alphabet. On the diagonal, where the copies answer identically, require the old scores word for word. A \emph{proper split} has both copies active and defines a facet. Write $g_v=g_{j,v}$. The two coefficient arrays necessarily have the form $u,g-u$ by \eqref{slack}.
\begin{thm}[Splitting test]\label{splittest}
The valid extensions form the polytope
\begin{equation}\label{splpoly}
 \cP_j=\{u:u_0=0,\quad
 \phi_x(u_a-u_b)\le r(x)+h_j(x)-\phi_xg_b
 \quad(x\in X,\ a,b\in A_j)\}.
\end{equation}
If the original slack defines a facet, the affine dimension of this polytope is $d_j$. The codimension of the tight face of the extended slack at $u$ is one plus the dimension of the smallest face of $\cP_j$ containing $u$. A proper split exists exactly when $d_j>1$. All such splits are the vertices except $0,g$.
\end{thm}
\begin{proof}
Optimize the unchanged settings independently to get \eqref{splpoly}. Comparing with answer $0$ in both orders bounds every evaluation, hence every variable. At $u=g/2$ precisely the pairs of winners over $T$ give equalities. Their common solution space is $U_j$. The remaining finitely many inequalities are strict at $g/2$, so a relative neighbourhood in $U_j$ is feasible.

A tight-row annihilator on the new table restricts on the diagonal to a multiple of the old facet. Subtract the same multiple of the new slack. The residual has opposite coefficients $z,-z$ at the copies and vanishes elsewhere. It must annihilate precisely the normals active in \eqref{splpoly}, since all unchanged settings can attain their maxima. The space of such $z$ is the direction space of the smallest face. This argument includes new tight words above $X\setminus T$.

At $u=0$ take any winner $b$ above $T$ and arbitrary $a$. The active normals force all values of $z$ to agree on $T$, hence to vanish by the reference convention and \eqref{maxm}. Thus $0$ and, by interchange, $g$ are vertices. In dimension one they exhaust the vertices. In higher dimension there are others.
\end{proof}

Each split increases the number of active settings by one. For fixed $B$ the process stops after at most $N-D+1-m$ steps. In reverse, summing the two arrays and testing \eqref{nu} lists the admissible mergers. For a facet whose settings at $B$ are all active, a simultaneous replacement by $k_j$ copies per setting is described by the affine constraints $\sum_l u_{jl}=g_j$ and all word inequalities. At equal shares its dimension is $\sum_j(k_j-1)d_j$, by the same tie comparison. The diagonal argument again characterizes facets by vertices. If every $d_j=1$, each copy is a multiple of $g_j$. Some $x\in T$ admits a losing answer at that setting, since otherwise all answer differences vanish by \eqref{maxm}. A copy with negative multiplier could improve the tight diagonal response there, contradicting validity. The feasible set is then a product of simplices with no genuinely split vertex.

\subsection{A finiteness criterion for varying scenarios}
For party $i$, form a matrix whose rows are indexed by a setting and a nonreference answer, and whose columns are indexed by words $x$ of the other parties. An entry is the score difference between that answer and the reference answer at the same setting. By additivity it is independent of the other answers of $i$. Let $r_i$ be the rank of this matrix of differences and $q_i$ the maximum over $x$ of the number of distinct slack values obtained by varying the word of $i$. Define
\[
 w_i=r_i(q_i-1),\qquad W_0(F)=\sum_i w_i-\max_i w_i .
\]
\begin{thm}[Finite reduced families]\label{finite}
A family of full probability facets, with arbitrary finite numbers of parties, settings and outcomes, has finitely many reduced representatives up to physical relabelling and positive scaling if and only if $W_0$ is uniformly bounded. For every integer $w$, the reduced representatives with $W_0\le w$ can be enumerated effectively. Selecting a particular subfamily also requires a membership test.
\end{thm}
\begin{proof}
The parameters are invariant under reduction. For one party choose $r_i$ independent context columns. Let $1+e_{aj}$ be the number of distinct entries for setting $a$ in column $j$, including the reference value $0$. As the deterministic score adds across settings, the real sumset bound $|A+B|\ge |A|+|B|-1$ gives $\sum_a e_{aj}\le q_i-1$. For two ordered sets one obtains this many distinct sums by increasing the first summand up to its maximum, then increasing the second. Iterate over the settings. Different reduced answers must differ on a chosen column, so their numbers $b_a$ satisfy
\[
 \prod_a b_a\le\prod_{a,j}(1+e_{aj})\le 2^{w_i}.
\]
Remove a party of maximum weight. Every remaining party contributes at least one, and together they have at most $2^{W_0}$ words. There are only finitely many such reduced specifications. For each, \eqref{maxm} and the spanning-contact bound control all settings and answers of the removed party. The one-setting case reduces to a binary indicator. Each bounded specification has finitely many rays, obtainable by taking nullspaces of tight rows of corank one and checking signs. A minimum over physical permutations of primitive slack tables removes repeats. The converse follows from invariance.
\end{proof}

\section[Generation and inverse images]{Generation by a secondary fan and the inverse problem}\label{seeds}
Throughout this section $B$ has at least two active settings. Reduction at $B$ leaves the response configuration of the other parties intact, including coordinates unused by the target. The diagonal extension in \sect{split} preserved the outcome alphabet. Allowing new outcomes gives a finite construction from the response matrix $\Phi$ alone.

\subsection{Heights and circuits}
Write $\mathcal W=\R^X/V$ and $k=N-D$. For a height $h\in\R^X$, a lower plane $u$ is used if
\begin{equation}\label{plane}
 \Phi u\le h,\qquad C_u=\{x:\phi_xu=h(x)\},\qquad \rank\Phi_{C_u}=D .
\end{equation}
Call the sets $C_u$ the maximal cells of $h$. They cover $X$ by taking the lower hull of the lifted vertices $(\phi_x,h(x))$. Every vertex of the original configuration must still occur, since its convex representations use only itself. Adding a vector in $V$ translates all planes together. In $\mathcal W$ define $L(h)$ to be the space of heights that restrict to an affine function on each cell. Imposing the weak inequalities in \eqref{plane} on each interpolated plane defines a cone $\sigma(h)$ in $L(h)$. Interpolation uses any $D$ independent rows in that cell.

The cone is pointed since a height and its negative satisfying these inequalities must be globally affine. Its span is $L(h)$, by strict inequality off each prescribed cell at $h$. The condition $[b]\in\sigma(h)$ means that every cell of $h$ is contained in a cell of $b$. Each maximal cell of $b$ then contains a maximal cell of $h$, by choosing an interior point off all old boundaries. Thus imposing the further contacts at $b$ gives precisely the minimal face containing $[b]$. These are the closed cones of the secondary fan \cite{herrmann}. In particular they cover the quotient space and their one-dimensional cones are the coarsest nontrivial regular subdivisions.

Use one integral generator for each oriented ray, normalized by setting the height to zero on a fixed row basis and taking primitive integer coordinates on the other rows. Denote this finite set by $\cR$. It can be constructed directly. Take $k-1$ independent contact equations of the form
\[
 b(x)-\phi_x\Phi_E^{-1}b_E=0,\qquad \rank\Phi_E=|E|=D,\quad x\notin E.
\]
Test both directions of their kernel in the quotient and keep exactly those with $\dim L(b)=1$. This is exhaustive by the definition of $L(b)$. For $k=1$ the list of equations is empty and for $k=0$ there are no rays.

To compare with the nonnegative lifts of \cite{zfinite}, take any surjection $G:\R^X\to\R^k$ with kernel $V$. The vertices of $\{z\ge0:Gz=Gh\}$ are precisely the columns $h-\Phi u$ in \eqref{plane}. Indeed, a feasible $z$ is a vertex exactly when no nonzero element of $V$ is supported on its positive entries, equivalently when the zero rows span. Thus completing the list of lower planes is the fibre completion of \cite{zfinite}. The one-dimensional kernel test and the decomposition into minimal positive dependencies in \cite[Theorem~2 and its proof]{zfinite} have the same linear-algebraic content as the corresponding steps below. On the three-cube, the interpolation argument of \cite{zip41} and the full-cube Gale construction of \cite{rongou} also use positive circuits. We distinguish two steps in these constructions. One can group rays, sum the corresponding heights and compute the planes of the new heights afresh. A substitution of answers has the additional constraint that each new column must be a sum of columns already present. We show below that one can reach every facet under this constraint, with a facet at each step. If regrouping is allowed to introduce arbitrary new supporting planes, it can give extra origins for a specified facet. This distinction concerns the enumeration after regrouping. A decomposition that carries the original columns along, as in the proof in \cite{zfinite}, retains their support constraints.

We identify a ray with its chosen generator. A \emph{positive circuit} of rays is a list of distinct $r_j\in\cR$ of rank $m-1$ with $\sum_j t_jr_j=0$ for $t_j>0$. Take representatives $h_j$ of $t_j r_j$. For each $j$ give $B$ one setting, with one answer per maximal cell. Denote the planes from \eqref{plane} by $u_{ja}$ and solve $\Phi p=\sum_j h_j$. The associated slack is
\begin{equation}\label{maker}
 F(x,a)=\sum_j (h_j(x)-\phi_xu_{j,a_j})
       =\phi_xp-\sum_j\phi_xu_{j,a_j}.
\end{equation}
In probability coordinates the coefficient of a remaining-party event $E$ is $p_E$ and that of $E$ jointly with answer $a$ at setting $j$ is $-(u_{ja})_E$. This includes the empty event. To recover the weights, select $m-1$ independent rows of the matrix with columns $r_j$. Its alternating maximal minors span the kernel by cofactor expansion. Choose their common sign to make every weight positive.

Call two heights \emph{compatible} if their classes lie in a common closed cone of the fan. Call a table \emph{complete at $B$} if $r=0$ and each list of answers includes every maximal lower plane of its height. On a complete table, a refinement replaces a height by two compatible heights of nonzero class whose sum is the given height, using all maximal lower planes of each summand. An outcome extension adds one distinct score without changing any old scores. We call a facet \emph{terminal at $B$} if neither operation at $B$ produces a facet.

\begin{thm}[Generation at a fixed party]\label{generation}
Every table \eqref{maker} defines a facet. We call it a \emph{circuit source}. All reductions and extensions in this statement act at $B$ only. Every reduced facet with at least two active settings at $B$ can be obtained from such a table by merging compatible settings and deleting outcomes, retaining facets at each step. The terminal objects for the reverse operations are exactly the circuit sources. Equivalently, a reduced facet is terminal if and only if $r(x)=0$ everywhere, each height lies on a ray and every maximal lower plane of each height occurs as an answer.
\end{thm}
\begin{proof}
Call a table \emph{saturated at $B$} if no additional distinct outcome score at an existing setting can extend it to a facet while preserving the old scores. For an initial facet with residual $r\ne0$ in \eqref{slack}, choose a maximal lower plane of $h_j+r$ touching some point where $r>0$. Add it to setting $j$. This preserves validity and the plane is new. An annihilator restricts to a multiple of the original score, and after subtraction it is supported on the new outcome. At each contact of the new plane, choose maximizing answers at the other settings. The extended word is tight, so the remaining annihilator vanishes on a spanning set of rows and hence identically. The same argument adds any missing maximal plane when $r=0$. The old spanning contacts persist. An extension cannot make a previously active setting inactive, since restriction recovers its old scores. The bound $\binom ND$ per setting therefore proves termination. Conversely, when $r=0$, validity requires every additional plane to lie below $h_j$ and facetness requires spanning contacts. Thus saturation is equivalent to completeness.

For a complete table the entire annihilator is isomorphic to the kernel used in \cite[proof of Theorem~2]{zfinite}, namely
\begin{equation}\label{addition}
 \ker\left(\bigoplus_j L(h_j)\ \xrightarrow{\ \sum\ }\ \mathcal W\right).
\end{equation}
Indeed ties give a well-defined height perturbation on each setting, affine on each contact cell. Their sum must be affine. Conversely, choose representatives $z_j$ in the kernel and interpolate each plane perturbation on its cell. Subtract the reference plane at setting $j$ from all its planes and its evaluations from $z_j$. This fixes the reference coefficient to zero independently of the representatives. The adjusted sum of the $z_j$ is affine and determines the remaining coefficient uniquely by $\rank\Phi=D$. These maps are inverse. In particular, for a positive circuit each summand is one-dimensional, so \eqref{maker} has a one-dimensional annihilator and is tight above every $x$.

It remains to justify the intermediate steps. If $\dim L(h_j)>1$, choose an extreme ray $r_0$ of $\sigma(h_j)$ and increase $a$ until $z=[h_j]-ar_0$ reaches the relative boundary of that cone. The maximal $a$ is positive and finite by relative interior and pointedness. Also $z\ne0$. A newly tight inequality is strict on $r_0$, so
$\R r_0\oplus L(z)\subseteq L(h_j)$. Replace this setting by two with heights $ar_0,z$, both with their full sets of planes. Adding the two perturbations injects the new kernel \eqref{addition} into the old one. The actual heights give a nonzero kernel vector, hence the new table is a facet. The refined table has one more active setting. The bound \eqref{maxm} makes this process finite. A ray cannot be refined in this way. Indeed if two nonzero elements of a common cone add to a point on a ray, both belong to the ray. Two proportional copies give a dependence supported on just those copies, in addition to the dependence of the full tuple, contradicting \eqref{addition}. At termination the rays are distinct, since repeated rays would give a second dependence with mixed signs. The dependence is a positive circuit.

To reverse a refinement, add the compatible heights and take all maximal lower planes of the sum. On deterministic words the new answer associated with two planes means reading the corresponding pair of old answers. The maximal cells of the sum are the full-rank intersections of the two lists of cells. In fact each summand belongs to the minimal face containing the sum, so every cell of the sum lies in a cell of each summand. Conversely two lower planes add to a lower plane with exactly their common contacts. Test \eqref{addition} after merging and \eqref{nu} after deleting an outcome. The preceding path reverses with every test satisfied. This gives necessity and sufficiency for the specified operations.
\end{proof}

For a single active setting the indicator factorization in \sect{split} reduces the problem to the remaining parties. Every ray is used by some circuit. Express its negative as a positive combination of generators in a cone containing the negative, then reduce to a minimal support. The support is independent since otherwise a coefficient can be eliminated. Pointedness excludes the original ray.

\subsection{All sources of a prescribed facet}
Fix a reduced facet $F$ with $m\ge2$ active settings at $B$. Here a \emph{source} is a circuit table before deterministic processing. We keep $B$ distinguished. A source setting may read one target setting and use a deterministic function of its answer, or give a fixed answer. Different source settings may read the same target setting. We ask for the pullback of the source slack to be a positive multiple of the target $F$. Multiple successful readouts of one table count as one source. We identify sources that differ by permutations of settings and outcomes at $B$, keeping the other parties' labels fixed.

On the three-cube the interpolation cone in \cite[section on generating cores]{zip41} is a cone of heights on $T$, with the sign reversed relative to ours. We keep the heights on \emph{all} of $X$. Restricting the following cone to $T$ gives the corresponding interpolation cone there, since one can extend a height by taking sufficiently large values at all omitted words. Restriction can lose information about the source. For each $C_{ja}$ in \Lem{ties} select a basis $E_{ja}$ of rows. A class $[z]\in\mathcal W$ belongs to $K_j$ if its representative satisfies
\begin{equation}\label{filter}
 v_{ja}(z)=\Phi_{E_{ja}}^{-1} z_{E_{ja}},\qquad
 \Phi v_{ja}(z)\le z,\qquad
 \Phi_{C_{ja}}v_{ja}(z)=z_{C_{ja}}\quad (a\in A_j).
\end{equation}
Each $K_j$ is a convex cone. Adding $\Phi u$ to $z$ adds $u$ to every $v_{ja}$, so the test is independent of the representative. Let $A_F=\bigcup_j(\cR\cap K_j)$. Form the polytope
\[
 \cP=\left\{t\ge0:\sum_{\rho\in\cR}t_\rho\rho=0,\quad
                   \sum_{\rho\in\cR}t_\rho=1\right\}.
\]
\begin{thm}[Inverse test]\label{anc}
The possible circuit sources of $F$, up to positive scale and the indicated permutations, correspond exactly to the vertices of the face of $\cP$ supported on $A_F$. Each ray in $A_F$ occurs. Consequently the source is unique with the indicated labels exactly when
\[
 |A_F|-\rank A_F-1=0 .
\]
Several targets with the same labelled remaining parties have a common source if and only if $0\in\conv(\bigcap_F A_F)$.
\end{thm}
\begin{proof}
A complete row of columns determines its height class by projection modulo $V$. Thus different circuit supports cannot give the same source. The vertices of $\cP$ are precisely normalized positive circuits, since on a positive support any additional linear dependence gives a two-sided perturbation after normalization. For an allowed ray choose a setting $j$ passing \eqref{filter}. Its contribution on the target words is the nonnegative function $z(x)-\phi_xv_{j,a_j}(z)$, zero on every target tight response. It cannot vanish identically because $[z]\ne0$. A positively weighted circuit sum is admissible because the heights sum to an affine function. It is therefore a positive multiple of the facet. Conversely every contribution in a successful pullback must vanish on every tight response. Spanning contacts force exactly the planes \eqref{filter}. For a constant readout the selected plane contacts all of $T$, hence it passes every filter. Conversely, if all interpolated planes for the selected setting coincide, that one answer suffices. Repeated readings cause no further constraint because each summand vanishes separately on the target zeros. In a convex mixture giving the target, each deterministic pullback with positive weight is either zero or a positive multiple of the target by extremality. At least one is nonzero.

To check that all allowed coordinates occur, put $H_j=h_j+r/m$. Its prescribed planes have exactly their specified contacts, so $[H_j]$ is relatively interior in $K_j$. Each $K_j$ is a union of secondary cones, since coarsening retains all contact inclusions. For any allowed $\rho$ in $K_j$, subtract a sufficiently small $\epsilon\rho$ from $[H_j]$ within the convex cone $K_j$. The remainder need not lie in the same secondary cone as $[H_j]$. Express the remainder and the other $[H_i]$ using rays of their respective secondary cones. Since $\sum_i[H_i]=0$, restoring $\epsilon\rho$ gives a positive dependence using $\rho$. Normalization and vertex decomposition prove the assertion. Averaging gives a point positive on the full allowed support, so the displayed dimension formula follows. Intersecting the coordinate faces gives the common-source criterion.
\end{proof}
The vertex description uses the minimal dependencies of \cite{zfinite}, with the normalization in \cite{rongou}. In particular the proof in \cite{rongou} retains the chosen bases when it distributes an answer over circuit summands. This already explains the existence of a substitution in the case considered there. To recover \emph{all} sources, \eqref{filter} specifies the support directly from the target, and the relative-interior argument shows that each allowed coordinate occurs. This tests a single specified form of processing. It need not give a path through facets for every successful map. If the labels of other parties are free, the common-source test must also range over their relative physical relabellings.

\begin{thm}[Dimension and uniqueness of the source face]\label{productface}
Put $s=|X\setminus T|$, $R_j=\cR\cap K_j$, and let $R_0$ consist of the fan rays represented by nonnegative heights supported on $X\setminus T$. With the fixed parties labelled, the dimension of the source face is
\begin{equation}\label{invdim}
  (|R_0|-s)+\sum_{j=1}^m (|R_j\setminus R_0|-d_j).
\end{equation}
Every term is nonnegative. The dimension is at least $s$, with a refinement in \eqref{missingbound} below. Hence there are at least $s+1$ labelled sources. In particular, uniqueness requires $T=X$. It holds precisely when each $K_j$ is a single simplicial cone of the secondary fan.

If $T=X$, the source face is projectively equivalent to the product of the polytopes
\begin{equation}\label{factors}
 P_j=\left\{\lambda\in\R_{\ge0}^{R_j}:
               \sum_{\rho\in R_j}\lambda_\rho\rho=[h_j]\right\}.
\end{equation}
In particular, the numbers of vertices of the $P_j$ multiply to give the number of labelled sources.
\end{thm}
\begin{proof}
\emph{Dimension.} Restrict classes to $T$ by the map $\pi:\mathcal W\to\R^T/\col\Phi_T$. Its kernel consists of the heights supported outside $T$, each represented uniquely there because $\Phi_T$ has full column rank. Write $E_+$ for their nonnegative orthant. Then $K_j\cap\ker\pi=E_+$. Indeed on a representative zero on $T$ all interpolants vanish, leaving just nonnegativity. Each coordinate ray of $E_+$ is a fan ray. The zero plane contacts all but one word, including the spanning set $T$, so heights affine on this cell have at most one degree of freedom modulo $V$.

We claim
\[
 \pi(\Span K_j)=\bar L_j U_j,\qquad \dim\bar L_j U_j=d_j.
\]
Subtract the reference interpolant in \eqref{filter}. The remaining interpolants satisfy \eqref{directions} and recover the height on $T$. Conversely, a tuple in $U_j$ gives a height on $T$ by $L_j$. Extend it arbitrarily to $X$. The contact equalities hold, so it lies in the span of $K_j$, as the height $H_j$ used above is strict at every other inequality. If the height on $T$ is affine, each interpolant equals that same plane by the spanning contacts. The reference plane is zero, proving injectivity. In particular $\pi[h_j]\ne0$ by activity.

Both $K_j$ and $\pi K_j$ are pointed. For the projected cone, two opposite classes can be represented on $T$ by opposite heights. Their interpolants are then opposite, so every supporting inequality on $T$ must be an equality. This makes the heights affine there. Pointedness upstairs follows since $E_+$ is pointed.

By \Lem{ties} the kernel of addition on the direct sum of the projected spans is one-dimensional, generated by $(\pi[h_j])_j$. Thus two distinct projected cones meet only at zero. Indeed a common vector and its negative, placed in the two slots, give a kernel vector. For $m>2$ this contradicts full support unless the vector vanishes. For $m=2$ the two generating heights are opposite, so a nonzero common vector would contradict pointedness in one of the cones. Consequently $R_i\cap R_j=R_0$ for $i\ne j$, and
\[
 |A_F|=|R_0|+\sum_j |R_j\setminus R_0|,\qquad
 \rank A_F=s+\sum_j d_j-1 .
\]
Here we used that $K_j$ is generated by $R_j$ since it is a union of fan cones. Substitution gives \eqref{invdim}. The coordinate rays account for at least $s$ members of $R_0$, and the remaining rays at $j$ span the $d_j$ projected dimensions. Every term vanishes if and only if $|R_j|=s+d_j=\dim K_j$ for every $j$. The fan is finite, so at least one cone contained in $K_j$ has full relative dimension there. When $|R_j|=s+d_j$, that cone must use all these rays and is simplicial. Conversely a simplicial fan cone contains no other fan rays.

\emph{Missing words.} Write $M=X\setminus T$, and let $e_x$ denote the indicator of a word. An elementary square varies two distinct settings of the \emph{same} fixed party between two answers each, with all other entries held fixed. It is an exposed face of the response polytope. Indeed, the number of entries outside the prescribed sets of answers exposes the four rows, and these form a parallelogram since no admissible monomial uses both settings. On such a square write
\[
 \Delta f=f_{00}+f_{11}-f_{01}-f_{10}.
\]
If $\Delta f=0$, the four heights agree with an affine function on the square. Extend it to an affine function on the whole configuration and subtract a sufficiently large positive multiple of the exposing penalty above. This gives a supporting plane touching all four vertices and lying strictly below $f$ elsewhere. The contacts lie in a maximal lower cell. Indeed the face they define in $\{u:\Phi u\le f\}$ has a vertex since $\Phi$ has full column rank. Thus every height in $\sigma(f)$ has zero difference on this square.

The common kernel of the square differences is $V$. This is the dual form of the rectangle relations in \cite[proof of Theorem~1]{zfinite}. For arbitrary outcome sets, expand in the tensor basis of products of nonreference indicators with at most one factor per \emph{setting}. Differencing from the reference answers at two settings of one party isolates the terms containing both chosen factors. If all differences vanish, only admissible monomials remain. The converse is immediate.

Join $x,y\in M$ if they differ in just one setting of a party having at least two settings. Denote the edge set by $E$. Each edge supplies a ray $[e_x+e_y]$ in $R_0$. For this height the zero plane contacts $X\setminus\{x,y\}$, a spanning set since it contains $T$. Subtracting the affine function on this cell leaves only the heights at $x,y$ free. Vary a second setting of the same party to complete the edge to a square. Its difference is zero, so the two remaining heights must agree throughout the cone. The cone therefore has dimension one. Distinct edges and singletons have nonproportional indicators modulo $V$ by the full rank on $T$. Thus $|R_0|-s\ge |E|$.

For setting $j$ let $M_j$ consist of the $x\in M$ for which some square through $x$, oriented with $x$ on the positive diagonal, has $\Delta h_j<0$. We claim
\begin{equation}\label{wordrank}
 |R_j\setminus R_0|-d_j\ \ge\ |M_j|.
\end{equation}
Fix $x\in M_j$ and one such square. Set $t=-\Delta h_j>0$ and $f=h_j+t e_x$. The interpolants of $h_j$ and $f$ in \eqref{filter} are the original planes, since these interpolants use only $T$. Both classes belong to $K_j$. Since $\Delta f=0$ and $\Delta e_x=1$, the cone $\sigma(f)$ excludes $[e_x]$.

Decompose each of $[h_j]$ and $[f]$ into rays of its own minimal fan cone, using \cite[Proposition~2.10 and Theorem~2.11]{hjsplit}. Both cones lie in $K_j$. For any $y\in M$ choose a maximizing answer $a$ at $y$. The linear functional
\[
 \ell_y([z])=z(y)-\phi_y v_{ja}(z)
\]
is nonnegative on $K_j$. On a ray in $R_0$ it returns the value at $y$ of the representative zero on $T$. Since $\ell_y([h_j])=0$ for every $y\in M$, the first decomposition uses no ray of $R_0$. For $[f]$ the same argument applies at every $y\ne x$ in $M$, leaving only $[e_x]$ as a possibility, already excluded by the square. Subtraction puts $[e_x]$ in $\Span(R_j\setminus R_0)$. The resulting classes for distinct $x$ are independent in $\ker\pi$. Applying rank--nullity to this span, whose image has dimension $d_j$, proves \eqref{wordrank}.

Every connected component $C$ of the graph meets some $M_j$. Indeed $r_C=r\one_C$ is nonzero and vanishes on $T$, so cannot be in $V$. Choose a square with $\Delta r_C>0$, reversing the orientation if necessary, and choose a positive-diagonal word $x\in C$ there. Both negative-diagonal words are either in $C$ or outside $M$, by adjacency to $x$. Consequently $\Delta r\ge\Delta r_C>0$. Since $r+\sum_j h_j\in V$, some $\Delta h_j$ is negative on this square. This gives $x\in M_j$. If there are $c$ components, a spanning forest gives $|E|\ge s-c$, while $\sum_j|M_j|\ge c$. Together with \eqref{invdim} and \eqref{wordrank} this yields
\begin{equation}\label{missingbound}
 \dim(\text{source face})\ \ge\ |E|+\sum_j |M_j|\ \ge\ s .
\end{equation}
The face has at least one more vertex than its dimension.

\emph{Product when $T=X$.} The $R_j$ are then disjoint. The block sums of any nonzero nonnegative dependence on $A_F$ are $c[h_j]$ for the same $c$ by the addition kernel. Pointedness implies $c>0$. The value $c$ is linear in the weights, as is seen by applying a functional taking value one on $[h_1]$ to the first block sum. The sections $c=1$ and $\sum_\rho t_\rho=1$ of this dependence cone are related by central projection. The former is the product in \eqref{factors}. Its factors are bounded by pointedness.
\end{proof}

The product description follows from the one-dimensional addition kernel used in \cite{zfinite,zip41,rongou}. It concerns all decompositions allowed by prescribed contacts. The split decomposition theorem of Herrmann and Joswig \cite[Theorem~3.10]{hjsplit} concerns a single height and determines its coherent split summands and split-prime remainder. In \eqref{missingbound} the ranks count directions across several cones selected by the tight words. The bound applies before quotienting by relabellings of the fixed parties.

\paragraph{A direct construction for \eqref{missingbound}.}
There is also a proof of the first inequality in \eqref{missingbound} that avoids the dimension calculation in \eqref{invdim}. Write $B_*$ for the map from coefficients on $A_F$ to the corresponding linear combination of rays in $\mathcal W$. Use positive multiples $u_x,u_{xy}$ of the coordinate vectors with images $[e_x],[e_x+e_y]$. In the block $R_j\setminus R_0$ take nonnegative representations $\lambda_j$ of $[h_j]$ and $\lambda_{jx}$ of $[h_j+t_{jx}e_x]$ for $x\in M_j$, with $t_{jx}$ the step used above. The exclusion of common rays proved above allows all these choices. Extend each vector by zero to the other coordinates. Set
\[
 \begin{aligned}
 D_*&=\sum_j\lambda_j+\sum_{x\in M}r(x)u_x,\\
 U_{xy}&=u_{xy}-u_x-u_y,\qquad
 V_{jx}=\lambda_{jx}-\lambda_j-t_{jx}u_x .
 \end{aligned}
\]
All these vectors are in $\ker B_*$. The vector $D_*$ is nonnegative. For each edge one can add $\epsilon U_{xy}$ to $D_*$ for $0<\epsilon<\min(r(x),r(y))$. For each marked pair one can add $\epsilon V_{jx}$ for $0<\epsilon<\min(1,r(x)/t_{jx})$. Each resulting vector is nonnegative.

In a linear relation among $D_*$ and the directions, retain just the coordinates of one noncommon block and apply $\pi B_*$. Only $D_*$ contributes, with image $\pi[h_j]\ne0$. Its coefficient is therefore zero. Applying $B_*$ separately to each such block now gives a relation among $t_{jx}[e_x]$ for distinct $x$, forcing every coefficient of a $V_{jx}$ to vanish. Each remaining coefficient vanishes by inspection of its own edge coordinate. Thus $D_*$ and its separate perturbations are linearly independent. Normalizing each to have coefficient sum one gives $1+|E|+\sum_j|M_j|$ affinely independent points of the face. This argument does not require them to be vertices.

\begin{cor}[Maximality with the other parties fixed]\label{fixedmax}
A reduced facet with at least two active settings at $B$ is terminal at $B$ if and only if no inequivalent reduced facet maps to it by substitution at $B$ alone.
\end{cor}
\begin{proof}
For a nonterminal facet, take one strict extension or refinement in \Th{generation} and read it back on the original answers. This gives a predecessor with more active settings or, at equal setting count, more distinct answers.

Conversely, let $F$ be terminal. It is complete, so \eqref{filter} imposes exactly the contacts of every maximal cell and $K_j=\sigma(h_j)$ is a ray. By \Th{productface} the only circuit source of $F$ is $F$ itself. Suppose a reduced facet $S$ maps to $F$. Every active target setting must be read, so $S$ has at least two active settings at $B$. Generate $S$ from a circuit source by \Th{generation} and compose the substitutions. The source must be equivalent to $F$, giving substitutions in both directions between $S$ and $F$.

For Bell expressions, \cite[Proposition~21]{localmaps} relates interconvertibility to equivalence. Here one can recover the relabelling directly. Active setting counts can only decrease, hence agree in both directions. Each setting is therefore read once, with no constant readout. Its answer map is injective since two identified answers would have equal scores in the target. The total numbers of answers must also agree, so each injection is bijective.
\end{proof}

\subsection{The source tetrahedron of a Collins--Gisin facet}\label{cubeinverse}
Write the slack of $I_{3422}^{\,2}$ of Collins and Gisin \cite[arXiv v2, Eq.~(A2)]{collins} in bits as
\[
 F=x+z-\sum_{j=1}^4 c_j b_j,\qquad
 (c_1,c_2,c_3,c_4)=(x-y,\ x+y-z-1,\ x+z-1,\ y+z-1).
\]
Substitute $(1-x,y,1-z)$ for their column events and $(b_2,1-b_4,1-b_3,b_1)$ for their row events, then subtract the result from one. We fix the labels of $x,y,z$ and distinguish the four-setting party $B$.

Put $h_j=\max(c_j,0)$, $e=\one_{001}$, $r_j=[h_j]$ and $s=[e]$. Direct evaluation gives $\sum_j h_j=x+z-e$. On the seven words other than $001$, the ties of each $c_j$ span its zero plane. Thus the interpolants in \eqref{filter} differ by a multiple of $c_j$, with nonnegative scale by the strict winners. Subtracting the reference interpolant leaves this multiple of $h_j$ on the seven words and allows any nonnegative excess at $001$. Hence $K_j=\R_{\ge0}r_j+\R_{\ge0}s$.

Set the heights at $000,001,010,100$ to zero. In the order $011,101,110,111$ the $r_j$ are
\[
 (0,0,-1,-1),\quad(0,0,1,0),\quad(0,1,0,1),\quad(1,0,0,1).
\]
Their determinant has absolute value one, and $s=-\sum_j r_j$. This verifies facetness directly. The tie planes give $d_j=1$. The seven tight words affinely span the cube, and restriction to them quotients the height space by $\R s$. The four images have rank three, so \eqref{nu} gives $\nu(F)=4-3=1$.

Of the cube's 22 fan rays \cite[journal version, Example~3.8]{hjsplit} we need only those in the $K_j$. Each of $h_1,\ldots,h_4,e$ splits the cube without cutting an edge in its interior. The two planes agree on a two-dimensional cell of the subdivision, leaving one parameter modulo affine functions. Thus all five boundary directions are rays. The indicators $h_2,e$ of opposite vertices give parallel cuts with no new vertices in their common refinement. They belong to a common cone, so $K_2$ contains no further ray.

For $j=1,3,4$, choose $(u,v,w)$ respectively as $(x,y,1-z)$, $(x,1-z,y)$ or $(y,1-z,x)$. Then $h_j=\max(u-v,0)$ and $e=\one_{000}$. The lower envelope of $h_j+e$ is $\max(0,u-v,1-v-w)$. Its three regions are square pyramids with bases $v=1$, $u=1$, $w=0$, respectively, and common apex $001$. They have only cube vertices, where the formula agrees with the height. To see that this is a ray, subtract the affine function on the first cell. Only $000,100,101$ can have nonzero height. Affinity on the second base equates the heights at $100,101$, and on the third at $000,100$. The cuts $u=v$ and $u+v+w=1$ each subdivide only the third pyramid, along different diagonals of its base. Each cut separately gives a refinement without new vertices. Interpolation on the refined cells shows that the lower envelopes add, so each summand belongs to a common cone with $h_j+e$. Thus $r_j+s$ is the only fan ray in the relative interior of $K_j$.

There are four source supports. One consists of $s$ and the four $r_i$. The others consist of $r_j+s$ and the three $r_i$ with $i\ne j$, for $j=1,3,4$. Each has a minimal relation with unit weights. Every nonnegative relation is a sum of these with nonnegative coefficients. Indeed, match its coefficients at $s$ and at each $r_j+s$ using the respective relations. The remainder vanishes by independence of the $r_i$. The same labelled facet therefore has sources with both four and five settings. In \eqref{invdim} the missing word gives $|R_0|=1$, and settings $1,3,4$ each contribute one. The source face is a tetrahedron. In each of the three coordinate systems above, the square $w=0$ has $\Delta h_j=-1$ with $000$ on the positive diagonal. Thus \eqref{missingbound} already forces dimension at least three. All four $K_j$ are simplicial as abstract cones. The subdivisions inside three of them show why the fan condition in \Th{productface} is essential.

\paragraph{An edge ray with more than two maximal cells.}
The edge rays used in \eqref{missingbound} need not correspond to splits. Apply the party lifting of \cite{lift} by adding a fixed party with two binary settings $a,b$ to the four-source example. The lifted inequality $(1-b)F\ge0$ is a facet. An annihilator has the form $G_0+aG_1+bG_2$. It vanishes for $b=1$ and both values of $a$, so $G_1=0$ and $G_2=-G_0$. At $b=0$ facetness of $F$ forces $G_0$ to be a multiple of $F$.

Write $d$ for Hamming distance from $001$ on the original cube. The two missing words have $b=0$, $d=0$ and differ in $a$, and the corresponding edge height is $(1-b)\one_{\{d=0\}}$. Two maximal lower planes are $0$ and $(1-b)(1-d)$. The first contacts $T$ and the second contacts all words with $d\le1$, which span by the tensor product of the row bases. The supporting plane $(1-a)(1-d)-b$ touches both a word with $(a,b,d)=(0,0,0)$ and one with $(1,0,2)$. Neither of the two preceding cells contains both. Thus the ray has at least three maximal cells. In fact the sizes of its maximal cells, with multiplicities in parentheses, are
\[
 13\ (6),\quad14\ (6),\quad15\ (12),\quad17\ (6),\quad24\ (1),\quad30\ (1).
\]
To obtain the $32$ cells, apply the double description method \cite[Sect.~9.1]{ddlect} to $t\ge0$, $\Phi u\le tH$, where $H$ is the edge height. Starting with a row basis, impose the other inequalities successively. Each cut retains the feasible extreme rays and intersects the cutting hyperplane with all two-dimensional faces whose two generators have opposite signs under the new inequality. Indeed, the minimal old face containing a new extreme ray must lose exactly one dimension. The rays with $t>0$, normalized to $t=1$, give the maximal lower planes. An independent derivation by separating the four values of $(a,b)$ is given in \app{fivecount}.

\subsection{A facet with many inequivalent sources}\label{fivecase}

The component argument for \eqref{missingbound} allows an individual missing word to lie outside every $M_j$. An example occurs in Staufenbiel's catalogue \cite{sampling}. We use the $3040$th entry after the heading \texttt{Reduced Inequalities} in the $(4,5,2,2)$ file specified in \texttt{anc/CATALOGUES.md}. For $u\in\{-1,1\}^5$ on the fixed side and $v\in\{-1,1\}^4$ on the variable side, its slack is proportional to $(1,v)A(1,u)^{\mathsf T}$, where
\[
 A=\begin{pmatrix}
 8&1&-2&-1&0&0\\
 0&1&1&0&1&1\\
 0&1&1&-1&-1&0\\
 1&0&-1&-1&1&0\\
 1&-1&-1&-1&-1&1
 \end{pmatrix}.
\]
For a short rank certificate, encode a sign word by $\sum_{i\ge1}2^{i-1}(1+u_i)/2$, and likewise for $v$. Index the rows $(1,v)\otimes(1,u)$ by $16\,\mathrm{code}(u)+\mathrm{code}(v)$. Evaluating the slack gives the values $0,4,8,12,16,20$ with multiplicities $56,132,152,112,48,12$. The following tight rows, with their last column deleted, have determinant $1$ modulo $3$ by elimination.
\[
\begin{gathered}
 1,3,33,37,67,71,101,103,109,124,125,131,184,203,234,\\
 235,238,248,250,252,257,259,288,292,304,356,380,386,418 .
\end{gathered}
\]
This proves facetness. At $u=(1,-1,-1,-1,-1)$ the five row evaluations are $(12,-2,2,2,2)$. The minimum is $4$, so the word is missing. Each height is the absolute value of one of the last four evaluations up to an affine term. A single sign flip changes that evaluation by at most two. Its sign therefore holds weakly at both neighbours on every elementary square through $u$. At the opposite vertex the absolute value dominates the same signed affine function, so $\Delta h_j\ge0$ for all $j$. This word lies in none of the $M_j$.

\paragraph{The matching face.}
To describe the inverse image, put $g_j(u)=(A(1,u)^{\mathsf T})_{j}$, indexing rows from zero, and use $H_j=|g_j|$ as height representatives for $1\le j\le4$. The two answer planes are $-v_jg_j$. Subtracting a reference plane changes no height class. Direct evaluation gives
\[
\begin{aligned}
 M&=\{1,3,5,9,10,13,17,21,25,29\},\\
 M_1&=\{3,9,10,13,17,21\},\qquad M_2=\{5,9,10,21,25\},\\
 M_3&=\{3,5,21\},\qquad M_4=\{3,5,9,10,29\}.
\end{aligned}
\]
The residual $g_0-\sum_j H_j$ equals eight at $5,9,21$ and four elsewhere on $M$. There are thirteen edges in $E$. Thus \eqref{missingbound} gives dimension at least $13+19=32$, hence at least $33$ labelled sources.

Form a graph on $M$ and four further vertices $p_1,\ldots,p_4$. Add one loop at every vertex, the edges in $E$ and the edges $p_jx$ for $x\in M_j$. Let $L$ be its unsigned incidence matrix, counting a loop once. Assign directions
\[
 q_x=4[e_x],\qquad q_{p_j}=[H_j].
\]
Use $q_i$ for the loop at $i$ and $q_i+q_k$ for the edge $ik$. We claim that these $46$ directions are distinct allowed rays and that the coordinate face on them is projectively equivalent to the fractional perfect $b$-matching polytope
\[
   \{w\ge0:Lw=b\},\qquad b_x=r(x)/4,\quad b_{p_j}=1 .
\]

Indeed the rows $(1,u)$ on $T$ with $g_j(u)=0$ have rank five for every $j$, so $d_j=1$. On $T$ the four height classes have rank three by the addition kernel. Hence the map $Q$ with columns $q_i$ has rank thirteen and $\ker Q=\R b$. For each $H_j$ the two old planes cover the cube by their contacts. Their difference, up to scale, is fixed by the rank-five ties. This proves that $[H_j]$ is a fan ray. For $x\in M_j$ a witnessing square has $\Delta H_j=-4$, as is checked by flipping each pair of signs. At $H_j+4e_x$ the same two planes still cover every word except $x$. After subtracting one plane, only the scale of the other plane and the height at $x$ can vary in the minimal cone. The flat square determines the latter from the former. This proves the ray assertion for $p_jx$. The point and edge rays on $M$ were proved above. All these rays pass the contact tests, and no two are proportional since $b$ has full support and two incidence columns together use at most four rows.

With this choice of scales the matrix of directions is $QL$. A nonzero nonnegative dependence satisfies $Lw=c b$ with $c>0$. Taking $c=1$ instead of normalizing the sum of coefficients gives the claimed projective equivalence. The loops give full row rank and permit small positive weights on every other edge. The dimension of this face is exactly $46-14=32$. The all-loop solution and the $32$ solutions obtained by moving $\min(b_i,b_k)$ from both endpoint loops onto a single edge $ik$ already give $33$ vertices. In each case the positive incidence columns are independent, since at least one endpoint loop is absent when the edge is used.

For the full vertex count on this coordinate face we use the support criterion of Behrend \cite[Theorems~22 and~24 of the preprint]{bmatch}. A feasible vector is a vertex precisely when its positive columns are independent. A dependence permits a small two-sided change, and independence determines the weights on that support. Equivalently each connected component is a tree or has just one cycle, of odd length, including a loop. To see this, remove leaves successively. Two or more cycles give more columns than rows in a connected component, and an even cycle gives an alternating dependence. On an odd cycle the homogeneous equations force every coefficient to vanish. For integral $b$, leaf elimination leaves integral demands. A loop takes its remaining demand, and solving around an odd cycle gives half-integral weights.

These observations give a finite enumeration with no multiplicities. Double all demands. For each nonloop edge assign a nonnegative integer at most the smaller remaining demand at its ends. A dependent set of positive columns remains dependent in any extension and may be discarded. Once the incident edges of a vertex have been assigned, its remaining demand goes to its loop and must be even. The counts by support size are
\[
\begin{array}{c|rrrrrrr}
 \text{columns}&8&9&10&11&12&13&14\\ \hline
 \text{vertices}&123&4034&22546&39801&46083&49572&29158 .
\end{array}
\]
Thus the matching face has $191\,317$ vertices, of which $78\,785$ have integral weights before doubling. A second enumeration uses the parity of the doubled weights. The edges of odd weight have even degree at every vertex, and each component contains at most one cycle. Hence those edges form disjoint odd cycles. Assigning $1/2$ to each edge of such a collection and filling the remaining demands with nonnegative integers suffices. For each support of size $k$ retained in this enumeration, the corresponding height classes have rank $k-1$ modulo three, which proves independence up to the single rational relation. The two enumerations agree support by support.

These are distinct sources with the five-setting party labelled, by \Th{anc}. The coordinate face is proper. For example, the indicator of $\{1,3,5\}$ gives another common ray. The complement contains the spanning set $T$. After subtracting the plane on this cell, the squares on $\{1,3,9,11\}$ and $\{1,5,9,13\}$ force the three heights to agree. Its direction is distinct from the selected ones by $\ker Q=\R b$. In fact one more circuit is obtained from the all-loop solution by replacing one unit from each of the three point loops by one unit of $4[e_1+e_3+e_5]$. The new column and the remaining loop columns in degree coordinates are independent since the loops at $1$ and $3$ have disappeared. The full source face therefore has at least $191\,318$ vertices.

The restriction to these directions omits most of the inverse image. The following count separates the multiplicity of sources from that of measurement labels.

\begin{thm}[Sources and relabellings on the five-cube]\label{bigsource}
Let $L$ be the number of circuit sources of the displayed facet with the five binary measurements and their outcomes labelled. Let $O$ count their physical equivalence classes. Then
\[
 \begin{aligned}
 L-O&=9\,756\,643,\\
 L&\ge 5\,531\,989\,438\,687\,360,\\
 O&\ge 5\,531\,989\,428\,930\,717 .
 \end{aligned}
\]
Each physical class contains at most two of these labelled sources. Every class attaining this multiplicity has at most eight settings at the variable site.
\end{thm}

The proof in \app{fivecount} uses two independent constructions. First, triples of directions in each of the four setting cones yield more than $5\times10^{15}$ sources with twelve settings. Second, a source admitting two labellings must lie in the intersection of the source face with a relabelled copy. Restriction to the common tight words leaves only two nonidentity changes of labels after the contact inequalities are imposed. The two intersections are small enough for a complete count. In particular, the correction $L-O$ is exact even though the individual totals are unknown.

\subsection{Classification with three binary measurements on one side}\label{cubecomplete}

Fix three binary measurements at one party. Write $(m,3,q,2)$ for the scenario in which $B$ has $m$ measurements of $q$ outcomes each. We keep the parties distinguished. In particular we retain the three coordinates of the cube even when one of them is unused. Zhang \cite[Theorems~1 and 3]{zhang} gives the cutoff of five settings at $B$ and the resulting classification when both parties have binary outcomes. For general finite outcome sets at $B$, the positive-circuit enumeration of \texttt{7fff-zip} \cite{zip41} already reports the $41$ reduced classes and the bound of four distinct outcomes. Both \cite{zip41} and \cite{rongou} explicitly give $15$ circuit orbits. Their identification with the terminal classes is an immediate consequence of \Th{generation}. The proof uses the full cube throughout, including when the target has a proper set of tight words. For the connection with the Gale transform on the full cube, see \cite{rongou}.

\begin{thm}[Three-cube enumeration {\cite{zip41,rongou}} and inverse counts]\label{cubeclasses}
Up to relabelling and positive scaling, there are $41$ reduced facets with at least two active settings at $B$. The counts for two, three, four and five active settings are respectively $3,12,19,7$. No reduced setting has more than four answers. The $15$ circuit orbits are exactly the classes terminal at $B$.

For a representative with the cube labels fixed, $40$ classes have a unique circuit source. The exception is $\mathrm{C18}$, the facet of \sect{cubeinverse}. Its four sources belong to two orbits, three to $\mathrm{C19}$ and one to $\mathrm{C35}$.
\end{thm}
\begin{proof}
We give the finite enumeration, including the tests used to discard candidates. In lexicographic order on the cube use the rows $(1,x_1,x_2,x_3)$. Set the height to zero on $000,001,010,100$. The $58$ invertible four-row submatrices give $20$ different contact hyperplanes in the four remaining coordinates. Intersect every independent triple. Of the $104$ lines so obtained, test both directions of each by \eqref{plane}, keeping a direction precisely when the equations from its lower contacts have rank three. This gives $14$ rays with two maximal cells and $8$ with three. For each subset of two to five rays test for a one-dimensional kernel with strictly positive generator by the minors in \sect{seeds}. The counts in order of increasing size are $11,24,48,84$. Their sum is the $167$ labelled circuits of \cite{rongou}.

For each circuit form the nonnegative eight-entry columns $h_j-\Phi u_{ja}$ in \eqref{maker}, multiplying all of them by two after taking primitive integral weights. This clears all denominators since the absolute basis determinants are one or two. Perform the following operations.
\begin{enumerate}[leftmargin=*,nosep]
\item Partition the settings in every way into at least two blocks. In each block sum one column from each setting in all possible ways. Remove repeated sums and discard sums whose zero set has row rank less than four.
\item Independently in each block retain any subset of at least two of the surviving columns. For block sizes $d_i$ after this selection, keep the resulting table if the homogeneous tight rows have rank $4(1+\sum_i(d_i-1))-1$.
\end{enumerate}
Indeed, reversing the construction in \Th{generation} first merges settings, then deletes answers. Each final answer is a sum as above. Its contacts on tight words span by \Lem{ties}, so its zero set passes the first test. Allowing every partition can include extra candidates. All are admissible since the reference sum and all within-block differences are affine. Their entries are nonnegative, so the second test is necessary and sufficient. Of $61\,987$ candidates with repetitions, $721$ pass.

For each setting subtract the pointwise minimum from its columns and keep the sum $r$ of the subtracted minima as a separate vector. This description is intrinsic. Minimization over all answers recovers $r$, and varying one answer at a time recovers all within-setting differences, hence the columns with minimum zero. Divide all entries together by their positive gcd. For each of the $48$ cube symmetries, sort columns within settings and then sort settings. Take the lexicographic minimum of the pair consisting of $r$ and these lists. Equality of keys is thus equivalent to relabelling up to positive scale. Counting the keys gives the stated numbers, with $15$ keys already present before the partition step. The resulting keys are given in \texttt{anc/cube\_classes.json}. The slack of a key is $r(x)$ plus one entry at $x$ from each setting.

To count inverse images, keep the $167$ supports before taking the cube quotient. For each target and each answer, intersect the zero set of its column with $T$. At a given setting, retain a ray if each of these intersections lies in some maximal cell of the ray. The cell may depend on the answer. These are exactly the tests in \eqref{filter} by spanning. Take the union over settings, then count supports contained in this union by \Th{anc}. The resulting supports form $40$ singletons and one set of size four. For C18 the four supports have indices $63,65,72,146$ in \texttt{source\_faces.json}, starting at zero. The first three have four settings and the last has five. Their primitive sorted keys give the claimed orbits. C18 is the only key with a nonzero residual, as in \cite{zip41}. The example of \sect{cubeinverse} has a nonzero residual and is therefore this key up to relabelling.

The same inverse counts follow directly from the coefficient rows of \cite{zip41} by reconstructing the fan with integer determinants. For each of the $167\cdot41$ pairs, consider all target settings and answer functions at every source setting. An individual nonnegative summand can be discarded if it is positive at any zero of the target. Comparison of the remaining slack tables up to a positive factor gives exactly the same lists. In particular, the five-setting source of C18 uses a constant answer.
\end{proof}

A second enumeration uses the four Walsh characters of degrees two and three as the rows of a matrix $W$. Its kernel is exactly $V$. A nonnegative column $z$ with $Wz=Wh$ corresponds to a lower plane, and its zero set spans if and only if the columns of $W$ indexed by $\supp z$ are independent. Indeed a dependence is a nonzero affine function supported there. For each such support $S$, the condition $Wh\in\Span W_S$ imposes the contact equations. The span is an intersection of hyperplanes spanned by independent triples of columns, by extending $S$ to a basis. This gives another exhaustive ray search. Successive pair mergers and single deletions, with the tight words tested at each stage, yield the same $41$ keys.

\paragraph{Grouping heights and substituting answers.}
The distinction can be seen with three source settings. In our quotient coordinates let $a=(0,0,0,1)$ and $b=(0,0,1,0)$. The heights of C04 are $a,b,-a-b$, those of C02 are $a,-a$. Grouping the last two settings of C04 therefore gives the heights of C02. Computing all lower planes afresh recovers C02. But $-a$ is a fan ray, so $b$ and $-a-b$ cannot belong to its cone. In fact C02 is terminal, and Corollary~\ref{fixedmax} precludes \emph{any} such substitution at $B$ from C04.

For a quantitative comparison, take the $15$ circuit orbits as possible origins and the $40$ classes with $T=X$ as targets. Count an ordered pair if the source heights, weighted as in \eqref{maker}, can be partitioned into blocks whose sums are the target heights, up to cube relabelling, setting permutation and one common positive scale. This is the height step in \cite{zip41,rongou}. It allows the supporting planes to be chosen anew. For $T=X$ every target answer plane is then available by spanning. The following counts include identical pairs.
\[
\begin{array}{lrr}
\toprule
\text{Target settings at }B &\text{Matching heights}&
 \text{Substitution at }B\\
\midrule
\text{At most three}&90&15\\
\text{Any number}&131&40\\
\bottomrule
\end{array}
\]
For the first column we partition each circuit into at least two blocks in every possible way. Sum the weighted vectors in each block, divide the concatenated list by its common gcd and sort the vectors. Compare with the similarly normalized lists from the $48$ images of each target. For the second column the inverse counts above give one orbit per target. The difference measures the extra restriction imposed by using the original answers to realize a grouped height. Neither enumeration in \cite{zip41,rongou} requires this extra condition to list facets.

\paragraph{Restoring labels.}
For a reduced key let $O$ be the number of distinct images under the cube group after the two sorts. Let $d_i$ be its answer counts and $e_g$ the multiplicities of identical settings in the sorted key. For settings of sizes $q_1,\ldots,q_m\ge2$ the number of labelled facets from this key is
\begin{equation}\label{liftcount}
 \frac{O}{\prod_g e_g!}
 \sum_{j_1,\ldots,j_k\ {\rm distinct}}\prod_{i=1}^k
 \operatorname{surj}(q_{j_i},d_i),\qquad
 \operatorname{surj}(q,d)=\sum_{l=0}^d(-1)^l\binom dl(d-l)^q ,
\end{equation}
where $k$ is the number of active settings. This is the surjection count of \cite{zip41} with possibly unequal target alphabets. Assign each such setting to a distinct position, then assign its labelled outcomes onto the distinct columns. Inclusion-exclusion gives the displayed factor. Reduction recovers these choices up to permutations of identical settings. All the lifts are facets \cite{lift}. The one-setting case adds $6\sum_j q_j$ positivity facets by \sect{split}.

For a common alphabet size $q$, the multiplicity method of \cite{zip41} gives the class count by replacing each column by a positive number of copies, totalling $q$ per setting, and applying the same key test with repetitions. Inactive settings fill the remaining positions. Including positivity gives
\[
\begin{array}{c|r|r@{\qquad}c|r|r}
 (m,q)&\text{classes}&\text{facets}&(m,q)&\text{classes}&\text{facets}\\ \hline
 (2,3)&5&1\,260 &(3,4)&159&23\,973\,264\\
 (3,3)&25&252\,558 &(4,4)&766&2\,839\,034\,736\\
 (4,3)&80&9\,960\,696 &(5,4)&1\,262&75\,262\,840\,680\\
 (5,3)&115&125\,672\,490 &&&
\end{array}
\]
The $159$ and $80$ classes occur in the lists of Jesus and Zambrini Cruzeiro \cite{jesus}. For $(3,3,4,2)$, the $159$ classes and $23\,973\,264$ labelled facets are also reported in \cite{omar34,zain,xork,zip41,rongou}. The values $766$ and $1\,262$ for four outcomes and four and five settings, respectively, are given in \cite{zip41}. Our comparison of the coefficients, including those of the reduced representatives, is in \app{catalogues}.

\subsection{Face lattices and local processing}\label{pullback}

There are two natural equivalence questions for the list in \Th{cubeclasses}. One may forget the labels of the entire polytope and retain its face lattice. Alternatively, one may allow a measurement to supply answers to several settings in the original expression. We give separate criteria. For related symmetry questions, see the invariance groups of hierarchical models under genericity hypotheses in \cite{sei} and the local transformations in \cite{localmaps}.

\begin{thm}[Reconstruction from quadrilaterals]\label{faceiso}
Suppose each party has at least two settings and each setting at least two outcomes. Every isomorphism of the face lattices of two full local Bell polytopes satisfying these conditions is induced by relabelling parties, settings and outcomes. In fact the vertices, edges and quadrilateral two-faces suffice.
\end{thm}
\begin{proof}
First, two words differing at two or more parties span an edge. Penalize every answer outside the two prescribed ones at each setting. At each differing setting encode the two allowed answers by their word of origin. For every pair of differing settings at distinct parties additionally penalize unequal codes. These penalties are admissible. The graph of comparisons on the differing settings is complete multipartite and connected, so exactly the original two words have zero penalty.

Consider opposite vertices of a quadrilateral two-face. They do not span an edge, so they differ only at a single party. The diagonal intersection is a strict convex combination of each opposite pair. Every other party's deterministic marginal at that point is extreme, forcing the same marginal at the other two vertices. Thus the face lies in a fibre with all other parties fixed. That fibre is a face, exposed by the fixed marginals, and is affinely a product of simplices. Its quadrilaterals are products of two edges in distinct factors, all other factors fixed. Conversely every such product is a two-face of the full polytope. In particular every change at a single setting occurs along an edge of a quadrilateral.

Keep only the edges on these quadrilaterals. The resulting graph joins words differing at exactly one setting. Its maximal cliques are the lines varying one coordinate. Identify edges in a common line or on opposite sides of an induced four-cycle of this graph, and take the transitive closure. These classes recover the settings. Indeed an induced four-cycle must alternate changes in two coordinates, and parallel lines are connected by changing the other coordinates one at a time. Deleting the edges of one class gives the level sets of its coordinate as connected components, hence recovers its outcome labels. Finally two different settings belong to the same party exactly when they occur together in a quadrilateral \emph{face}. This reconstructs the whole word labelling up to the stated permutations. The vertices determine every face.
\end{proof}

In particular, for lifts to a common scenario satisfying the hypotheses, an incidence isomorphism induces a physical relabelling. When the parties have designated roles, we require it to respect those roles. Deleting unused settings and identifying repeated answers then gives the same reduced class. We treat party exchange separately below. The same conclusion holds for projective equivalences of the ambient polytopes. The hypothesis concerns the faces of the ambient polytope. Incidences internal to a facet alone are insufficient for this argument.

\paragraph{One use of a local device.}
Write $S\to F$ if the slack $S$ pulls back to a positive multiple of $F$. At each party, each setting in $S$ reads one setting of $F$ and applies a function to its answer. Constant functions are allowed. We permit exchange of parties when specified. The arrow points from the expression being evaluated to the expression obtained by substitution. It is opposite to the map on behaviours.

Shared randomness and stochastic local processing do not enlarge this test for a facet target. Indeed an average of nonnegative slacks lying on an extreme ray has a nonzero summand on the same ray. The local maps admit a finite deterministic decomposition \cite[Propositions~1--4]{localmaps}. Even allowing an arbitrary affine map of each individual party's product of probability simplices into the corresponding source product gives the same test. To see this, take the probability vector of one requested source setting. On words each entry is a sum of single-coordinate functions and a constant. Subtract their respective minima, leaving a nonnegative constant vector. Normalization forces the sum over output entries for each coordinate to be independent of its input answer. These sums and the mass of the constant vector are probabilities of choosing the coordinate or the constant. Normalize positive-mass terms to stochastic answer maps. Sample the choices for all requested settings in advance.

For reduced facets mutual convertibility gives only relabelling, in accord with the interconvertibility analysis of \cite[Proposition~21]{localmaps}. Indeed every active target setting must be read, and the tuple of functions reading it must separate its outcomes. Thus the total number of settings cannot increase. Equality forces one read per setting. The total number of outcomes then cannot increase either, with equality only for bijections. These arguments concern pullbacks of the entire slack, without subtracting a new local minimum.

The ridge maps in \cite{zip41,rongou} compare facets of one ambient polytope by the codimension of their intersection. Here an arrow compares scores in possibly different scenarios. The channel tests of \cite{rongou} concern locality of a set of behaviours after a prescribed channel.

\begin{thm}[Conversions on the three-cube]\label{order}
Among the $41$ keys in \Th{cubeclasses}, $29$ are completed tables in the sense of \cite[Theorem~2]{zfinite}. The relation $\to$ contains $99$ strict ordered pairs, with $47$ covers. Allowing exchange of the two sites adds no pair. There are $14$ maximal classes, namely the circuit sources other than CHSH. Every class maps to CHSH. If the cube side permits only relabelling and all other substitutions are at $B$, the counts are $59$ strict pairs, $32$ covers and $15$ maximal classes. Deleting C01 and C18 from the undirected cover graph leaves $14$ connected components.

The following table lists all strict predecessors of nine selected completed tables. An arrow into a row denotes a substitution in its predecessor. A dash means the set is empty.
\[
\begin{array}{c|c|c|c}
 \text{key}&\text{outcome counts at }B&(\dim L(h_j))_j&
       \text{strict predecessor}\\ \hline
 \mathrm{C23}&(2,2,2,4)&(1,1,1,2)&\mathrm{C35}\\
 \mathrm{C32}&(2,3,3,4)&(1,1,1,2)&\mathrm{C40}\\
 \mathrm{C33}&(2,3,3,4)&(1,1,1,2)&\mathrm{C39}\\
 \mathrm{C36},\mathrm{C37}&(2,2,2,2,3)&(1,1,1,1,1)&\text{--}\\
 \mathrm{C38},\mathrm{C39}&(2,2,2,3,3)&(1,1,1,1,1)&\text{--}\\
 \mathrm{C40}&(2,2,3,3,3)&(1,1,1,1,1)&\text{--}\\
 \mathrm{C41}&(2,3,3,3,3)&(1,1,1,1,1)&\text{--}
\end{array}
\]
\end{thm}
\begin{proof}
We describe the finite tests in terms of the canonical keys of \sect{cubecomplete}, including the residual vector. A completed table has zero residual and each list consists of \emph{all} vertices of its fibre. Conversely these conditions on a facet give a completed extreme lift. Indeed, for a table with zero residual the nonnegative terms of any lift vanish together on a tight response above each cube word. Each list thus has pointwise minimum zero and the lift is unique by the difference argument of \Th{cubeclasses}. A decomposition of the lift would map to proportional slacks, forcing proportional lifts by uniqueness. To test the condition, let $z$ be $W$ times any column of the setting. Solve $Wy=z$ on each independent four-column basis, retaining nonnegative solutions and removing repeats. Smaller independent supports extend to bases. Intersect the spans of the columns of $W$ indexed by the positive supports of these vertices. This gives $L(h_j)$ in quotient coordinates by the contact equations. The dimensions in the display and the count $29$ follow by these tests. The table orders the settings by answer count and then by dimension. In all nine cases the sum of the dimensions is five and the addition map in \eqref{addition} has rank four.

For the conversion test write the source as $r(x)+\sum_i c_{i,b_i}(x)$ with $r,c\ge0$. In each orientation of the target write $(a,b)$ for its two local words. Enumerate ways $\alpha$ of supplying the three source bits from $a$. Each bit is constant or a nonconstant Boolean function of a single answer. Ignore inactive target positions of $a$ and require the resulting map to separate all reduced words. For a tight target word we must have $r(\alpha(a))=0$. For a source setting $i$ to read target setting $j$, each target answer $v$ must admit a source answer $t$ satisfying
\[
 c_{i,t}(\alpha(a))=0\quad
 \text{whenever there exists } b\text{ with } b_j=v,\quad F(a,b)=0 .
\]
The choices for different $i$ and different $v$ are independent. Keep a choice with a positive entry somewhere on the image if one exists. Require that at least one selected term or the residual be nonzero there. These conditions are sufficient, since the substituted sum is admissible, nonnegative and vanishes on the target face. The annihilator has dimension one. Inactive coordinates may be fixed in advance by restricting the required identity. This enumeration gives $140$ ordered pairs including the diagonal. For a cover remove a strict pair whenever a distinct intermediate key occurs. Witness maps and the fibre tests are recorded in \texttt{anc/conversions.json}.

For an independent check of the nine rows, exchange is impossible because three source bits cannot read four or five active settings. The fixed-side substitution is a signed permutation. Every target cube word admits a tight response. Thus the source residual is zero and no active source setting can be constant under substitution. Indeed an identically zero column would force every other column of that setting to be affine and zero on a spanning set, contradicting reduction. Partition the source settings by the target settings read. In each block take all sums of one column per setting with spanning zero set. Each selected target column must occur, by \Lem{ties}. Conversely each such sum differs from the selected columns in its block by an affine function. The selected columns have minimum zero at every word, so every such nonnegative sum is a lower-plane residual for the same height. Its spanning zeros and completeness force its inclusion. Hence comparing these lists for all partitions is exact. This gives the same predecessors.

An equivalent test compares the full scores. Reduce the target in either orientation and write its slack as $r_F+\sum_j c_{j,b_j}$, with each list of columns having pointwise minimum zero. For a first-side readout $\alpha$, partition the source settings on the other side by which target setting they read, assigning a constant readout to any block. Every block must be nonempty. Let $M_j$ consist of all sums of one pulled-back column per source setting in block $j$. For scale $n$, the remaining test is
\[
 d_j+n c_{j,v}\in M_j\quad\text{for every }j,v,\qquad
 \sum_j d_j=n r_F-r_S\circ\alpha .
\]
Indeed the differences within each list determine the columns up to the common translation $d_j$. Conversely every selected sum specifies the readouts independently at that answer. The translations are nonnegative by the pointwise minimum convention. For primitive integral scores, $n$ is an integer by the gcd of the target scores, with $1\le n\le\max S/\max F$. Trying all these scales gives $140$ pairs in the fixed orientation and $42$ with exchange. The latter are the $41$ pairs ending at C01 and the diagonal at C04. The lists agree pair by pair with the first test.

Except for C01, all targets use the three cube bits. An injective reading by three bits is then a signed permutation. Corollary~\ref{fixedmax} excludes every strict predecessor of C01 under substitution at $B$ alone. Thus the unrestricted order adds exactly the $40$ strict pairs ending at C01, of which $15$ are covers. This proves the restricted counts as well.

Finally remove C01 and C18. Along any remaining arrow the unique source orbit is unchanged, by composition. Every remaining key is joined to its source by a chain of covers. Such a chain cannot pass through either deleted key, since the only strict image of C18 is C01. Each of the $14$ source orbits remaining after the deletion therefore gives one component. Their sizes in increasing order are
\[
 1,1,1,1,1,1,2,3,3,3,4,4,6,8 .
\]
\end{proof}

\paragraph{Three explicit substitutions.}
Number the answers from zero in each canonical list. The following maps specify the source inputs as functions of a target cube word $(x,y,z)$ and target answers $(p,q,r,s)$. A string in brackets is indexed by $s$. For instance $[0101]_s=s\bmod 2$.
\[
\begin{array}{c|c|l}
 S\to F&\text{cube word}&\text{source answers}\\ \hline
 \mathrm{C35}\to\mathrm{C23}&(x,y,z)&(p,q,[0101]_s,r,[0011]_s)\\
 \mathrm{C40}\to\mathrm{C32}&(x,z,y)&(p,[021]_q,[0101]_s,r,[1102]_s)\\
 \mathrm{C39}\to\mathrm{C33}&(x,y,1-z)&(p,[0011]_s,q,[0101]_s,r)
\end{array}
\]
All three substitutions have scale one. In particular C23 comes from the known $I_{3522}$ in \cite[arXiv v4, Eq.~(A2)]{qvb}. Write $X_i=2x_i-1$ for the three cube coordinates and $Y_j=2b_j-1$ for the five C35 answers. Substitution of $(X_1,-X_2,-X_3)$ and $(-Y_1,Y_3,-Y_5,-Y_2,Y_4)$ in that order gives $6-I_{3522}=4F_{\mathrm{C35}}$. The four-outcome setting therefore supplies both the second and third binary observables of the published expression. This identification is one-way. It imposes a common measurement for these two readouts and need not preserve a quantum maximum.

\begin{cor}\label{alphabet}
Even allowing arbitrarily many settings on either side, no valid bipartite binary-outcome inequality gives any of the nine rows except C23 by this processing.
\end{cor}
\begin{proof}
More generally fix the target and allow arbitrary source alphabets on the side that reads its cube. For a prescribed list of source alphabets opposite the cube there is a valid source if and only if those alphabets contain, up to setting permutation and enlargement, the answer counts of some predecessor in the fixed orientation, allowing the target itself. Indeed perform the cube-side substitution first. Decompose the resulting valid inequality on the cube and the prescribed alphabets into facet slacks. After the second substitution a nonzero summand must be proportional to the target. Positivity can give only zero or a product of local events, so this summand reduces to one of the $41$ classes. Conversely a predecessor can be lifted to the prescribed alphabets. The table gives the claim.
\end{proof}

\section[The sharp setting cutoff]{The sharp setting cutoff for full locality}\label{cap}
The rank of the fixed response matrix bounds the size of a positive circuit. This bound on the number of active settings is attained by facets and is sharp for the detection of quantum nonlocality. The outcome alphabet may depend on the party and on the setting.

\begin{thm}\label{sharp}
Suppose each remaining party has at least two settings with at least two outcomes each, and there is at least one remaining party. The largest possible number of active settings of $B$ in a facet is
\begin{equation}\label{cut}
 K=N-D+1 .
\end{equation}
Binary settings at $B$ suffice. A nonsignalling behaviour is fully local if all restrictions to at most $K$ settings of $B$ are fully local. The cutoff is sharp even for finite-dimensional quantum behaviours. With $K$ binary settings at $B$, the witness can be chosen so that deleting one setting or merging two outcomes of one setting, at any party, sends it to the relative interior of the smaller local polytope.
\end{thm}

The upper bound follows from \eqref{maxm}. Each facet tests a restriction involving at most $K$ settings. Equivalently, consider distributions on $X$ that reproduce the fixed-party marginal. The equations for this marginal have rank $D$, so the affine dimension is at most $N-D$. For each setting of $B$, admitting a local extension to that setting defines a convex subset. A common distribution suffices, since conditional on the joint word one can sample all the answers of $B$ independently. Helly's theorem gives the same cutoff. This extends the bipartite common-distribution argument \cite{pir,zhang,sr,cgcut} by using the joint response matrix of the separate laboratories.

For a single fixed party with $X_0$ measurements of $A$ outcomes, the construction of Zambrini Cruzeiro and Gisin \cite[Proposition~4 and Sections~7--10]{cgcut} attains $A^{X_0}-X_0(A-1)$. To handle several fixed parties we must work in the tensor product of their separate evaluation spaces. The next criterion expresses facetness in terms of a partition of the joint response set. The construction of the partition and the verification of a quantum violation use different properties of its cells.

\subsection{A partition construction}
For a partition of $X$ into cells $S$, seek $f_S\in V$ with
\begin{equation}\label{rigid}
 f_S|_S=1,\qquad f_S|_{X\setminus S}\le0,\qquad
 \rank\Phi_{\{f_S=0\}}=D-1 .
\end{equation}
Write $b_S$ for the binary answer of $B$ at the setting labelled by $S$. Then
\begin{equation}\label{part}
 F=1-\sum_S b_S f_S
\end{equation}
is valid. At $x\in S$ exactly the column $f_S$ is positive, with value one. Write a tight-row annihilator as $q(x)-\sum_S b_Sg_S(x)$. When $f_S(x)=0$, flipping $b_S$ preserves tightness, so $g_S$ vanishes on the zero set of $f_S$. Its rank in \eqref{rigid} gives $g_S=\lambda_Sf_S$. At $x\in S$ a tight response has $b_S=1$ and all strictly negative columns switched off, hence $q(x)=\lambda_S$. Conversely, any $q\in V$ constant with value $\lambda_S$ on each cell gives such an annihilator. The tight codimension is therefore exactly the dimension of the space of functions in $V$ constant on each cell. It suffices to arrange $N-D+1$ cells for which these functions are the global constants.

We give three constructions for \eqref{rigid}. All vertices used below can be obtained by choosing independent tight rows, solving their equations and checking the remaining finite inequalities. The polyhedra have no lines since the evaluation rows span.
\begin{enumerate}
\item For a singleton $\{v\}$ take a vertex of $f(v)=1,\ f(x)\le0$ elsewhere in $V$. One feasible point is one minus the number of mismatches with $v$. This nonempty polyhedron has no line and hence has a vertex. Its active equations together with $f(v)=1$ have rank $D$. The zero rows have rank at least $D-1$ and cannot have rank $D$, since the nonzero $f$ vanishes on them. This proves \eqref{rigid}.
\item For a line with one setting free, delete that setting, isolate the resulting singleton, and lift back. Let $i$ own the deleted setting. The old zero rows project to a spanning set in the evaluation space of the parties other than $i$. Otherwise a nonzero function of those parties alone would vanish on every old zero row and hence be proportional to the singleton function. This is impossible because the singleton function depends on another setting of $i$, since $i$ had at least two settings. For an annihilator of the lifted zero set, the difference between two restored answers depends only on the other parties and vanishes on those projected rows. It is therefore zero. The annihilator is independent of the restored setting and proportional to the old singleton function, proving the required new zero-set rank.
\item To isolate an old cell on a single word $y^*$ of a new party $Y$, put $d_i=\one[y_i\ne y_i^*]$. Take a vertex $h\in V$ of $h\ge0,\ h\ge f_S$ (the constant one is feasible), and use
\begin{equation}\label{layer}
 \widehat f=f_S(1-d_1)-h\sum_{i>1}d_i .
\end{equation}
This equals one on $S\times\{y^*\}$ and is nonpositive elsewhere, by $h\ge f_S$ when $d_1=0$ and by $h\ge0$ when $d_1=1$. An annihilator of its zero set restricts to $\lambda f_S$ at the base word. Changing setting one alone makes \eqref{layer} identically zero, so each nonreference increment there is $-\lambda f_S$. With unmentioned increments set to zero, consider an increment at $i>1$. The zero rows with $d_i=1,d_1=0,h=f_S$ fix its value to $-\lambda f_S=-\lambda h$. The rows with $d_i=d_1=1,h=0$ fix it to zero, again $-\lambda h$. At a vertex of $h\ge0,h\ge f_S$, the evaluation rows where $h=0$ or $h=f_S$ span $V$. They therefore determine the whole increment as $-\lambda h$. Only the common scale remains, proving \eqref{rigid}.
\end{enumerate}

\subsection{Initial partitions}
If a remaining party has $s\ge3$ settings, start with it alone. We use the cyclic lines of the uniform construction \cite{cgcut,hecut,brox} with the length of each line now determined by its own alphabet. Designate two symbols $0,1$ in each alphabet. For each setting $i$ take the line with $i$ free, its cyclic predecessor equal to $1$ and the remaining positions zero. The lines are disjoint because two different free coordinates give conflicting specified coordinates. Take all leftover words as singletons. Use one minus the number of mismatches on the fixed positions of each cell. Its single-mismatch zero words force the fixed-coordinate costs of an additive annihilator to agree. A line has at least two fixed coordinates, and comparing its zero words forces all free-axis increments to vanish. This verifies \eqref{rigid}. Constancy on the lines removes every setting dependence from an additive function. Replacing the $q_i$ singletons of line $i$ by one cell loses $q_i-1$ cells, giving total loss $\sum_i(q_i-1)=D-1$. The zero word is a singleton.

If every remaining party has two settings and there are at least two parties, start with two such parties and binary outcomes. Read the word $a,b,c,d$ as a binary integer in that order, with the first party owning $a,b$. The rows in Table~\ref{seedtable} are columns of the Bell inequality \eqref{part}.
\begin{table}[ht]
\centering
\caption{An eight-setting seed for two remaining parties. The entries are coefficients in the displayed monomial basis.}\label{seedtable}
\begin{tabular}{rrrrrrrrr@{\hspace{15pt}}l}
\toprule
$1$&$c$&$d$&$a$&$ac$&$ad$&$b$&$bc$&$bd$&Positive cell\\\midrule
1&$-1$&$-1$&$-1$&1&1&$-1$&1&1&$\{0,15\}$\\
0&0&1&0&0&$-1$&0&0&$-1$&$\{1,3\}$\\
0&1&$-1$&0&$-1$&1&0&$-1$&1&$\{2,13\}$\\
0&0&0&0&0&0&1&$-1$&$-1$&$\{4,12\}$\\
0&0&0&0&1&$-1$&0&$-1$&1&$\{5,10\}$\\
0&0&0&0&0&$-1$&0&1&0&$\{6,7,14\}$\\
0&0&0&1&$-1$&0&$-1$&1&0&$\{8,9\}$\\
0&0&0&$-1$&1&1&0&$-1$&0&$\{11\}$\\\bottomrule
\end{tabular}
\end{table}
Substitution of the sixteen words gives unit positive values and zero-set rank eight in every row. Subtracting one evaluation row per cell from the others and deleting the constant column gives an eight by eight matrix of determinant of magnitude one. This verifies the two requirements.

To enlarge any of these four alphabets, call its setting $A$, the other setting there $B_0$, and the opposite party's settings $C,D'$, with alphabet sizes $c,d$. Choose an old singleton $(a_0,b_0,y_0)$, where $y$ denotes the opposite word. Add a letter $\star$ at $A$. Enlarge the chosen cell by copying $a_0$ to $\star$ in its column.

\paragraph{Rank under alphabet extension.}
The old zero rows of this singleton column at $A=a_0$ span the opposite party's affine-function space. Otherwise a nonzero function $q(y)$ vanishing on their projection would make $\one[A=a_0]q(y)$ an annihilator of every old zero row. It would be proportional to the singleton column. On $A=a_0$ that column changes between $b_0$ and another $B_0$ answer at $y_0$, whereas $q$ is independent of $B_0$, a contradiction. An annihilator after copying restricts on the old alphabet to a multiple of the old column. Subtract that multiple of the copied column. The residual is only an increment from $a_0$ to $\star$, a function of $y$ alone, and the spanning zero rows force it to vanish. Thus the copied column has zero-set rank equal to the new dimension minus one.

For each other column $f$, set
\[
 f(\star,b,y)=f(a_0,b,y)-H(y)
\]
where $H$ is a vertex of the inequalities $H(y)\ge f(a_0,b,y)$ for every $b,y$ in the space of opposite-party affine functions. The constant one is feasible and the polyhedron has no line. The new layer has no positive entry. After subtracting the forced multiple of the extended column, an annihilator again has only a new-letter increment depending on $y$. The active equalities at $H$ give new zero rows whose $y$ evaluations span the opposite-party space. They force the increment to vanish. Every extended old column therefore satisfies \eqref{rigid}.

At $\star,b_0$ put a line free in $C$ with $D'$ different from its value in $y_0$. At $\star,b_1$ for $b_1\ne b_0$ put a line free in $D'$ and fix any $C$ answer. The lines are disjoint and avoid the new point of the enlarged old cell. Isolate them by the line construction and fill all other vacant words by singletons. A function constant on every cell is constant on the old domain. Its increment to the new layer depends only on $y$. The two lines remove respectively its $C$ and $D'$ dependence, and the enlarged cell fixes its remaining constant to zero.

Of the $|B_0|cd$ new words, one joins an existing cell, the two new lines use $c+d$ words and contribute two cells, and all others give singletons. The cell-count increase is therefore $|B_0|cd-(c+d-1)$, exactly the increase in $N-D$. The chosen old singleton ceases to be a singleton, so the net singleton increase is $|B_0|cd-c-d-2\ge2$. Further alphabet extensions remain possible.

\subsection{Adding parties}
Suppose a partition with the required properties has $s_0>0$ singletons. Add a party $Y$ with $s\ge2$ settings, $N_Y$ words and affine dimension including constants $D_Y$. On each of $D_Y$ independent word layers place a copy of the old partition, permitting separate relabellings of old answers in each layer. Isolate each nonsingleton there by \eqref{layer}. Temporarily make all remaining words singletons.
\begin{itemize}
\item For $s\ge3$, use the all-zero word and all single changes as basis, with a common old singleton $x_*$. At $x_*$ insert the cyclic lines just described in $Y$. Each line meets a basis layer only at its single-change word. Its other points lie on unused layers. It therefore uses only singleton cells. The zero layer is untouched and serves as a witness layer.
\item For $s=2$, take the words $(a,0),(0,b)$ for $a,b\ne0$, and $(1,1)$. These $D_Y$ rows are independent. Indeed, if $c+u_a+v_b$ with $u_0=v_0=0$ vanishes on them, the first two groups give $u_a=v_b=-c$ and the last word gives $c=0$. Relabel an old singleton on the first group of layers to the same $x_1$ and on the second to the same $x_2\ne x_1$. At these two old words insert respectively the lines $(*,0)$ and $(0,*)$, using only singleton cells. They are disjoint in the joint word space because $x_1\ne x_2$, even though both use the previously unused $Y$ layer $(0,0)$. The witness layer $(1,1)$ is untouched.
\end{itemize}
Use the line construction and fill the remaining singletons. On the witness layer use \eqref{layer} even for singletons. The loss of cells is $D_Y(D-1)+D_Y-1=DD_Y-1$. The new singleton count is
\[
 (N_Y-D_Y)N+D_Ys_0-\sum_i q_{Yi}\ \ge\ (N_Y-D_Y)N+1-s>0
\]
by $N_Y-D_Y\ge\binom{s}{2}$ and $N\ge4$. Write a function in the enlarged $V$ in an old-party basis with coefficients that are affine functions of $Y$. On each basis layer, cellwise constancy forces the coefficients of the nonconstant basis functions of the original parties to vanish. The $D_Y$ layers are independent, so these coefficients vanish identically. Only the dependence on $Y$ remains. The inserted lines force all its setting increments to vanish, giving a constant function. The zero-set ranks follow from the isolation constructions, and the positive singleton count permits the next step. This completes the recursion.

If there is only one remaining party with two settings $u,v$, put $A=\one[u\ne0]$, $C=\one[v\ne0]$ and use the direct formula
\[
 A-b_*(A-C)-\sum_{i,j\ne0}b_{ij}(\one[u=i]+\one[v=j]-1).
\]
The positive parts sum to $A$. For the star column the ties are $(0,0)$ and the rectangle $u,v\ne0$. An additive function vanishing there is proportional to $A-C$. For column $(i,j)$ the tie rectangles are $u=i,v\ne j$ and $u\ne i,v=j$. They force each summand to be constant off its singled-out answer and leave just the displayed difference up to scale. In an annihilator the reference term vanishes at $u=0$ for all $v$, so depends only on $u$. The words $u\ne0,v=0$ force the common nonzero-branch scale and $u=i,v=j$ fix each remaining column. This gives $1+(q_u-1)(q_v-1)=K$ settings.

\subsection{Quantum sharpness}
For a uniform alphabet and a single fixed party, quantum sharpness is treated by He, Brox, Nasser and Levin \cite{hecut,brox,nasser,levin2026comment}. Lean developments for this statement are available in \cite{delfin,mksharp}. We use the mixing argument of \cite{hecut,nasser,levin2026comment} and the spectral choice of Bell-pair measurements in \cite{levin2026comment}. We must also control the additional fixed parties, unequal outcome sets and the relative interior after restriction.

Let $P=(I+Z)/2$ and $Q=(I+X)/2$, where $Z,X$ are Pauli matrices. Use the state $\ket{\Phi^+}=(\ket{00}+\ket{11})/\sqrt2$. At a retained setting of $B$, choose the transpose of the positive spectral projection of its column operator $C$. Its contribution is $\Tr(C_+)/2$ since $\av{C\otimes B}_{\Phi^+}=\Tr(CB^T)/2$. At all other settings take the zero effect. The four operators $\pm(P+Q-I)$ and $\pm(P-Q)$ have eigenvalues $\pm1/\sqrt2$, so each contributes $\sqrt2/4$. A rank-one projection contributes $1/2$.

\begin{itemize}
\item In the cyclic partition keep answers $0,1$ at the first two settings, with answer-one effects $P,Q$. At every other setting give answer zero deterministically. The line free at the second setting meets this square in the edge with first bit one. The two points with first bit zero lie in different cells, each fixing both active coordinates. The three column operators on the square are $P$, $I-P-Q$ and $Q-P$. The slack is $1-1/2-2\sqrt2/4=(1-\sqrt2)/2$.
\item In Table~\ref{seedtable} set $(c,d)=(0,1)$ and use $P,Q$ at $a,b$. Rows $2,3,5,7$ restrict respectively to $I-P-Q$, $P+Q-I$, $Q-P$, $P-Q$. The slack is $1-\sqrt2$.
\item For one fixed party with two settings use only answers zero and one, with effects $P,Q$ for one. Keep $b_*,b_{11}$. Their columns are $P-Q$ and $P+Q-I$, with reference expectation $1/2$. This gives $(1-\sqrt2)/2$.
\end{itemize}
An alphabet extension preserves the old values by assigning zero effect to the new answer and switching off the new columns. When a party is added, use the deterministic word of the witness layer. The columns retained there agree with the old ones by \eqref{layer}, up to the stated outcome permutations.

For a maximal facet, no two outcomes of an old setting can agree. If they did, their merger would preserve the facet and all $K$ settings at $B$, yet decrease the upper bound \eqref{maxm} by
\[
 \prod_{j\ne i}N_j\prod_{t\ne s}q_{it}-\prod_{j\ne i} D_j>0
\]
for a merger at setting $s$ of party $i$. Here $N_j,D_j$ denote the individual factors of \eqref{ND}. The product over the other settings of $i$ is at least two, and $N_j\ge D_j$ for every other party, so the displayed decrease is strictly positive. The rank bound \eqref{maxm} applies after a merger even if a one-outcome setting must then be removed. Equivalent outcomes have identical score functions, so choosing representatives preserves all $K$ active settings at $B$. The decrease contradicts the bound. In particular no old setting is inactive.

Take a relative interior point $p$ of the facet, for example the mean of a spanning set of tight vertices. Under any indicated deletion or merger the local polytope maps onto the smaller local polytope. If the image of $p$ lay on its relative boundary, pull back a proper supporting affine function vanishing there. It is nonnegative on the original local polytope and vanishes at $p$, so it vanishes on the whole original facet and is proportional to its slack. A pulled-back deletion inequality is independent of the deleted setting. A pulled-back merger inequality has equal scores for the merged answers. Either contradicts the activity or distinguishability proved above. Thus every image is relatively interior.

Let $q$ be the violating strategy and put $p_\epsilon=(1-\epsilon)p+\epsilon q$. Its original slack is $\epsilon F(q)<0$. Both endpoints of each projected segment lie in the affine hull of the smaller local polytope, because the projected behaviours are nonsignalling. The image of $p$ thus has a neighbourhood in that affine hull containing a short initial segment. Taking the minimum of the finitely many positive segment lengths in the parameter $\epsilon$ gives a common $\epsilon>0$ for which all images remain relatively interior and local. A finite shared classical flag implements the mixture. Its nonlocal branch uses one entangled qubit pair. This proves \Th{sharp}. The test is for full locality and makes no claim of genuine multipartite nonlocality.

Single-setting spectators can be removed before computing the cutoff, by conditioning on their joint outcomes. If none of the remaining parties has two settings there is no nonlocality to detect. For any prescribed number of outcomes at $B$ above two, split a binary outcome with positive probabilities. A deletion remains local by local postprocessing, while the full behaviour remains nonlocal because merging the new outcomes recovers the witness. The outcome-merger conclusion in \Th{sharp} concerns binary measurements at $B$. Splitting an outcome to enlarge this alphabet necessarily creates a merger that recovers the nonlocal point.

\section[Maximality under outcome extension]{Bipartite binary facets maximal under outcome extension}\label{binary}
A reduced facet is saturated at a site if all its maximal lower planes there occur as answers. Equivalently, no distinct outcome can be added at that site while preserving the old scores and facetness. For binary bipartite facets, simultaneous saturation at both sites determines the coefficients up to equivalence, for arbitrarily many settings. The family in the following characterization is due to Collins and Gisin \cite{collins}, with facetness proved by Avis and Ito \cite{avis}.
\begin{thm}\label{binarythm}
Let a bipartite binary-outcome facet have at least two active settings per party. After deletion of inactive settings it is saturated at both parties if and only if it is equivalent to
\begin{equation}\label{imm}
 \sum_{i,j=1}^n M_{ij}P(11|ij)-\sum_{i=1}^n(n-i)P_A(1|i)-P_B(1|1)\le0,
 \qquad M_{ij}=\one[i+j\le n+1]-\one[i+j=n+2]
\end{equation}
for some $n\ge2$. Thus there is one class at every such $n$.
\end{thm}
For the three-setting case take the first outcome of each successive pair of rows and columns in Froissart's preprint \cite[LPC 81-01, p.~11, Eq.~(21)]{froissart} as the indicator $a_i$ or $b_j$. On deterministic words his left side is
\[
 a_1(b_1+b_2-b_3)+a_2(b_1+b_3)+(1-a_2)(1-b_2)+a_3(b_2-b_1).
\]
Set $x=(a_2,a_1,a_3)$ and $y=(1-b_2,1-b_1,1-b_3)$. This expression equals $2x_1+x_2+y_1-x^{\mathsf T}My$, exactly the slack in \eqref{imm}. Equality on words gives equality throughout the affine hull.

The same case occurs in the enumerations of Pitowsky and Svozil \cite{pitowsky} and \'{S}liwa \cite{sliwa}. It remains to recover the matrix for general $n$ from saturation. We also give a direct rank calculation for the converse.

\subsection{A cube and its low-degree characters}
Write the slack in signs as
$F=C+\alpha^Tx+\beta^Ty+x^TMy$, with $M$ temporarily arbitrary. At a binary setting the two planes of the height must each win strictly somewhere by the spanning-contact property. They exhaust the maximal lower planes exactly when their tie hyperplane cuts no cube edge in its relative interior with strict opposite signs at the ends. Indeed, along a cut edge the interpolation of the two lifted endpoints lies strictly above the maximum of the planes at the crossing, and the lower envelope of the lifted vertices is forced to equal that interpolation on the edge. In the absence of a cut, both half-cubes have only original vertices, so interpolation separately on them suffices.

This is the split criterion for a polytope \cite{hjsplit}. The classification of cube splits is due to Herrmann \cite[Proposition 3.15]{cubeclass}. We include the short argument needed here. All nonzero coefficients of a splitting hyperplane have the same absolute value. After flips and changing to bits write it as $\sum w_i t_i=b$ with $w_i>0$. Remove a largest weight $w$. No remaining subset sum lies in $(b-w,b)$. Since there are strict points on both sides, the empty and full remaining sums give $0\le b-w$ and $\sum_{\rm remaining} w_i\ge b$. Any path from the empty set to the full remaining set adding one element at a time must jump exactly from $b-w$ to $b$. A smaller weight would be absent or present at both ends of this step. Adding it at the lower end or removing it at the upper end gives a contradiction.

Join row $i$ to column $j$ if $M_{ij}\ne0$. This bipartite graph is connected. Disconnected components, including any pure local terms, could each be shifted by their own minimum to decompose the slack into nonnegative summands. After common scaling all nonzero entries are $\pm1$, every degree $k$ is at least two, and the bias of such a line belongs to $\{2-k,4-k,\ldots,k-2\}$. Optimizing each side separately gives
\begin{equation}\label{abs}
 \sum_j|\beta_j+\textstyle\sum_i M_{ij}x_i|=C+\alpha^Tx,\qquad
 \sum_i|\alpha_i+\textstyle\sum_j M_{ij}y_j|=C+\beta^Ty .
\end{equation}

For independent uniform signs the degree-one and degree-two Walsh coefficients of $|b+\sum_{i=1}^k z_i|$ are
\[
 f(k,b)=\E\sgn(b+\textstyle\sum_{i=1}^{k-1}z_i),\qquad
 w(k,b)=\pr(\textstyle\sum_{i=1}^{k-2}z_i=-b)>0.
\]
Indeed the first discrete difference is a sign and the second an indicator, with each difference divided by two. The degree-three coefficient is $-wb/(k-2)$ when $k>2$. The degree-four coefficient at $b=0$ is $-w/(k-3)$ when $k\ge4$. These follow by taking one or two signs on the conditioned layer, whose mean and pair moment are $-b/(k-2)$ and, at zero bias, $-1/(k-3)$. Each signed coordinate contributes its matrix sign.

Let $a_i,b_j$ be the positive weights $w$ for rows and columns, $A,B$ the corresponding diagonal matrices. Comparing the first two orders gives
\begin{equation}\label{orth}
 \alpha=M f_\beta,\quad\beta=M^T f_\alpha,\quad
 MBM^T=D,\quad M^TAM=E,
\end{equation}
where $f_\alpha,f_\beta$ use the respective biases and degrees, and $D,E$ are positive diagonal. Thus $M$ is square invertible. Equating $BM^TD^{-1}=E^{-1}M^TA$ and using connectedness gives a single constant
\begin{equation}\label{lambda}
 \lambda=a_i\sum_{j\sim i}b_j=b_j\sum_{i\sim j}a_i .
\end{equation}

\subsection{The biased case}
If any bias is nonzero, both sides have a nonzero bias by \eqref{orth}. Write $N_i$ for row neighbourhoods and $h_j=\beta_j/(k_j-2)$ with $h_j=0$ at degree two. By the third-order coefficients of \eqref{abs},
\begin{equation}\label{spanpair}
 (h_jM_{uj}M_{vj})_j\in\Span(M_u,M_v),\qquad u\ne v,
\end{equation}
since the vector is $B$-orthogonal to all other rows. This has three consequences, also available with rows and columns interchanged.
\begin{enumerate}
\item Two rows sharing a biased column have comparable neighbourhoods. Private coordinates on both sides would force both coefficients in \eqref{spanpair} to vanish.
\item If $N_u\subsetneq N_v$ and a shared column is biased, $h_j M_{vj}$ is constant and nonzero on $N_u$. Indeed only the coefficient of $M_u$ can remain.
\item If $N_u=N_v=S$, multiplying by $M_{uj}M_{vj}$ on $S$ gives $h|_S\in\Span(M_u|_S,M_v|_S)$.
\end{enumerate}
Choose a biased column $j$ and a biased neighbour $i$ with an inclusion-maximal neighbourhood among biased neighbours. Such a neighbour exists by \eqref{orth}. Suppose $N_i\subsetneq N_v$. By item 2 every column in $N_i$ is biased, and $\sum_{t\in N_i} b_t M_{vt}\beta_t$ has strictly like-signed summands. But on inserting $\beta=M^Tf_\alpha$ every contributing row $u$ is biased and meets $N_i$ in a biased column. Its neighbourhood is contained in $N_i$, since a strict superset would contain $j$ and contradict maximality. Thus the inner sum is the full weighted row product with $v$ and is zero. This proves maximality among all neighbours of $j$.

Apply the transposed argument to $i$, obtaining a biased column $j'$ whose neighbourhood contains those of all columns adjacent to $i$. Row $i$ remains maximal among neighbours of $j'$ since a larger neighbourhood would contain $j$. Every row adjacent to $j'$ has neighbourhood contained in $N_i$, and every column in $N_i$ has neighbourhood contained in that of $j'$. These two sets therefore form a union of connected components. Connectedness makes $i,j'$ universal. Their biases force a chain on each side.

The smallest column neighbourhood contains at least two rows, which by nesting are universal. Three are impossible by item 3, since the intersection of the three pair spans of independent rows is zero. Two equal proper neighbourhoods are impossible as well. Item 3 would put $h|_S$ in their span, while item 2 makes it a nonzero multiple of the restriction of a universal row, orthogonal to both in the weighted inner product on $S$. Here $h|_S\ne0$ because $S$ contains the biased universal column. The transpose gives the same conclusion. There are $n$ rows, the largest degree occurs twice and each of the $n-2$ other degrees occurs at most once. Consequently the two sorted degree lists are
\[
 n,n,n-1,n-2,\ldots,2 .
\]
Make each bias nonnegative by outcome flips. Here $n\ge3$, since a line of degree two has zero bias. Comparing a degree $n-1$ row with a universal row shows that all columns of degree at least three have the same nonzero $h_j$. A degree-three column has bias one and sets this common value to one. The transposed conclusion fixes every bias to its degree minus two. Comparing degrees $d-1$ and $d$ shows that the first $d-1$ entries of every row of degree $d\ge3$ have equal signs, and similarly for columns. On the overlap these signs agree through the first row and column. They are positive by $\alpha_1=(Mf_\beta)_1>0$ and $f(k,k-2)>0$ for $k\ge3$. Flip the last row and last column, whose biases vanish, so that their first entries are positive. Orthogonality with the first row forces the last nonzero entry in every other row to be negative, since every preceding product in the weighted inner product is positive. This gives the sign pattern of \eqref{imm}. The conversion to probabilities is given below.

\subsection{Zero biases}
All degrees are even. Put $w_k=2^{2-k}\binom{k-2}{(k-2)/2}$, so $w_{k+2}=w_k(k-1)/k$. Let $K$ be the largest degree, attained by a column after transposition if needed. Then $\lambda\ge K w_K^2$. For even $K\ge4$, $(K-2)w_K^2$ starts at $1/2$ and increases by the factor $(K-1)^2/[K(K-2)]$.

If a row has degree two, its two neighbours have identical support by orthogonality. Let their degree be $d$. All other shared rows have the opposite sign product on these two columns, so their weights sum to one. Also $\lambda=2w_d$. Let $o_k$ be the odd numerator of the dyadic rational $w_k$ in reduced form. Then $o_2=o_4=1$ and $o_{k+2}/o_k=(k-1)/\operatorname{odd}(k)>1$ for $k\ge4$, where $\operatorname{odd}(k)$ removes factors of two. Since $\lambda/w_K$ is dyadic by \eqref{lambda}, $o_K$ divides $o_d$. For $d\ge4$ this forces $K=d$, contradicting $(d-1)w_d>1$ for the weight sum of the other rows (by the recurrence). Thus $d=2$. Since $o_K\mid o_2$, we have $K\le4$. The other row also has weight one, and connectedness leaves only the CHSH block.

If the minimum degree is four, transpose as needed to take a degree-four row. Its fourth-order term in \eqref{abs} must cancel against a row containing all four positions with opposite sign product. Weighted orthogonality forces one column weight there to equal the sum of the other three. Their total is at most $2w_4=1$, so $\lambda\le1/2$, contradicting $\lambda\ge K w_K^2>1/2$.

It remains to exclude minimum degree at least six. Choose a column $j_0$ of degree $K$ with support $S$. Put $\tau_j=b_j/(k_j-3)$ and $u^{(j)}_i=a_iM_{ij_0}M_{ij}$. Multiply each fourth-order identity over row indices by the product of the four $a_iM_{ij_0}$ and sum. This gives $\sum_j\tau_j e_4(u^{(j)})=0$, where $e_4$ is elementary symmetric. Write $s_l=\sum_i u_i^l$. Newton's identity gives
\[
 24e_4=s_1^4-6s_1^2s_2+8s_1s_3+3s_2^2-6s_4
 \ \ge\ s_1^4-6s_1^2s_2+8s_1s_3-3s_4 .
\]
Only $j_0$ has nonzero $s_1$, equal to $c=\sum_{i\in S}a_i=\lambda/b_{j_0}$. Put $T_l=\sum_{i\in S}(a_i/c)^l$. Since $3\tau_j\le b_j$, interchanging the sums and using \eqref{lambda} gives
\[
 3\sum_j\tau_js_4(j)\le\sum_{i\in S}a_i^4\sum_{j:M_{ij}\ne0} b_j
 =\lambda\sum_{i\in S}a_i^3=\lambda c^3 T_3 .
\]
Divide by $\tau_{j_0}c^4$ to get
\[
 0\ge 1-6T_2+(11-K)T_3 .
\]
Yet $a_i/c\le P=w_6/(K w_K)$, $T_2\le P$, $T_3\le P^2$. The sequence $K w_K$ increases for even $K\ge6$, so $P\le1/6$. For $K=6,8,10$ we have $1-6T_2\ge0$ and $(11-K)T_3>0$, a contradiction. For $K\ge12$ use $(K-2)w_K^2\ge4w_6^2$ to get $P\le1/(2\sqrt K)$. The right side is at least $3/4-3/\sqrt K+11/(4K)>0$, again impossible.

\subsection{Verification of the converse}
For the displayed $M$ set biases equal to degree minus two. A column form $\beta_j+\sum_i M_{ij}x_i$ is strictly negative only if all signed inputs are negative, and then equals $-2$. The first column detects the all-negative word. Each other column detects one possible position $2,\ldots,n$ of the first positive sign. Their total count is $\one[x_1=-1]$. Since $M\one=\alpha+2e_1$, this proves \eqref{abs} with $C=2+\sum\beta_j$ in both directions. Substitution of $x_i=2\one[A_i=1]-1$ and $y_j=1-2\one[B_j=1]$ gives four times the slack in \eqref{imm}. The tie layers cut no edges and span the corresponding hyperplanes (the signed layer has exactly one positive entry on the support). Thus the two sides are saturated.

For facetness the tie layers force each perturbed column to be a multiple $t_j$ of its original form. The remaining affine term must be the sum of the weighted absolute values. Its quadratic coefficients for row one paired with row $n+2-l$ give $b_l t_l=\sum_{j<l} b_j t_j$ for $2\le l\le n$. This leaves one scale, which is attained. The proof of \Th{binarythm} is complete.

\subsection{Changing the local bound after substitution}\label{reset}

The conclusions of Corollary~\ref{alphabet} depend on retaining the original bound. Suppose that we first substitute local functions in a Bell score and then take its maximum over the new deterministic words as the bound. The following construction shows how much freedom this change allows.

\begin{thm}\label{retight}
Every rational bipartite Bell score, up to a positive scale and an additive constant, is a deterministic single-use substitution in the left side of \eqref{imm}. In particular every bipartite Bell facet is obtained from the Collins--Gisin family if the local bound may be recomputed after substitution.
\end{thm}
\begin{proof}
Clear denominators. Up to a constant the score is a sum $\sum_{l=0}^{m-1}X_lY_l$, where each factor is an indicator of a subset of the answers to a single local measurement. Constant indicators are allowed. Indeed the probability coordinates give such products, and $-XY=(1-X)Y+(1-Y)-1$. Take $m\ge1$, allowing a zero term.

Put $n=3m$. Reverse the Alice indices in \eqref{imm}, writing $a_k$ for the bit at input $n+1-k$. With $b_{n+1}=0$ the score becomes
\[
 -b_1+\sum_{k=1}^n a_k\left(\sum_{j\le k} b_j-b_{k+1}-(k-1)\right).
\]
Set $b_1=1$. In block $l$ with $k=3l+1$ set
\[
 (a_k,a_{k+1},a_{k+2})=(1-X_l,X_l,0),\qquad
 (b_{k+1},b_{k+2},b_{k+3})=(1,1-Y_l,Y_l),
\]
omitting the last assignment to $b_{n+1}$ in the final block. Since $\sum_{j\le k} b_j=1+2l$, the two active coefficients are $-l$ and $-l+Y_l$. The score is exactly
\begin{equation}\label{retightvalue}
 -1-\binom m2+\sum_{l=0}^{m-1}X_lY_l .
\end{equation}
Equality on deterministic words gives equality on the nonsignalling affine hull. Facet normals can be taken integral because the deterministic vertices are integral.
\end{proof}

\paragraph{Minimum number of products.}
Suppose one party has binary settings. For an integral score $G$ consider the minimum $m$ in a representation as a sum of unit products as above, modulo a constant but \emph{without} rescaling. On words write
\begin{equation}\label{rectform}
 G(x,b)=\sum_j\beta_j(b_j)+\sum_i x_i\left(\sum_j M_{ij}(b_j)-A_i\right),
 \qquad \min M_{ij}=0,\qquad h_{ij}=\max M_{ij}.
\end{equation}
All coefficients are integral. This form follows by differencing in each bit and moving constants into $A_i$. Take integer arrays $t$ with $\sum_j t_{ij}=A_i$. Put
\[
 p_{ij}=(h_{ij}-t_{ij})_+,\qquad q_{ij}=(t_{ij})_+ .
\]
For each answer $b$ to $j$ define
\[
 L_j(b)=\sum_i(t_{ij}-M_{ij}(b))_+,\qquad
 U_j(b)=\sum_i\min\{q_{ij},p_{ij}+t_{ij}-M_{ij}(b)\}.
\]
\begin{prop}\label{rectcost}
The minimum number is
\[
 m=\min_t\left\{\sum_{ij}(p_{ij}+q_{ij})+
 \sum_j\left(\max_b(L_j(b)-\beta_j(b))-\min_b(U_j(b)-\beta_j(b))\right)_+\right\}.
\]
\end{prop}
\begin{proof}
Assign each constant right factor to some setting. Group the terms with first factor $x_i$ or $1-x_i$ at setting $j$, writing their contributions as $x_i P_{ij}(b)+(1-x_i)Q_{ij}(b)$. The remaining terms have first factor one. By differencing, $P_{ij}-Q_{ij}=M_{ij}-t_{ij}$ for constants satisfying the row sums. If the two groups have sizes $p'_{ij},q'_{ij}$ these must be at least $p_{ij},q_{ij}$, by the extrema of $M_{ij}$. Conversely an integer vector between zero and a group size is a sum of that many indicators by thresholding its entries.

With the minimal sizes, each $Q_{ij}(b)$ can take every integer between $(t_{ij}-M_{ij}(b))_+$ and $\min\{q_{ij},p_{ij}+t_{ij}-M_{ij}(b)\}$. The choices are independent for different answers. Their sum at $j$ thus ranges from $L_j$ to $U_j$. With $s$ additional products of first factor one we can match $\beta_j$ up to a constant precisely when the intervals
$[L_j(b)-\beta_j(b),U_j(b)+s-\beta_j(b)]$ have a common integer. This gives the second sum. Increasing any group size by one can increase each upper endpoint at its setting by at most one and leaves the lower endpoints unchanged. It can save at most one additional product. Thus minimal sizes suffice. The minimization is finite after imposing any feasible upper bound on $m$, since $|t_{ij}|\le p_{ij}+q_{ij}$.
\end{proof}

For $G=-F$ in the primitive units of \sect{cubecomplete} we obtain the following values. The last row gives the maximum of \eqref{retightvalue} on the image.
\[
\begin{array}{c|rrrrrrrrr}
 &\mathrm{C23}&\mathrm{C32}&\mathrm{C33}&\mathrm{C36}&\mathrm{C37}&\mathrm{C38}&\mathrm{C39}&\mathrm{C40}&\mathrm{C41}\\\hline
 \sum h_{ij}&12&14&12&14&18&16&12&14&18\\
 m&13&15&12&14&19&17&12&15&19\\
 n=3m&39&45&36&42&57&51&36&45&57\\
 \max&-74&-101&-62&-87&-165&-131&-62&-101&-165
\end{array}
\]
Indeed $p_{ij}+q_{ij}\ge h_{ij}$ with equality precisely for $0\le t_{ij}\le h_{ij}$. Restricting the search to this box proves the minima since each cost obtained is at most one above $\sum h_{ij}$. For this construction the sizes $3m$ suffice. The minimum size over all substitutions in \eqref{imm} remains open. The negative maxima preclude a map from tight words to tight words, so the substitution alone does not imply facetness of the restriction.

\section[Deterministic slices]{Deterministic slices of facets}\label{slice}
The representation in \sect{reset} allows the local bound to change after substitution. We next prescribe the entire slack of a restriction, including its constant term. A \emph{slice} fixes a complete word at each extra party and leaves every old setting and outcome unchanged. Bernards and G\"uhne \cite{bernards} used such a restriction to recover $I_{3322}$ from symmetric tripartite facets. Here the prescribed table need not itself define a facet. We ask how many extra parties suffice uniformly over all such tables.

\begin{thm}\label{embedding}
Fix a nonempty old scenario in which every party has at least two settings, each with at least two outcomes. A nonzero function on the old words occurs as a slice of a finite facet exactly when it is admissible, nonnegative and rational up to positive scaling. Two extra parties with binary settings suffice and this uniform number is optimal, even for tight input tables.
\end{thm}
\begin{proof}
Necessity follows from the integral evaluation matrix. For sufficiency clear the denominators of the nonnegative table $F$. Its coefficients in the reference-answer basis are then integers, since evaluating successive differences from the reference word recovers them. We restore the original scale at the end. Use integer answer labels starting at zero and put
\[
 \begin{gathered}
 L=1+\max F,\qquad S=\sum_i x_{i1},\qquad T=\sum_i\sum_{s>1}x_{is},\\
 (h_1,h_2,h_3,h_4)=(F,L,L+1+S,L+2+\max S+T).
 \end{gathered}
\]
These are admissible and strictly increasing pointwise since $F<L$, $h_3-L=1+S>0$, and $h_4-h_3=1+\max S-S+T>0$. Put $n=1+\max h_4$. The four integers $n-h_a(r)$ are distinct positions in $\{1,\ldots,n\}$ for every $r$. A zero value of $F(r)$ uses position $n$. Give a new party four shared bits $y_a$ and a separate group of $n-4$ private bits for each old word $r$. Give the other new party $n$ bits $z_{rj}$ per old word. Prescribe two types of restriction.
\begin{enumerate}
\item With only shared bits available let the slack be $\sum_a y_a h_a(x)$.
\item At $x=r$ allow the shared bits and the two private groups indexed by $r$. Reorder these $n$ available first-party bits as $u_1,\ldots,u_n$ placing $y_a$ at position $n-h_a(r)$. Set the slack to
\[
 I_r=\sum_i(n-i)u_i+z_{r1}-\sum_{i,j}M_{ij}u_i z_{rj},
\]
with $M$ as in \eqref{imm}. All other new bits are zero.
\end{enumerate}
The restrictions agree because when all $z$ bits vanish, the coefficient of shared bit $y_a$ in $I_r$ is $n-(n-h_a(r))=h_a(r)$. Write the full table as a sum of single new bits and products of one bit from each new party, each multiplied by an old admissible function. Denote all first-party bits by $y_b$. The coefficients of shared bits alone are fixed as entire functions of the old word. The coefficients of private $y$ bits, of $z$ bits, and of same-group or shared-private products are each fixed at one old word. Cross-group products of private $y$ and $z$ bits are completely free. There are initially no old-only terms.

For each coefficient fixed at $r$ use the old event basis with reference word $r$ so that only the constant is prescribed. For free coefficients use the zero reference. Start with the fixed terms $K_0$ and list free basis terms $e_l$ in increasing number of new bits, then by their new-bit set and within that set by increasing old event degree. Each is an indicator. Put
\begin{equation}\label{tri}
 c_l=-\min_{\omega:\, e_l(\omega)=1,\ e_j(\omega)=0\ (j>l)}
 K_{l-1}(\omega),\qquad K_l=K_{l-1}+c_l e_l .
\end{equation}
\paragraph{The finite minimization domains.}
The domain in \eqref{tri} is nonempty. Switch on exactly the one or two new bits of $e_l$. A later term involving a different new-bit set or more new bits then vanishes. Within the same new-bit set, change exactly the old coordinates prescribed by $e_l$, relative to that coefficient's chosen reference word, and set every other old coordinate to its reference answer. An old event uses at most one setting per party. Consequently no different event of the same degree, and no event of larger degree, can be active at this word. This proves $e_l=1$ and $e_j=0$ for every $j>l$. All domains are finite, so every minimum is attained.

\paragraph{Validity and tight rows.}
If a word has an active free term, let $e_l$ be its last one. All later terms vanish, and \eqref{tri} gives $K_l\ge0$ throughout the domain containing that word. Hence the final table is nonnegative there. If no free term is active and all $z$ bits vanish, each active private $y$ bit contributes its prescribed nonnegative singleton constant and the shared part is nonnegative. If some $z_{rj}$ is active, its free single-change terms, one for each old nonreference answer relative to $r$, force $x=r$. Thus two different $z$ groups cannot be active. A private $y$ bit from another group cannot be active either, because its product with $z_{rj}$ has a free constant term. What remains is exactly the prescribed $I_r$, which is nonnegative. This covers every word.

Every free term vanishes on both types of prescribed restriction. Either a required new bit is zero, or its old event vanishes at the reference word where that coefficient was fixed. Thus the construction does not change the restrictions. Choose a minimizer $\omega_l$ in \eqref{tri}. It has $K_l(\omega_l)=0$, and every later free term is zero there, so it remains a tight word of the final table. The matrix $(e_j(\omega_l))_{l,j}$ has zero entries for $j>l$ and diagonal entries one. These are explicit unit triangular tight rows for all free coefficients.

\paragraph{The common annihilator scale.}
An annihilator vanishes at every word with all new bits zero, so its old-only part is zero. Its shared restriction has form $\sum_a y_a k_a(x)$ with admissible $k_a$. Restriction to the tight words of each $I_r$ gives a multiple $\lambda_r I_r$, since $I_r$ is a facet. In particular $k_a(r)=\lambda_r h_a(r)$ for all four shared bits. Since $h_2=L\ne0$, the function $\lambda=k_2/L$ is admissible, agrees with all $\lambda_r$, and satisfies $k_3=\lambda h_3$ and $k_4=\lambda h_4$ pointwise.

Fix every party except $i$. An admissible function is additive across that party's settings. For $s>1$, compare distinct labels $a,a'$ at setting one and arbitrary labels $b,b'$ at setting $s$. The mixed difference of $k_3$ must vanish, while its explicit product form gives
\[
 0=\Delta_{i1}^{a,a'}\Delta_{is}^{b,b'}(\lambda h_3)
   =(a-a')\Delta_{is}^{b,b'}\lambda.
\]
Thus $\lambda$ is independent of every setting $s>1$ at party $i$. Choose distinct $b,b'$ at any such setting. The same calculation with $k_4$ now gives
\[
 0=\Delta_{i1}^{a,a'}\Delta_{is}^{b,b'}(\lambda h_4)
   =(b-b')\Delta_{i1}^{a,a'}\lambda,
\]
so it is independent of setting one as well. This is where the assumption of two nontrivial settings at every old party is used. Repeating for every $i$ makes $\lambda$ a global constant.

Subtract this constant multiple of the final slack from the annihilator. Its fixed coefficients all vanish, leaving only free coefficients. The unit triangular matrix of the words $\omega_l$ forces those coefficients successively to vanish. The tight annihilator space is one-dimensional, so the table is a facet. Finally, $y_1=1$ with all other new bits zero gives the prescribed slice $F$.

For one extra party, \eqref{maxm} and the contact bound leave only finitely many reduced tables and hence finitely many slices up to scaling. The one-setting exception also gives only finitely many. The tight functions $\one[x_{11}=1]+t\one[x_{12}=1]$ for positive rational $t$ give infinitely many pairwise nonproportional tables. This proves optimality.
\end{proof}
A slice preserves the old scores pointwise. It need not preserve the quantum optimum or confer facetness in the old space.

\section[Two measurements on one side]{A threshold representation for two measurements on one side}\label{threshold}
Pironio's theorem for two binary measurements at one site \cite[Theorem~1]{pir} gives the starting case of the following classification. One party has exactly two settings, $U$ with answers $u\in\{0,1\}$ and $V$ with $v$ labels. The other party has $n$ settings with arbitrary finite outcome alphabets. We remove inactive settings and equivalent answers, and exclude event positivity. Both sides have at least two active settings. For $n=2$ Pironio \cite{pir} conjectured that all nontrivial facets in this scenario reduce to CHSH. Suko \cite[Theorem~4]{suko} formalized the corresponding classification of maximal proper exposed faces.

For setting $i$ choose the increasing answer labels
\[
 \Theta_i=\{0=\tau_{i0}<\cdots<\tau_{ir_i}=a_i\},\quad
 s=\sum_i r_i,\quad W=\sum_i a_i,\quad 0<k<W .
\]
Use distinct vectors $z$ in the box $\prod_i[0,a_i]$ with $\sum_i z_i=k$ as the labels of $V$, and denote their set by $\mathcal V$. Write $t_i$ for a chosen answer at setting $i$. The full coefficient formula, with $(x)_+=\max(x,0)$, is
\begin{equation}\label{thresholdformula}
 F=\sum_i\sum_{z\in\mathcal V}\sum_{t\in\Theta_i}(z_i-t)_+P(t,z|i,V)
 +\sum_i\sum_{t\in\Theta_i}tP(t,1|i,U)-kP_U(1)\ \ge0 ,
\end{equation}
where omitted coefficients vanish. For $u=0,1$ the deterministic scores are respectively $\sum_i(z_i-t_i)_+$ and $\sum_i(t_i-z_i)_+$. Both attain zero at each $z$.

Let $g(z)$ count coordinates with $z_i\notin\Theta_i$ and call such coordinates gaps. Write $C=\{z:g(z)=0\}$ for the complete rows. Form the matrix
\[
 A_C(z)=\big(-1,(\one[z_i=\tau_{ih}])_{i,\,1\le h\le r_i}\big),\quad z\in C .
\]
\begin{thm}[Threshold classification]\label{thresholdthm}
Every reduced nontrivial facet in this scenario has form \eqref{thresholdformula}. For any table of this form,
\begin{equation}\label{gaprank}
 \nu(F)=s+1-\rank A_C+\sum_{z\in\mathcal V}(g(z)-1)_+ .
\end{equation}
Hence the facet conditions are $\rank A_C=s$ and at most one gap per label.
\end{thm}
\begin{proof}
A general score is
$c_z+\sum_i b_{it_i}(z)+u(D+\sum_i h_{it_i})$.
For each answer, the words of the opposite party that occur with it in a tight strategy span the opposite party's evaluation space by \Lem{ties}. For fixed $z$, suppose only one value of $u$ occurs tightly, say zero after a flip. Then the score for $0,z$ vanishes on a spanning set and hence identically. The difference on switching $u$ is independent of $z$ and nonnegative at every opposite word. The slack is a sum of the nonnegative $u=0$ table and $u$ times this difference, which contradicts extremality and activity of both settings. Thus each $(u,z)$ extends tightly.

Normalize $\min_t b_{it}(z)=0$ and $\min_t h_{it}=0$ by shifting the reference terms. Tightness gives $c_z=0$ and $z_i=\min_t(b_{it}(z)+h_{it})$ with $\sum_i z_i=-D=k$. For fixed $i,t$ the tight opposite words $(u,z)$ span the product of a segment and a simplex in homogeneous coordinates. Omitting any label would make its indicator vanish throughout this set. If every label occurred just once, there would be only $v$ words in a space of rank $v+1$. Thus every label occurs with at least one $u$ and some label occurs with both. For every $t$ we have $b_{it}(z)\ge0$ and $b_{it}(z)+h_{it}\ge z_i$. Tightness at $u=0$ forces equality in the first inequality, and tightness at $u=1$ forces equality in the second. Thus $b_{it}(z)=(z_i-h_{it})_+$, and a label admitting both values of $u$ realizes $z_i=h_{it}$. Also $z_i\le\max_t h_{it}$ by choosing a zero of $b_{it}$. Two labels with the same vector $(z_i)_i$ give identical scores for all opposite words, and equal thresholds give identical answers in a setting. Reduction and sorting now give the indicated thresholds. The two extreme choices of $k$ would make one side inactive.

To compute the codimension independently, write an arbitrary annihilator as
\[
 c_z+\sum_i b_{it_i}(z)+u\big(\sum_i q_{it_i}-\kappa\big),\qquad
 b_{i,a_i}(z)=0,\quad q_{i0}=0 .
\]
The tight all-maximum word at $u=0$ gives $c_z=0$. Varying one answer gives $b_{it}(z)=0$ for $t\ge z_i$. At $u=1$ the all-zero word gives $\sum_i y_{iz}=\kappa$ for $y_{iz}=b_{i0}(z)$, and one change gives $b_{it}(z)=y_{iz}-q_{it}$ for $t\le z_i$. Together these conditions suffice. At a threshold we have $y_{iz}=q_{i,z_i}$. At a gap it is a private variable. Complete rows give $A_C(\kappa,q)=0$, and each remaining row removes one of its own variables. This proves \eqref{gaprank}. The original $(k,\tau)$ is a nonzero kernel vector.
\end{proof}

\paragraph{Generating all parameters.}
Choose $s$ independent complete rows in discrete threshold indices. The signed maximal minors determine $(k,\tau)$ up to scale. Keep an orientation with the required strict inequalities. Add any other complete rows of the same weight. A one-gap row is determined by all coordinates except the missing one, which equals $k$ minus their sum and must fall in an open interval. Arbitrary distinct such rows can be added. This lists every facet by \Th{thresholdthm}. The choice of a row basis may be redundant.

\subsection{Splitting the threshold party}
Start with a reduced facet as in \Th{thresholdthm}. For interval $h$ of setting $i$ let
\[
 A_h=\tau_{ih}-\tau_{i,h-1},\qquad
 s_{hz}=\min\{A_h,(z_i-\tau_{i,h-1})_+\}.
\]
The adjacent score increment is $uA_h-s_{hz}$. For any number of copies $l$, all valid diagonal extensions are parametrized by
\begin{equation}\label{intervals}
 A_{hl}\ge0,\quad 0\le s_{hzl}\le A_{hl},\qquad
 \sum_l A_{hl}=A_h,\quad\sum_l s_{hzl}=s_{hz}.
\end{equation}
Indeed any increment has this additive form. Every old winning answer must win on each copy at every $(u,z)$, since a tight diagonal word cannot be improved. If $s_{hz}=0$, the two adjacent answers tie at $u=0$, forcing $s_{hzl}=0$. At $s_{hz}=A_h$ they tie at $u=1$, forcing $s_{hzl}=A_{hl}$. A label realizing the left endpoint exists by the classification proof, and at $u=1$ gives $A_{hl}\ge0$. Inside an interval the right endpoint wins for $u=0$ and the left for $u=1$, giving both inequalities. Conversely these conditions preserve the direction of every increment. Thus all old winners remain optimal.

The dimension for two copies is $\sum_h(1+\#\{z:0<s_{hz}<A_h\})$, by taking equal shares. It equals $d_i$ by \Th{splittest}. In particular an unsplittable setting has exactly two outcomes and no gaps.

\begin{ex}[Nonunique terminal facets]\label{fork}
Take four binary settings with lengths $(2,1,1,1)$, $k=2$, and six labels
\[
 (2,000),\quad(0,110),\quad(0,101),\quad(0,011),\quad(1,100),\quad(1,010).
\]
The last three entries of each vector are written as a bit string. The first four rows give rank four. Split the first interval into two of length one. At its two gaps choose the ordered shares $(1,0),(1,0)$ or $(1,0),(0,1)$. Each choice is a vertex of \eqref{intervals}. The opposite endpoints at a gap fix the two lengths and all other shares are at bounds. Neither result admits another split there. The stronger terminality of \sect{seeds} follows from \Th{circ} below. The smaller side sizes of their five unordered column bipartitions are $\{1,2,3,3,3\}$ and $\{2,2,2,3,3\}$, respectively. By the reconstruction below these are physically inequivalent.
\end{ex}

\section[Separating circuits and quantum violations]{Separating circuits and quantum violations}\label{circuits}

At an unsplittable facet, the intervals in \eqref{intervals} reduce to bipartitions of the label set. The resulting incidence matrix determines the facet up to relabelling and also determines the quantum value of every two-label restriction.
\subsection{Equivalence under physical relabelling}
On $v$ labelled points take an unordered set of $n$ nontrivial unordered bipartitions. Orient each part away from a fixed base point and delete that point's zero row. Let $M$ be the resulting $(v-1)\times n$ indicator matrix. Call the system \emph{separating} if any two points are distinguished, and a \emph{circuit} if $\ker M$ is one-dimensional with a generator having no zero entry.

\begin{thm}\label{circ}
For $v\ge3$, the classes of reduced facets of \eqref{thresholdformula} unsplittable on the threshold side, modulo positive scaling and physical relabelling with sides distinguished, are in bijection with separating circuits up to permutations of the $v$ points. They have $3\le n\le v$ binary settings on that side. They are terminal on the threshold side in the sense of \sect{seeds} and unsplittable on the two-setting side.
\end{thm}
\begin{proof}
By \eqref{intervals} all labels have the form $z_i=a_i b_i$ with $b_i\in\{0,1\}$. If $x_i$ denotes the high answer, the slack becomes
\begin{equation}\label{code}
 L=k-\sum_i a_i b_i x_i+u\left(\sum_i a_i x_i-k\right),
 \qquad a\cdot b=k.
\end{equation}
By \eqref{gaprank} the augmented rows $(1,b)$ have rank $n$. Orienting the columns to give a chosen zero row and subtracting this row produces the stated circuit, with dependence coefficients $\pm a_i$. Two columns coinciding up to complements would give a dependence of size two, and a positive level in two binary coordinates has at most two distinct words. Thus $3\le n\le v$.

Conversely take a primitive integral kernel generator $c$. Flip precisely the columns with $c_i<0$. The resulting row words satisfy \eqref{code} with $a_i=|c_i|$, $k=\sum_{c_i<0}|c_i|$. Both signs occur since the columns are nonnegative and nonzero. Before flipping, subtracting the augmented base row from all other augmented rows gives rank $1+\rank M=n$. Complementing columns preserves this rank. Each column separates some pair of points. Hence both threshold answers are active, and the distinct rows give distinct label scores. Changing base point changes only coordinates in the quotient by constants and column signs. Negating the generator complements all words, realized by flipping all $x_i$ and $u$. Conversely, switching $x_i$ changes the slack by $a_i(u-b_i)$, recovering its unordered bipartition. The parties have different numbers of active settings and cannot be exchanged.

To prove terminality on the threshold side, use coordinates $(u,\lambda)$ on the segment times the label simplex. The height at setting $i$ is given at the vertices by $a_i(\sum_z b_i(z)\lambda_z-u)_+$. The cutting form takes values in $\{-1,0,1\}$ and never has opposite strict signs at the ends of an edge, since an edge varies only one factor. Each closed half therefore has only original vertices. Interpolating on the two halves gives the lower envelope. Both signs occur, so these are two full-dimensional cells meeting in a facet. Modulo a common affine function, a perturbation affine on both cells is a multiple of the cutting form on one half and zero on the other. Thus the height lies on a ray and both maximal planes occur. Taking $x=b$ gives tightness above every $(u,z)$. Now apply \Th{generation}.

For $U$, the tie condition on $x=b$ forces a perturbing difference to vanish on an affine hyperplane spanned by the words $b$. Hence $d_U=1$. For $V$, all labels tie at $x=0,u=1$ and at $x=\one,u=0$. Subtract the plane of one reference label. The remaining planes therefore have no constants and each has coefficient sum zero. At $x=e_i,u=1$ all labels with $b_i=1$ tie, and at $x=\one-e_i,u=0$ all with $b_i=0$ tie. Thus the $i$th coefficient is a common scalar $c_i'$ times the bit difference from the reference label. The zero coefficient sum forces $c'\cdot b$ to be constant on the labels. Augmented rank gives $d_V=1$.
\end{proof}

\begin{table}[t]
\centering
\caption{Physical classes of separating circuits. The last two columns count $2k=W$ and the presence of opposite words. A dash indicates an impossible size.}\label{orbits}
\begin{tabular}{r@{\quad}rrrrr@{\quad}rrr}\toprule
$v\backslash n$&3&4&5&6&7&Total&Half weight&Opposite\\\midrule
3&1&---&---&---&---&1&0&0\\
4&0&3&---&---&---&3&1&1\\
5&0&1&14&---&---&15&3&3\\
6&0&1&8&236&---&245&61&46\\
7&0&0&7&317&15,925&16,249&2,583&1,778\\\midrule
\multicolumn{6}{l}{All five sizes}&16,513&2,648&1,828\\\bottomrule
\end{tabular}
\end{table}
\paragraph{Enumeration and a cross-check.}
Encode each bipartition by a mask $1,\ldots,2^{v-1}-1$ excluding the base point. Enumerate increasing mask lists through length $v$, retaining only lists lexicographically minimal under point permutation and reorientation. Prefix pruning is exact because improving a sorted prefix also improves the full sorted set. Test separation and compute the full-support kernel by integer elimination. Before filtering, the number of length-$n$ orbits is independently given by
\[
 \frac1{v!}\sum_{\pi\in S_v}[t^n]\prod_{O}(1+t^{|O|}),
\]
where $O$ runs over cycles of $\pi$ on the masks. At $v=7$ the counts for lengths $0$ through $7$ are $1,3,13,71,443,3001,20879,140709$. Table~\ref{orbits} gives the filtered result. An explicit minor checks facetness directly in probability coordinates. Use the $v$ label indicators and $u$ as one local basis, and $(1,x)$ as the other. Keep $x=b(z)$ at $u=0$ for every label. For every $(z,i)$ take the tight row obtained by flipping $x_i$ from $b_i(z)$ at $u=b_i(z)$. Also keep $x=b(z)$ at $u=1$ for $n$ labels whose words form a nonsingular matrix $B_0$. Such labels exist since $a\cdot b=k\ne0$ and the augmented rank is $n$. Delete the column for $u$ alone. The absolute determinant is $|\det B_0|$. Indeed, in the $v$ label blocks the first $v(n+1)$ rows give unimodular matrices by subtracting the base rows. Subtracting those same base rows from the last $n$ rows leaves only $B_0$ in the $ux_i$ columns. We also checked full rank modulo $65537$ on the tight rows obtained by using both base responses for all labels.

In cooperative game theory, a minimal balanced collection is an inclusion-minimal family of nonempty subsets whose incidence columns have a strictly positive combination equal to $\one$. Such columns are independent, since a dependence allows a positive combination to be reduced in support. For a separating family on at least three points positive coefficients on independent columns give augmented row rank $n$ at level one. Conversely, \eqref{code} gives two such collections. Use the columns with weights $a_i/k$ or all their complements with weights $a_i/(W-k)$. This is the circuit correspondence for balanced collections \cite{resonance,balancedasym} specialized to separating systems modulo physical relabelling. A system whose stabilizer in the point permutation group has order $h$ has $v!/h$ distinct labellings as an unordered system of bipartitions. For each labelling the one-dimensional kernel permits exactly two positive orientations, interchanged by complementing every column. They give different families, since a complementary column pair would already be balanced and could not separate three points. The contribution is therefore $2v!/h$ labelled separating families. With counts $D_1=D_2=1$ for the two small cases, we get
\[
 (D_j)_{j=1}^7=(1,1,2,22,1006,183482,128419708).
\]
Identifying points having the same incidence rows gives a unique set partition. Thus the total count $\sum_j \genfrac{\{}{\}}{0pt}{}{v}{j}D_j$ using Stirling numbers of the second kind is $132422036$ at $v=7$, agreeing with Table~2 of \cite{peleg} and OEIS A355042 \cite{oeis}. This labelled count includes repeated incidence rows. Table~\ref{orbits} counts separating systems modulo point permutations and simultaneous complementation of their oriented collections.

\paragraph{A second enumeration by cube hyperplanes.}
The same classes can be enumerated without generating bipartitions. The relevant geometry is that of spanned hyperplanes of a cube, studied by Aichholzer and Aurenhammer \cite{aa} and Chen and Guo \cite{chenguo}. We give the details of the translation, since a hyperplane may support several inequivalent choices of labels.

For $a\in\Z_{>0}^n$ primitive and $0<k<W=\sum_i a_i$, let
\[
 \mathcal L(a,k)=\{b\in\{0,1\}^n:a\cdot b=k\},\qquad
 H_r=\left\lfloor\frac{(r+1)^{(r+1)/2}}{2^r}\right\rfloor .
\]
In \eqref{code} we may sort $a$ and choose $k\le W/2$ by simultaneous complementation. For fixed $n\ge3$ the list of classes on $v$ points is obtained as follows.
\begin{enumerate}[label=(\roman*)]
\item Enumerate the sorted primitive $a$ and integral $k$ satisfying
\[
 a_n\le H_{n-1},\qquad a_n\le k\le W/2,\qquad W-k\le H_n .
\]
Discard layers $\mathcal L(a,k)$ of row rank less than $n$.
\item Within each layer take the $v$-element subsets of row rank $n$ modulo permutations of equal-weight coordinates and, only when $2k=W$, simultaneous complementation.
\end{enumerate}
For the bounds we recall the determinant argument for cube hyperplanes \cite{aa,chenguo}, in particular the cofactor bound in \cite[arXiv version, Corollary~26]{ziegler}. Choose $n$ affinely independent labels. Subtract the first label from the other $n-1$ labels and change column signs to obtain a binary matrix of rank $n-1$. Its signed maximal minors give a nonzero integral multiple of the signed normal. A binary determinant of order $r$ has magnitude at most $H_r$. Indeed, adjoin a top row of ones and a first column with top entry one and all other entries zero. Double the old rows and subtract the top row from each. The resulting sign matrix has determinant of magnitude $2^r$ times the original one. Hadamard's inequality gives the bound. The square matrix of the $n$ chosen labels has the all-ones vector in its column span since $k>0$. The matrix is invertible by affine independence. Its determinant is, up to sign, the inner product of the first row with the cofactor normal of the differences. It is therefore a nonzero integral multiple of $k$. The complemented labels give the bound on $W-k$. Every coordinate takes both values on the chosen labels, since the spanned hyperplane is not a coordinate hyperplane. This gives $a_n\le k$.

Conversely, on a positive layer row rank $n$ is equivalent to affine dimension $n-1$. The layer of any such subset is uniquely determined by its affine hull and the primitive positive normal. No coordinate can be constant, and no two coordinates can agree or be complementary, since either condition would put the affine hull in a different hyperplane when $n\ge3$. Thus the columns give exactly a separating circuit. A signed permutation preserving a positive normal up to scale has either no flips or all flips. The latter preserve the level only at half weight. This is the full-support case of the stabilizer description in \cite[arXiv version, Theorem~5.2]{chenguo}. By \Th{circ} these are precisely the identifications needed here.

For the finite calculation, group coordinates of weight $z$ into blocks of size $m_z$. A word has profile $(p_z)_z$, the counts of ones in its blocks. The layer spans if and only if the profiles span the block-coordinate space and each block of size greater than one has some profile with $0<p_z<m_z$. Indeed the profile map is linear on row vectors. Its kernel is the direct sum of the within-block zero-sum spaces. Transpositions on any partially filled block give all the differences spanning that block's kernel. If a block is never partially filled, its columns are identical. This proves the filter in both directions.

Starting with the empty set, adjoin each unused word to each representative and retain the least image of each resulting subset under the group in (ii). Every orbit is reached, since deleting one word and moving the remainder to its representative produces one of these augmentations. Impose the rank condition on the subsets being counted, without excluding lower-rank parents. For $n=3,\ldots,7$ this gives respectively $1,3,9,48,560$ spanning layers. At $n=v=7$ there are $53\,262$ subset orbits before the last rank test and $15\,925$ after it. The two enumerations give the same set of classes for every entry of Table~\ref{orbits}.

\subsection{Quantum conventions}
A quantum strategy specifies a state and one positive operator-valued measure (POVM) per setting. We distinguish finite-dimensional tensor products, spatial tensor products with normal states, the closure of the resulting correlation sets, and the model in which operators of different parties commute on one Hilbert space. We prove upper bounds in the last model. A linear functional has the same supremum on finite-dimensional and arbitrary spatial tensor products by truncation of a purified state's Schmidt expansion in the bipartite case, or approximation by finite sums of product vectors in general. Exact attainment may differ.

We recall why projective measurements suffice. For the operator-algebraic formulation in the bipartite case see Fritz \cite[arXiv v6, Proposition~3.4]{fritzqc}. We give a simultaneous dilation that also applies to several parties. For effects $E_a$, the column $V=(\sqrt{E_a})_a$ is an isometry. The self-adjoint unitary with block rows $(0,V^*)$ and $(V,I-VV^*)$ conjugates coordinate projections, assigning the original summand to one answer, to a dilation. For outcome $a$ the compression is $V^*\Pi_aV=E_a$, where $\Pi_a$ selects coordinate $a$ of the column space. Use a fresh auxiliary register, initialized in its first summand, for each setting. The enlarged projectors of one party have matrix entries in the algebra generated by that party's effects. Thus cross-party commutation survives. Each admissible product contains at most one factor per party, so compressing the separate registers successively recovers the original product.

For a fixed finite scenario, the commuting supremum is attained. We recall the moment argument used in the convergence proof of Navascu\'es, Pironio and Ac\'in \cite{npa2008}. Along a maximizing sequence take a diagonal subsequence on which every word moment converges. The limiting positive functional defines an inner product on polynomials modulo vectors of zero squared norm. Complete this quotient and represent polynomials by left multiplication. Each projection acts contractively and the unit word is the state vector.

\begin{thm}[Two-label values and the balanced bound]\label{quantmixed}
For two distinct complete labels $z,w\in C$, restricting $V$ to those two labels gives
\begin{equation}\label{twolabel}
 \max\av{-F}=\frac{\sqrt2-1}{4}\|z-w\|_1 .
\end{equation}
Every nontrivial facet in \Th{thresholdthm} has a strict two-qubit violation. If $2k=W$, then
\begin{equation}\label{balanced}
 \sup\av{-F}\le \frac{W(\sqrt2-1)}4
\end{equation}
with equality exactly when $\mathcal V$ contains opposite corners of the box. When such a pair of corners exists, one maximally entangled qubit pair attains the bound.
\end{thm}
\begin{proof}
First consider \eqref{code} at half weight. Put $p_i=a_i/W$, $A_i=2x_i-1$, $D=1-2u$ and $D_i=2b_i-1$, now read as reflections. The $D_i$ commute as functions of one projective measurement. We have
\[
 I-4L/W=\sum_i p_i A_i(D+D_i),\qquad \sum_i p_i D_i=0.
\]
For a unit vector $\psi$, the weighted sum of $\|(D+D_i)\psi\|^2$ is two. Cauchy--Schwarz gives $\sqrt2$ as an upper bound on the first expression. On two opposite rows choose $D=Z$, $D_i=\pm X$ with signs prescribed by the first row, and $A_i=(D+D_i)^T/\sqrt2$ on the opposite half of a maximally entangled pair.

At equality $(D+D_i)\psi=\sqrt2 A_i\psi$, hence $\{D,D_i\}\psi=0$ by squaring. Also $D\psi=\sqrt2\sum p_i A_i\psi$, and $D_i\psi=\sqrt2(A_i-\sum_jp_j A_j)\psi$. Thus any polynomial in $D,D_i$ annihilating $\psi$ annihilates the whole cyclic subspace they generate. Indeed, the preceding relations move a word acting on $\psi$ to the other site in reverse order. On that subspace $D$ interchanges the simultaneous eigenspaces of the $D_i$ at opposite sign strings. At least one such pair is present. Commuting attainment makes the inequality strict even for the supremum if there is no pair.

For general \eqref{thresholdformula}, partition each interval $[0,a_i]$ at every threshold and every label coordinate. At an interior point $r$ of a resulting segment use bits $\one[t_i\ge r]$ and $\one[z_i\ge r]$ with weight the segment length. Indeed, $(z_i-t_i)_+$ is the sum of the lengths on which the label bit is one and the threshold bit is zero. The sum of the weighted label bits is $k$ on every label. This gives \eqref{code} with the segments as coordinates. The threshold bits within one old setting are coarse-grainings of a single measurement, a restriction that does not affect the upper bound. In each original coordinate a label gives a nonincreasing bit string. Its bitwise complement is nonincreasing only if the string is constant. Opposite expanded words therefore require opposite original corners. The upper bound and necessity carry over, and the attaining strategy for corners uses only the original endpoint answers.

Finally, when there are two complete labels, clip each $t_i$ to the interval between $z_i,w_i$. This cannot increase the slack, since the excess is the clipped distance times $1-u$ below the interval and times $u$ above it. These are positive joint effects in either model. Inside the interval the score is affine in $t_i$ for either of the two labels. The endpoints are available answers by completeness. If they differ, replace $t_i$ by their random mixture of mean $t_i$ using local postprocessing. If they agree, fix that setting to the common answer. Subtracting the smaller endpoint in each coordinate gives opposite words with total weight $\|z-w\|_1$ and half that weight as level. This proves \eqref{twolabel}. Since $\rank A_C=s\ge2$, at least two complete labels exist for every facet under consideration.
\end{proof}
At seven labels the $1778$ equality cases in Table~\ref{orbits} split by $W=6,8,10,12,14,16,18$ into $52,466,532,384,215,87,42$ classes. For the remaining $805$ half-weight classes the bound is strict. The argument does not give their exact optima.

\section[The quantum boundary for Pironio facets]{The quantum boundary at fixed marginal for Pironio facets}\label{trade}
Two labels suffice to witness a violation in \Th{quantmixed}. For the family of Pironio \cite{pir}, the dimension required to attain the optimal violation grows with the number of labels. Take the singleton words $b=e_i$ in \eqref{code}, so that $k=a_1=\cdots=a_n=1$. Interchange the parties, write $T=1-u$, and let $E_i$ be the events of the label measurement and $B_i=x_i$ the binary events of the other party. For $n=2$ the same expression gives CHSH. In this notation Pironio's facet \cite[Eq.~(4) and Theorem~4]{pir} is
\begin{equation}\label{pir}
 J_n=T-S\ge0,\qquad S=\sum_{i=1}^n (T+E_i-I)B_i .
\end{equation}
Indeed, eliminating $E_n=I-\sum_{i<n}E_i$ cancels the marginal $B_n$ and gives precisely the probability coefficients of \cite{pir}. We measure violation by $-\av{J_n}$, with local maximum zero.

For $n=3$, Brunner et al.\ \cite{brunner2008dim} reported a qutrit violation of about $0.2532$ and a qubit value of about $0.2071$. The semidefinite upper bounds and rank test reported in \cite[arXiv v1, Table~2]{npa2008} support the qutrit value. Dimension-constrained calculations \cite{nv2015,nfas} recover the two-qubit value to numerical precision even when the ternary measurement is an arbitrary POVM. To specify the additive constant unambiguously, take $T=I-A_{0|0}$, $E_i=A_{i-1|1}$ and $B_i=B_{0|i-1}$. Then
\[
 -J_3=A_{0|0}-\sum_{j=0}^2 A_{0|0}B_{0|j}
       +\sum_{j=0}^2 A_{j|1}B_{0|j}-I .
\]
In particular this convention uses $-1$ for the constant in the probability expression. The $+1$ printed in \cite[arXiv v2, Eq.~(5)]{brunner2008dim} would shift the local maximum to two. We use \eqref{pir} throughout.

For projective $B_i$ on a common Hilbert space let $L_{\rm add}:\bigoplus_i\ran B_i\to\mathcal H$ add the components. He \cite[Theorem~1]{hegram} obtains \eqref{globalpir} for the class in which the compression of $\one_{[1,\infty)}(L_{\rm add}^*L_{\rm add})$ to each summand dominates $I/n$, and gives an attaining simplex construction. We remove the balance hypothesis by proving a family of supporting inequalities indexed by the slope of the boundary. The case $n=2$ reduces to tilted CHSH \cite{bamps}.

\begin{thm}\label{pirvalue}
For $n\ge2$ and $0\le p\le1$, put $q=(1-p)/(n-1)$. In the commuting model, in finite-dimensional tensor products, and in spatial tensor products with normal states,
\begin{equation}\label{curve}
 \max_{\av{T}=p}\av{S}=f_n(p)
 =\frac{p-q+\sqrt{(p-q)^2+4npq}}{2}.
\end{equation}
Optimizing also over $p$ gives
\begin{equation}\label{globalpir}
 \max\av{-J_n}=\max_{0\le p\le1}\{f_n(p)-p\}
 =\frac{n-1}{n+2\sqrt{n(n-1)}} .
\end{equation}
Local dimension $n$ suffices in both formulas. For $n\ge3$ and $0<p<1$, every pure spatial realization attaining $f_n(p)$ has Schmidt rank at least $n$. Thus $n$ is the minimum possible support dimension of either reduced density operator in such a realization.
\end{thm}

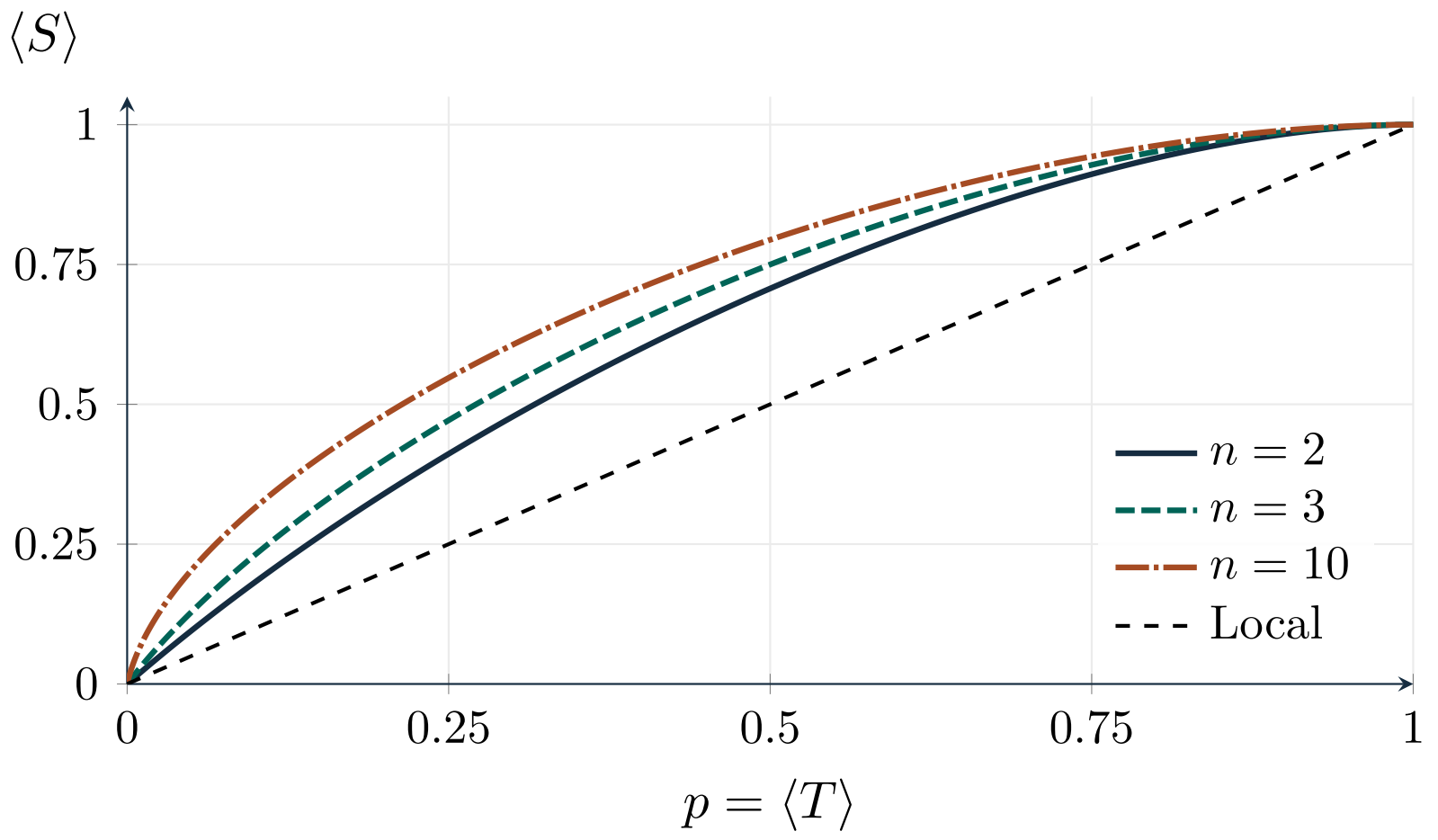
\begin{figure}[t]
\centering
\begin{tikzpicture}
\begin{axis}[width=.69\textwidth,height=5.9cm,xmin=0,xmax=1,ymin=0,ymax=1.05,
  axis lines=left,axis line style={ink},tick label style={font=\small},xlabel={$p=\langle T\rangle$},
  ylabel={$\langle S\rangle$},ylabel style={rotate=-90,at={(axis description cs:-.065,1.025)},anchor=south},
  xtick={0,.25,.5,.75,1},ytick={0,.25,.5,.75,1},grid=major,grid style={black!8},
  legend pos=south east,legend style={draw=none,fill=white,fill opacity=.93,text opacity=1,font=\small},legend cell align=left]
\addplot[ink,very thick,domain=0:1,samples=170,variable=\t] ({\t^2},{(2*\t^2-1+sqrt((2*\t^2-1)^2+8*\t^2*(1-\t^2)))/2});
\addlegendentry{$n=2$}
\addplot[accent,very thick,dash pattern=on 4pt off 1.4pt,domain=0:1,samples=170,variable=\t] ({\t^2},{(\t^2-(1-\t^2)/2+sqrt((\t^2-(1-\t^2)/2)^2+6*\t^2*(1-\t^2)))/2});
\addlegendentry{$n=3$}
\addplot[ochre,very thick,dash pattern=on 7pt off 1pt on 1pt off 1pt,domain=0:1,samples=170,variable=\t] ({\t^2},{(\t^2-(1-\t^2)/9+sqrt((\t^2-(1-\t^2)/9)^2+40/9*\t^2*(1-\t^2)))/2});
\addlegendentry{$n=10$}
\addplot[black,dashed,thick,domain=0:1]{x};\addlegendentry{Local}
\end{axis}
\end{tikzpicture}
\caption{Upper boundary at fixed marginal. The maximum vertical separation from the local line $S=p$ gives the violation of \eqref{pir}. The curves are evaluated directly from \eqref{curve}.}\label{plot}
\end{figure}
\begin{proof}
Write $d=1/n$. For $0<s<1$ set
\begin{equation}\label{const}
 c=1-(1-d)(1-s)^2,\qquad a=s^2/c,\qquad
 \omega=(1-s^2)/c,\qquad t=s/c.
\end{equation}
The operator estimate proved in \app{op} is
\begin{equation}\label{row}
 S-\omega T\preceq a I .
\end{equation}
The slope $\omega$ decreases strictly from $n$ to zero, since its positive numerator decreases and its denominator increases. Each summand of $S$ is bounded above both by $E_i$ and by $T$, using cross-party commutation. Thus $S\preceq I$ and $S\preceq nT$. For $\omega\le0$ the maximum of $\av{S-\omega T}$ is $1-\omega$, and for $\omega\ge n$ it is zero. The deterministic choices $(T,S)=(1,1),(0,0)$ attain these values. On deterministic words $S\le T$, so the classical optimum for every slope is $\max(0,1-\omega)$.

For attainment put $\ell=t-a=s(1-s)/c$ and $G=\ell I+(1-\ell)\one\one^T$. Since $c-s(1-s)=s+d(1-s)^2>0$, we have $0<\ell<1$. Let $v_i$ be the columns of $G^{1/2}$, which are real unit vectors. Let $E_i$ be the standard basis projectors, $T=\ket{+}\bra{+}$ with $\ket{+}=n^{-1/2}\sum_i\ket{i}$, and $B_i=v_iv_i^T$. Set
\begin{equation}\label{strategy}
 \psi=n^{-1/2}\sum_i\ket{i}\otimes v_i,\qquad
 \eta=\frac{(cT+t^{-1}(I-T))\psi}{\|(cT+t^{-1}(I-T))\psi\|}.
\end{equation}
Suppress tensor identities. On the uniform direction and its orthogonal complement the eigenvalues of $G$ are $g=n-(n-1)\ell$ and $\ell$. Put $L=\sum_i E_iB_i$ and $A=c^{-1}T+(I-T)(aI+\sum_i B_i)$. The columns chosen from $G^{1/2}$ give $\sum_i B_i=G$ in Bob's basis. The coefficient matrix of $\psi$ is $G^{1/2}/\sqrt n$, so $(I-T)\psi$ has Bob component orthogonal to the uniform direction. On this component $aI+G$ acts by $a+\ell=t$. Hence $L\psi=\psi$, $A^{-1}\psi=(cT+t^{-1}(I-T))\psi$ and
$LA^{-1}\psi=(cg/n+(n-1)\ell/(nt))\psi=\psi$.
Since $A-L=aI+\omega T-S$, equality holds. With $N_s=s(1+(n-1)s)+(n-1)(1-s)$ this gives
\[
 p=\frac{s(1+(n-1)s)}{N_s},\qquad
 q=\frac{1-s}{N_s},\qquad
 \av S=a+\omega p=\frac{ns}{N_s}.
\]
The odds $p/(1-p)$ increase from zero to infinity. The displayed value of $\av S$ is the positive root of $x^2-(p-q)x-npq=0$. Endpoints are deterministic. Setting $\omega=1$ gives $s/(1-s)=\sqrt{1-1/n}$ and \eqref{globalpir}, since \eqref{row} is attained for that slope. For $n=2,3$ the respective violations are $(\sqrt2-1)/2$ and $(4\sqrt6-6)/15$. The limit is $1/3$. The support assertion follows from \Lem{rowequal} below.
\end{proof}

\begin{lem}[Equality on one row]\label{rowequal}
For $n\ge3$ and $0<s<1$, any unit equality vector of \eqref{row} with projective measurements generates a subspace on which the measurements and state are unitarily equivalent to \eqref{strategy}. In particular at $s=1/(1+\sqrt n)$ the state in that representation is maximally entangled. There each of $T,E_i$ acts on the state as a bounded self-adjoint polynomial in the $B_i$.
\end{lem}
\begin{proof}
Write $Q=T,\ P=I-Q$. Let $\eta$ be a unit equality vector, and take $\psi$ proportional to $A\eta=L\eta$, normalized. This vector is nonzero since $A$ is strictly positive. As $L$ is a projection, $L\psi=\psi$ and $LA^{-1}\psi=\psi$. Thus the compression inequality is an equality for $\psi$. Put $\psi_i=E_i\psi$, $u_i=Q\psi_i/\sqrt d$, $V_i=E_i/\sqrt d$. The equality conditions \eqref{eqconditions} of \app{op} give
\[
 E_i Q E_i\psi=d\psi_i,\qquad Q E_j Q u_i=d u_i,\qquad
 B_iP\psi=\ell P\psi_i .
\]
We have $V_i u_i=\psi_i$, $B_i u_i=u_i$ and $Q V_j u_i=\sqrt d\,u_i$. Applying $QE_j$ to $B_iP\psi=\ell P\psi_i$ and using $QE_jQ u_h=d u_h$ gives
\[
 B_i\big(u_j-d\sum_h u_h\big)=\ell(\one[i=j]-d)u_i .
\]
Taking $j=i$ gives $d B_i\sum_h u_h=(1-\ell+\ell d)u_i$. Substitution gives $B_i u_j=G_{ij}u_i$ for all $i,j$. Self-adjointness and $G_{ij}>0$ imply all $u_i$ have equal norm and $\av{u_i,u_j}=G_{ij}/n$, since $\sum_i\|u_i\|^2=1$. Thus the vectors $V_j u_i$ have Gram entries $\delta_{jk}G_{il}/n$ for the pairs $(j,i),(k,l)$. Identify them with $\ket{j}\otimes v_i/\sqrt n$. Their span is invariant under $E_j,Q,B_i$, with exactly the asserted matrices. It contains $\psi$, and hence $\eta$ by the inverse of $A$ on this finite-dimensional invariant subspace. Conversely the vectors are generated by the measurements from $\eta$.

For a pure spatial realization the map $B\mapsto B\eta$ from Bob's algebra has this entire $n^2$-dimensional image on the cyclic space. Indeed, $(v_iv_i^T)(v_jv_j^T)=G_{ij}v_iv_j^T$ and every $G_{ij}$ is nonzero. On Alice's side $n E_i T E_j=\ket i\bra j$. Thus the two cyclic representations contain all matrix units, and the state in \eqref{strategy} has full Schmidt rank. To bound the original Schmidt rank even after dilation, note that the $n^2$ independent Alice matrix units and Bob matrix units have a nonsingular matrix of joint expectations in this model. In Schmidt bases, the pairing of the matrix units $e_{ij}$ with $e_{kl}$ equals $\sqrt{\lambda_i\lambda_j}\,\delta_{ik}\delta_{jl}$, with $\lambda_i$ the positive eigenvalues of the reduced state in the model. This proves nonsingularity independently of the local bases. If the original Schmidt rank is finite, say $r$, that same matrix factors through the $r^2$-dimensional space of matrices compressed to the Schmidt supports. Thus $n^2\le r^2$. An infinite Schmidt rank already satisfies the lower bound, and local isometric dilation preserves it. This proves the assertion for pure normal spatial realizations, without identifying unused ambient dimensions with support dimension.

At the stated $s$, $p=q=d$, and the positive matrix $(cQ+t^{-1}P)G^{1/2}$ is scalar, since its squared eigenvalues are proportional to the equal Schmidt probabilities. In this representation transposition transfers operators to the other side. Explicitly, with $R=\sum B_i$, put $Q'=(R-\ell I)/(g-\ell)$ and $D'=g^{-1/2}Q'+\ell^{-1/2}(I-Q')$. The polynomials $Q',D'B_iD'$ transfer $Q,E_i$ on $\eta$. They need only have these actions on the cyclic subspace.
\end{proof}

\subsection{The sharp bound for a prescribed spectral dual}\label{spectralgap}

A restriction on the dual operator can change the bound even when the attaining strategy satisfies the corresponding feasibility test. We quantify the loss for the spectral choice in \cite{hegram}. Write $v_n$ for \eqref{globalpir}. In this subsection $R=\sum_i B_i$, $L=L_{\rm add}$ is the addition map introduced before \Th{pirvalue}, $\Gamma=L^*L$, and $P_i$ projects onto summand $i$ of its domain. For $u>0$, He uses
\[
 Z=(I-R)_+,\qquad Z+B_i\preceq(1+u)I\quad(1\le i\le n).
\]
These inequalities imply $-J_n\preceq uI$. Indeed
$-J_n=-I+\sum_i E_iB_i+(I-T)(I-R)$ and the last term is at most $Z$ by commutation and $0\preceq I-T\preceq I$. By \cite[Theorem~2]{hegram} feasibility is equivalent to
\begin{equation}\label{hecriterion}
 P_i h_u(\Gamma)P_i\preceq uP_i,\qquad h_u(x)=\frac{x(1-x)_+}{x+u}.
\end{equation}
To verify the criterion, put $M=(1+u)I-Z=uI+\min(R,I)$. Then $B_i\preceq M$ is equivalent to $P_iL^*M^{-1}LP_i\preceq P_i$ by testing the contraction $M^{-1/2}LP_i$. Since $LL^*=R$, functional calculus gives $(1+u)L^*M^{-1}L=\Gamma+h_u(\Gamma)$, and $P_i\Gamma P_i=P_i$. This proves \eqref{hecriterion} also for singular $R$.

\begin{thm}\label{dualprice}
For $n\ge3$ and $0<u\le1/3$,
\begin{equation}\label{heprice}
 \sup_{B_1,\ldots,B_n}\max_i\|P_i h_u(\Gamma)P_i\|
 = M_n(u):=\max_{0\le x\le1}\frac{n-1-x}{n-2x}\,\frac{x(1-x)}{x+u}.
\end{equation}
The supremum over arbitrary projections is attained by rank-one projections on a two-dimensional space. The smallest $u>0$ making the prescribed dual feasible for every family is the unique root of $M_n(u)=u$ in $(v_n,1/3)$.
\end{thm}
\begin{proof}
Fix a unit vector $e$ in block $i$ and write $\mathbb E_e$ for its spectral expectation under $\Gamma$. Its distribution is supported on $[0,n]$ and has mean one. Moreover
\begin{equation}\label{cubicmoment}
 \mathbb E_e[(x-1)^2(x-n+1)]\le0 .
\end{equation}
In fact $(\Gamma-I)e$ is orthogonal to block $i$, and the compression of $\Gamma$ to the remaining blocks is bounded above by $(n-1)I$ by Cauchy--Schwarz for the sum of $n-1$ vectors.

Let $r$ maximize the right side of \eqref{heprice}. Then $0<r<1/2$, since both factors are positive inside $(0,1)$, the weight is decreasing, and $h_u$ is strictly decreasing from $1/2$ to $1$ with negative derivative at $1/2$. Put
\[
 y=n-r,\qquad d=n-1-2r,\qquad
 p(x)=C(x-y)^2(x+d),\qquad C=\frac{h_u(r)}{(n-2r)^2(n-1-r)}.
\]
The monic cubics $p/C$ and $(x-1)^2(x-n+1)$ have the same quadratic coefficient $-(n+1)$. Their difference is affine. By \eqref{cubicmoment},
$\mathbb E_e p\le p(1)=M_n(u)$.

To prove $p\ge h_u$, note that $p(r)=h_u(r)$ and
\[
 \frac{p'(r)}{p(r)}=\frac{-2}{n-2r}+\frac{1}{n-1-r}
 =\frac{h'_u(r)}{h_u(r)}
\]
by stationarity. Consequently $(x+u)p(x)-x(1-x)=C(x-r)^2 q(x)$ for a monic quadratic $q$ whose linear coefficient is $u-n-1+2r$. On $[0,1]$ its derivative is at most $2+u-n-1+2r<0$. Since $q(1)>0$, this proves the desired inequality there. On $[1,n]$ it follows from $d>0$. This gives the upper bound.

For the reverse inequality take unit vectors $a,b$ with
\[
 |\langle a,b\rangle|^2=\frac{(1-r)(n-1-r)}{n-1}.
\]
Use the projection onto $a$ once and that onto $b$ for the other $n-1$ settings. The two nonzero eigenvalues of $\Gamma$ are $r,n-r$ by the trace and determinant of $R$ on their span. The first block is orthogonal to the kernel, since $a,b$ are independent. Its mean is one, so its weight at $r$ is $(n-1-r)/(n-2r)$. This attains \eqref{heprice}.

The function $M_n$ is continuous and strictly decreasing, by evaluating at a maximizer for the larger $u$. At $u=1/3$ one has $h_u\le1/3$ by completing the square and the weight is strictly below one. Put $w=(n-1)/n$. At $x=v_n/\sqrt w$ one has $w h_{v_n}(x)=v_n$ since $v_n(x+v_n)-wx(1-x)=w(x-v_n/\sqrt w)^2$, as in \cite[Eq.~(10)]{hegram}. The weight in \eqref{heprice} exceeds $w$ by $(n-2)x/[n(n-2x)]$. This proves $M_n(v_n)>v_n$ and the root assertion.
\end{proof}

In particular the obstruction is specific to this choice of $Z$. The operator bound \eqref{row} attains the smaller value $v_n$ at slope one. The example in \cite[Sec.~5.1]{hegram} illustrates the converse distinction, as a family failing the balance hypothesis can still pass \eqref{hecriterion}.

\begin{cor}\label{dualseparate}
For every family of Bob effects $0\preceq B_i\preceq I$ on any Hilbert space and the parameters of \eqref{const}, there exists a bounded self-adjoint $Z$ with
\[
 Z\succeq0,\qquad Z\succeq\omega I-R,\qquad
 Z+B_i\preceq(\omega+a)I\quad\text{for all }i .
\]
At $\omega=1$ and $n\ge3$ there are qubit projections for which every such $Z$ fails to commute with $R$.
\end{cor}
\begin{proof}
First suppose the space is finite dimensional. If the inequalities were infeasible, the affine space of tuples
\[
 (Z,\ Z-\omega I+R,\ ((\omega+a)I-B_i-Z)_i)
\]
would have positive distance from the product of the positive cones. Indeed distance tending to zero would bound $Z$ from below and above by the first and last entries, giving a convergent subsequence and a feasible limit. Strict separation gives positive multipliers $X,Y,\tau_i$ whose summed trace pairing with every tuple is negative. Varying $Z$ gives $X+Y=\sum_i\tau_i=\rho$, which has positive trace. Normalize it to trace one. The strict separation then reads
\[
 \sum_i\Tr(B_i\tau_i)+\Tr((\omega I-R)Y)>\omega+a .
\]
Purify $\rho$ in an eigenbasis. On its support Alice uses the transposes of $\rho^{-1/2}\tau_i\rho^{-1/2}$ for $E_i$ and of $\rho^{-1/2}Y\rho^{-1/2}$ for $I-T$. These are valid effects and give $\av{S-\omega T}>a$, contradicting \eqref{row} after local dilation.

For an arbitrary space compress the effects to any finite-dimensional subspace. Its solution extends by zero into the weak-operator compact interval $[0,(\omega+a)I]$. The closed conditions obtained by testing the inequalities on any finite set of vectors therefore have the finite intersection property. This gives a single solution. Finally a feasible $Z$ commuting with $R$ must dominate $(\omega I-R)_+$ by spectral decomposition. At slope one \Th{dualprice} gives qubit projections for which even this least commuting choice fails. The existence argument concerns operators on Bob's space. It does not require $Z$ to belong to the algebra generated by the $B_i$, and we use \app{op} for the commuting-model bound.
\end{proof}

\section[Simultaneous equality and three-colouring]{Simultaneous equality and quantum three-colouring}\label{cover}

The equality relations in \sect{trade} impose compatibility conditions when different rows use the same measurements. To derive these conditions, suppose first that $T_1,\ldots,T_n$ are the outcomes of a single measurement and $E_1,\ldots,E_n$ the outcomes of a second. For each pair $(l,i)$ let Bob have a binary event $B_{li}$. At $s=1/(1+\sqrt n)$ the constants of \eqref{const} satisfy $na+\omega=\sqrt n$. Summing \eqref{row} gives
\[
  2\sum_{l,i=1}^n (T_l+E_i-I)B_{li}\preceq 2\sqrt n\,I .
\]
In the intermediate-state inequality of Bechmann-Pasquinucci and Gisin \cite{bgshort,bglong}, test $(l,i)$ scores $(2T_l-I)B_{li}+(2E_i-I)B_{li}$ for its two predictions. Only the predetermined pair can score positively, giving local bound two. Mutually unbiased bases on a maximally entangled state attain $2\sqrt n$ \cite[Eq.~(22)]{bglong}. The compression identities at equality are those of mutually unbiased measurements \cite{tavakoli,mum}.

We replace the partition defining $T_l$ by overlapping sets, keeping the same $E_i$ in every row. The extra setting and outcomes in \eqref{hardtable} ensure facetness and force simultaneous equality in the row bounds. The resulting projections encode graph colouring. We use Harris's graph theorems \cite{harris}. For related undecidability results see \cite{fritz}.

Following the conventions of \cite{harris}, write $q$ for finite-dimensional tensor products, $qs$ for spatial tensor products with normal states, $qa$ for the closure of $q$, and $qc$ for commuting strategies. The closure of $qs$ also equals $qa$, by finite Schmidt truncation and compression to finite-dimensional POVMs. For a graph $G$, the condition $\chi_r(G)\le3$ means that the correlation set $r$ contains a perfect strategy for the synchronous three-colouring game. Equal input vertices must receive equal colours, and adjacent vertices must receive different colours. For a synchronous game, a perfect spatial strategy exists exactly when a perfect finite-dimensional strategy does \cite[arXiv v1, Corollary~3.11]{kps}. We will also need a passage from equality in the Bell bound to a representation of the colouring relations.

\begin{thm}\label{hard}
From a finite simple graph $G$ one can effectively produce an integer facet $F\ge0$ with two measurements of $(7n+1,n+1)$ outcomes on Alice's side and $4n^2+1$ binary measurements on Bob's side. Here $n=v^2$ for a computable integer $v\ge32$. The commuting bound $-\av F\le4(\sqrt n-1)$ holds. The conditions below are equivalent within each row of the table.
\begin{center}
\begin{tabular}{@{}ll@{}}
\toprule
Property of the bound & Equivalent condition\\ \midrule
Attained in $q$, or attained in $qs$ & $\chi_q(G)\le3$\\
Equal to the supremum in $q$ or $qs$ & $\chi_{qa}(G)\le3$\\
Equal to the supremum in $qc$ & $\chi_{qc}(G)\le3$\\ \bottomrule
\end{tabular}
\end{center}
Each test is undecidable. Within this class there are facets with an unattained spatial supremum, and facets whose commuting value strictly exceeds the spatial supremum.
\end{thm}

Attainment in $q$ and attainment in $qs$ can differ even for a bipartite facet. For the binary $I_{3322}$, the spatial supremum is attained, but no finite-dimensional strategy attains it \cite{coladangelo2026,douglas2026}. The mixed-outcome $J_3$ in \sect{trade} instead has a three-outcome measurement and attains its optimum in local dimension three. For the facets in \Th{hard}, exact spatial attainment of the displayed bound implies finite-dimensional attainment.

\subsection{The coefficients and the tight face}
Take $n=v^2$ with $v\ge32$. Let $C_1,\ldots,C_{4n}$ be nonempty subsets of a set $\mathcal V$ such that each letter occurs four times. Put $H_{xl}=\one[x\in C_l]$. Alice's first events are $A_0$ and $A_x$ for $x\in\mathcal V$, her second are $E_1,\ldots,E_n,D$. Write $T_l=\sum_{x\in C_l}A_x$. With independent binary events on Bob's side, define
\begin{equation}\label{hardtable}
 F=4(I-A_0)-\sum_{l=1}^{4n}\sum_{i=1}^n(T_l+E_i-I)B_{li}-4(D-A_0)B_* .
\end{equation}
At a deterministic first answer $0$ there is no positive gain. At $x\ne0$ the total positive gain is four, from four ordinary columns or from the last column. Thus each Alice word extends to a tight word.

The tight face has codimension $1+n\dim\ker H$. Indeed, the Bob-independent part of a functional annihilating all tight words is additive in the two Alice answers. It vanishes for first answer $0$ at every second answer, so is a function $\lambda_x$ of the first answer alone with $\lambda_0=0$. Up to the sign in \eqref{hardtable}, each ordinary Bob coefficient is a multiple $\mu_{li}$ of $T_l+E_i-I$. An additive function vanishing on $C_l^c\times\{i\}$ and $C_l\times\{i\}^c$ has exactly this form, and these are the ties. Complements are taken in the full answer sets, including $0$ and $D$, respectively. Likewise the last coefficient is a multiple $\mu_*$ of $D-A_0$. The remaining equations are precisely $H\mu_{\cdot i}=\lambda=\mu_*\one$. Since $H\one=4\one$, the claimed dimension follows.

At $s=1/(v+1)$ in \eqref{const}, $a=1/[2(v+1)]$ and $\omega=v-na>1$. The extra answer $D$ matters. In \app{vacant} we prove that, for $\kappa=3/(2n)$,
\begin{equation}\label{vacrow}
 S_l=\sum_i(T_l+E_i-I)B_{li}\preceq aI+\omega T_l-\kappa D .
\end{equation}
Sum over $l$, use $\sum_l T_l=4(I-A_0)$ and $(D-A_0)B_*\preceq D$ to obtain
\begin{equation}\label{hsum}
 -F\preceq4(v-1)I-4(\omega-1)A_0-4(n\kappa-1)D .
\end{equation}
At equality, or along an approximating sequence, the probabilities of both extra answers vanish or tend to zero and the same holds for each row deficit. Merge the extra answers into ordinary answers of their respective measurements. This changes the scores by at most a fixed multiple of the two probabilities, since opposite events commute. The problem is now simultaneous equality in \eqref{row}, with a common $n$-outcome measurement and a common measurement $(A_x)$. Conversely, set both extra events and $B_*$ to zero. The fourfold cover then gives $\sum_l\av{T_l}=4$, so their simultaneous equality gives the bound in \eqref{hsum}.

\subsection{From the graph to a full-rank incidence matrix}
A projection representation on a nonzero Hilbert space assigns projections $P_x$, possibly zero, with $\sum_{x\in C_l}P_x=I$ for every $l$. We consider exact matrix representations, sequences of matrices with errors tending to zero in normalized Hilbert--Schmidt norm, and exact representations in a unital $C^*$-algebra with a faithful tracial state. In the last case we may pass to the von Neumann algebra in the trace representation, so that spectral projections are available. In dimension $m$ we write $\operatorname{tr}=\Tr/m$ and $\|X\|_2^2=\operatorname{tr}(X^*X)$. In an exact context the projections are pairwise orthogonal by compressing their sum by any one of them.

Adjoin a disjoint triangle to $G$. Introduce a triple of symbols $p_{u,1},p_{u,2},p_{u,3}$ for each vertex $u$. For each edge $uw$ and colour $j$ introduce the triple $p_{u,j},p_{w,j},z_{uw,j}$ with a fresh last symbol. Each triple is required to sum to the identity. Take two copies of each triple. Pad this list by repeating the first triple until its length is the least square $n\ge1024$ at least as large as the doubled list. Give each occurrence its own letter. Let $D_j$ be the $j$th triple of occurrences and $\sigma$ a cyclic permutation of the occurrences of each symbol. Our first $n$ columns are the $D_j$. The remaining $3n$ are
\[
 (D_j\setminus\{x\})\cup\{\sigma(x)\}\qquad(x\in D_j).
\]
Subtraction of equations identifies all copies of a symbol, also in the limit for approximations. Each original letter occurs once in the first group and three times in the second. The first-group index identifies the triple. Among its three replacement columns exactly one omits the given occurrence, which identifies it within the triple. Thus the patterns of the original letters are distinct.

Choose a four-element set $U$ of first-group column indices, $a_0\in U$ and a first-group index $b_0\notin U$. Adjoin $4n$ letters by their membership patterns
\[
 U,\qquad (U\setminus\{a_0\})\cup\{j\}\quad(j\notin U),\qquad
 (U\setminus\{i\})\cup\{b_0\}\quad(i\in U\setminus\{a_0\}).
\]
After subtracting the first row, the differences are the edge vectors of a spanning tree on the column indices. Indeed the edges join $a_0$ to every vertex outside $U$ and join each of the other three vertices of $U$ to $b_0$. Rooting the tree shows that the signed edge vectors form an integral basis of the zero-sum lattice, since every difference from the root is a sum along a path. Restoring the first row, whose entries sum to four, gives determinant of absolute value four. Each new letter belongs to at least three first-group columns. Three times the sum of the first-group equations minus the sum of the others has zero right side, zero coefficient on original letters and strictly positive coefficient on every added letter. Positivity forces the latter projections to vanish. For approximations take normalized traces and use $\|P\|_2^2=\operatorname{tr}(P)$ for a projection. Conversely use zero projections. Thus the representation problem is unchanged, all patterns are distinct, and \eqref{hardtable} is a facet.

\subsection{Extracting projections from equality}
\paragraph{The tracial quotient.}
After merging, write $X_x=A_x$. All measurements in the extraction argument are projective, using the local dilation in \sect{circuits} before merging outcomes. At simultaneous equality, \Lem{rowequal} provides for every generator $g\in\{T_l,E_i\}$ a bounded self-adjoint operator $g'$ on the opposite side with $g\eta=g'\eta$. Let $\tau(a)=\av{\eta,a\eta}$ on the generated Alice algebra. For any Alice word $a$, self-adjointness and cross-party commutation give
\[
 \tau(ga)=\av{g\eta,a\eta}
        =\av{g'\eta,a\eta}
        =\tau(ag).
\]
Moving the generators successively proves that $\tau$ is a trace. Its null space $\mathcal I_\tau=\{a:\tau(a^*a)=0\}$ is consequently a two-sided $*$-ideal. We work in the quotient with its faithful trace. The $X_x$ belong to the generated algebra because distinct membership patterns separate the letters. Explicitly, each $X_x$ is the product over $l$ of $T_l$ or $I-T_l$ prescribed by its pattern. The one-row model implies
\[
 E_iT_lE_i=d E_i,\qquad T_lE_iT_l=d T_l,\qquad d=1/n .
\]
These are equations in the quotient because the defects annihilate $\eta$. Consequently
\begin{equation}\label{project}
 P_x=n\sum_i E_i X_x E_i
\end{equation}
is a projection. Indeed, an incident column gives $X_x\preceq T_l$ and hence $X_xE_iX_x=dX_x$. Therefore
\[
 P_x^2=n^2\sum_iE_iX_xE_iX_xE_i
      =n^2d\sum_iE_iX_xE_i=P_x.
\]
Summing \eqref{project} over a context gives $n\sum_iE_iT_lE_i=I$.

\paragraph{Finite-dimensional representations from spatial attainment.}
For a spatial strategy with a normal state, purify the state by a local ancilla. Pad the Schmidt bases by zero coefficients as necessary and write $M$ for the diagonal matrix of Schmidt coefficients. Alice's reduced density operator is $\rho_A=M^2$. A self-adjoint mirror identity reads $gM=M(g')^T$. Taking adjoints and multiplying shows $g\rho_A=\rho_Ag$. Thus every generator preserves every eigenspace of $\rho_A$. Moreover any polynomial defect $W$ in the displayed relations satisfies $W\eta=0$, equivalently $WM=0$, and vanishes on every eigenspace with positive eigenvalue. The positive trace-class operator $\rho_A$ has at least one such eigenspace, and each is finite dimensional. Restricting the generators to one of them gives a finite-dimensional projection representation. This proves the equivalence of exact $q$ and $qs$ attainment for this construction. A commuting supremum is attained by compactness of the state space of the universal algebra of the measurements.

\paragraph{Approximate matrices from a limit of correlations.}
For the relation between approximate synchrony and tracial models, see \cite{vidick,culf}. In our setting the operators on the opposite site that reproduce the action on the state are polynomials. We give the spectral truncation argument for these relations.

Suppose finite-dimensional strategies approach the stated bound. Purify and dilate them locally, and pass to a subsequence with all word moments converging. The limiting moments give a commuting strategy by completing the word space for their positive inner product, after removing null vectors. Left multiplication by each projection is contractive. All preceding identities hold in its tracial quotient on Alice's side. We now obtain matrix approximations in normalized Hilbert--Schmidt norm.

Let $Z_x=n\sum_iE_iX_xE_i$ be the fixed polynomials in \eqref{project}, evaluated along the sequence. Their norms are uniformly bounded. The finite list of defects
\[
 W_x=Z_x^2-Z_x,\qquad
 W_l=\sum_{x\in C_l}Z_x-I
\]
has norm on the state tending to zero. Each $Z_x$ also has a uniformly bounded self-adjoint opposite polynomial $Z'_x$ agreeing on the limiting vector. To obtain it, transfer a product by reversing the order of its generator mirrors. For a self-adjoint input take the Hermitian part of the result. The adjoint has the same action on the limiting vector by the reversed-word rule applied to the adjoint word. The graph is fixed throughout this limit. In particular the degrees and coefficients of the mirror polynomials are independent of the sequence index.

Suppress the sequence index and write $M$ for the diagonal matrix of Schmidt coefficients, padding by zeros. Then $\Tr M^2=1$. In unnormalized Hilbert--Schmidt norm,
$\|Z_xM-M(Z'_x)^T\|_{\rm HS}\to0$.
Hence $\|[M,Z_x]\|_{\rm HS}\to0$ by pairing transposed entries and using
\[
 |ta-sb|^2+|sa-tb|^2=(s-t)^2(|a|^2+|b|^2)+2st|a-b|^2 .
\]
Here $s,t$ are two nonnegative Schmidt coefficients and $a,b$ are the corresponding entries of $Z_x,(Z'_x)^T$. Both matrices are self-adjoint. Summing gives $\|[M,Z_x]\|_{\rm HS}^2\le 2\|Z_xM-M(Z'_x)^T\|_{\rm HS}^2$.
For $R_b=\one_{(b,\infty)}(M^2)$ we have $\int_0^\infty\Tr R_b\,\dd b=1$ and for every defect $W$,
$\int_0^\infty\|W R_b\|_{\rm HS}^2\,\dd b=\|WM\|_{\rm HS}^2\to0$.
Also
\[
 \int_0^\infty\|(I-R_b)Z_xR_b\|_{\rm HS}^2\,\dd b
 \le\sum_{ij}|M_{ii}^2-M_{jj}^2|\,|(Z_x)_{ij}|^2
 \le2\|Z_x\|\|[M,Z_x]\|_{\rm HS}.
\]
Let $\varepsilon$ be the integral of the sum of all the squared defect errors and all the squared off-diagonal errors just displayed. Then $\varepsilon\to0$. Since $\int\Tr R_b\,\dd b=1$, averaging gives a cut $R=R_b\ne0$ for which that sum divided by $\Tr R$ is at most $2\varepsilon$ (and zero when $\varepsilon=0$). On $\ran R$ put $\widetilde Z_x=RZ_xR$ and use the normalized Hilbert--Schmidt norm. The identity
\[
 \widetilde Z_x^{\,2}-\widetilde Z_x
 =R(Z_x^2-Z_x)R-RZ_x(I-R)Z_xR
\]
shows that the idempotence defects tend to zero. The same cut is used for every letter and every context. The first term is controlled by the defect error and the second by the off-diagonal error times the uniform bound on $\|Z_x\|$. The context sums are controlled directly by $RW_lR$. Finally replace $\widetilde Z_x$ by its spectral projection on $[1/2,\infty)$. The scalar inequality
$\operatorname{dist}(t,\{0,1\})\le2|t^2-t|$ for real $t$ shows that this changes it by at most twice its idempotence error in normalized norm. The resulting projections have context sums tending to the identity. This is the required sequence of matrix projection representations with errors tending to zero.

The same argument identifies the graph projection systems with the three game conditions in \Th{hard}. Synchrony gives the mirror identities because the squared norm of the difference on the state is the mismatch probability for the corresponding colour indicator. The edge constraints give $\tau(PQ)=0$ for the two equal-colour projections on adjacent vertices. Since $\tau((PQ)^*PQ)=\tau(QPQ)=\tau(PQ)$, faithfulness implies $PQ=0$. The third symbol is $I-P-Q$. For a sequence converging to a perfect game correlation, use the vertex projections and these same self-adjoint polynomials before taking the limit. Their mirrors use the corresponding projections at the other player. All idempotence and context defects vanish on the limiting vector, even though the edge polynomials at a finite stage need not be projections. The spectral cut and rounding above therefore apply simultaneously to the vertex and edge symbols. Conversely a tracial representation gives a game strategy by left and right multiplication on its trace Hilbert space, in matrices equivalently using transposes and a maximally entangled state.

\subsection{Realizing the rows}
Given an exact representation, amplify by $M_n$ with its normalized trace. For an original occurrence $x\in D_j$ set $X_x=\ket{j}\bra{j}\otimes P_x$, for an auxiliary letter use zero, and take $E_i$ to be Fourier basis projections on the first factor. These are complete measurements. Within each context the summands have orthogonal second factors. On the block belonging to $P_x$ in this context, $T_l$ and $E_i$ reduce to two rank-one projections with overlap modulus $1/\sqrt n$. For unit vectors $\xi,\zeta$ with real positive overlap $1/\sqrt n$ after a phase choice, their sum and difference are eigenvectors of $\ket{\xi}\bra{\xi}+\ket{\zeta}\bra{\zeta}-I$ with eigenvalues $\pm1/\sqrt n$. The orthogonal complement has eigenvalue $-1$. The positive part of $T_l+E_i-I$ therefore has normalized trace $1/(n\sqrt n)$ after summing the blocks, since their second-factor projections sum to the identity. Bob uses its positive spectral projection by right multiplication. Each row yields $1/\sqrt n=a+\omega/n$, and \eqref{hsum} is saturated.

For approximate projections, normalize each original triple separately. For sum $U$ use $U^{-1/2}P_xU^{-1/2}$ on its support and complete the kernel by one answer. The error tends to zero in normalized norm. Indeed with $K_x=U^{-1/2}P_x$ one has $\|K_x\|\le1$, $P_x=\sqrt U K_x$, and $\|I-\sqrt U\|_2\le\|I-U\|_2$. Thus $\|K_x-P_x\|_2\le\|I-U\|_2$ and $\|K_xK_x^*-P_x\|_2\le2\|I-U\|_2$. The kernel projection has normalized $2$-norm at most $\|I-U\|_2$. Use the resulting POVM in the same construction. Every subsequence has a further subsequence on which all tracial word moments converge, since there are countably many words of uniformly bounded norm. Quotienting by the null ideal of the limiting trace gives the exact projection and context equations. Normalization does not change these moments in the limit, by telescoping and Cauchy--Schwarz. With $n$ fixed, the same holds after amplification. Bob's positive spectral projection gives the trace of the positive part for each summand. Uniform polynomial approximation of $x_+$ on $[-1,1]$ therefore gives the same limiting score on every such subsequence, even if the spectral projections themselves do not converge. The scores converge to the bound.

For the game use these normalized vertex triples on a maximally entangled state, with transpose on the other side. Joint probabilities are normalized traces of two effects. In the limit the unequal-colour terms at a single vertex vanish by orthogonality, as do the equal-colour terms on an edge by its complement equation. There are only finitely many losing terms.

This proves the equivalences. Harris \cite[arXiv v2, Corollary~4.13]{harris} proves undecidability of $\chi_r(G)\le3$ for each $r\in\{q,qa,qc\}$. The separation argument preceding his Corollary~4.12 supplies graphs with $\chi_{qa}(G)=3<\chi_q(G)$ and with $\chi_{qc}(G)=3<\chi_{qa}(G)$. The first type gives the stated supremum in $q$ and $qs$, while exact spatial attainment would contradict the finite-dimensional representation extracted above. For the second type the commuting bound is attained, whereas the compact set $qa$ contains no point at that bound. Its maximum, equal to the spatial supremum, is therefore strictly smaller.

A total computable function of the input graph bounding the required dimension whenever the bound is finitely attained would decide the first test by real quantifier elimination. The comparison value $4(\sqrt n-1)$ is an integer because $n$ is a perfect square. The reduction concerns exact comparison to this value and supplies no promise gap for an approximation problem.

\section[Two-valued scores]{Two-valued scores and minimal violations under freezing}\label{two}
Suppose a Bell functional takes exactly two values on deterministic responses. An affine rescaling gives a functional $F$ with values $0$ and $1$. For binary outcomes the rescaled score $2F-1$ belongs to the class $S_2$ of Chen and Deng \cite[Theorem~1]{chenroots}. A familiar example is a sum of pairwise locally orthogonal events \cite{lo}, as in the guessing game of \cite{gyni} and the product-basis constructions of \cite{upbfirst,upb}. For projective measurements the event projections then have orthogonal ranges and their sum is a projection. We ask when the projection identity holds for an arbitrary two-valued score, given only its deterministic table.

A \emph{freezing} fixes all measurements of some parties to deterministic answers. For a nonempty party set $D$, freeze the remaining parties to $w$. Let $\cS(D,w)$ consist of the setting tuples $s$ on $D$ for which some mixed difference
\[
 \left(\prod_{i\in D}\Delta_{s_i}^{a_i,b_i}\right)F(\cdot,w)
\]
is nonzero. Here a difference subtracts the value at answer $b_i$ from that at $a_i$ of the same setting. Since each term uses at most one setting per party, the other answers on $D$ drop out. A family of tuples is \emph{intersecting} if any two agree at some coordinate.

\begin{thm}\label{test}
The following conditions are equivalent.
\begin{enumerate}[label=(\roman*)]
\item Every $\cS(D,w)$ is intersecting.
\item For every projective substitution with commutation between different parties, $F^2=F$. No commutation between settings of the same party is required.
\item All commuting strategies have scores in $[0,1]$.
\item Finite-dimensional tensor products cannot produce a negative score.
\item Finite-dimensional tensor products cannot produce a score above one.
\end{enumerate}
If the test fails, the same measurements on one qubit per party in a failing set give violations at both ends with different states.
\end{thm}
\begin{proof}
Eliminate one reference projector per setting. In the formal expansion of $F^2-F$, each party contributes a constant, a single projector, or an ordered product of projectors of two distinct settings. Products from the same measurement have been reduced. Specify double letters $P_{s_i,a_i}P_{t_i,b_i}$ on $D$ and freeze the outside. Their joint coefficient is the product of the two full differences for $s,t$ with respect to the reference answers. It vanishes by (i). Descend on $|D|$. Once every larger set of double letters has disappeared, this coefficient is a Bell functional of the remaining parties, determined by its deterministic evaluations. Thus it vanishes formally. The part with no doubles vanishes by $F^2=F$ on deterministic words. This proves (ii), which implies (iii) by local projective dilation and hence (iv) and (v).

Conversely choose tuples differing everywhere and retain a witnessing answer pair for each chosen setting. The two choices are compatible. Fix all unused settings. For each party use signs $X,Y$ for its binary measurements. The coefficient of the corresponding ordered double letters in $F^2-F$ is nonzero. The two substitutions
\[
 (X,Y)=(\sigma_x,\sigma_z)\quad\text{and}\quad(\sigma_x,\sigma_x)
\]
are jointly injective on $\Span\{1,X,Y,XY,YX\}$, since the first has kernel spanned by $XY+YX$ and the second detects it. Tensoring, some choice gives a matrix $J$ with $J^2\ne J$. The normalized trace of every word of length at most three at one site agrees with the classical moment of independent fair signs in the first case and identical fair signs in the second. At length three use cyclicity and cancellation of a repeated sign. Thus $\operatorname{tr}J=\operatorname{tr}J^2=\operatorname{tr}J^3$. If $J\succeq0$, then $\operatorname{tr}J(J-I)^2=0$ would imply $J^2=J$. The same argument applies to $I-J$. Eigenvectors for the smallest and largest eigenvalues therefore give the two violations.
\end{proof}

Call $F$ \emph{minimal under freezing} if it admits a quantum violation and every freezing of one party removes all violation. A constant frozen score is allowed. Every violating two-valued functional has such a section.

\begin{thm}\label{minimal}
Let $F$ be minimal under freezing, with $k$ parties. Remove unused settings and merge answers having identical scores in every deterministic context. Then each party has exactly two binary settings. Both $F\ge0$ and $1-F\ge0$ are facets before and after reduction. The number $k\ge2$ is a power of two, and the two commuting quantum endpoints of $F$ are
\begin{equation}\label{endpoints}
 \frac{1-\sqrt{1+2^{2-k}}}{2},\qquad
 \frac{1+\sqrt{1+2^{2-k}}}{2}.
\end{equation}
Both are attained with one qubit per party.
\end{thm}

\subsection{Reduction to binary settings}
By \Th{test} two nonzero blocks $s,t$ differing everywhere must occur on the full party set. A failing proper subset would survive a freezing of the complement, contrary to minimality. A one-party functional cannot violate its deterministic range, so $k\ge2$. Fix party $i$. Collect the mixed differences for $s_{-i}$, over all answer pairs, in a vector $G$ depending on the word at $i$, and do the same for $t_{-i}$ to obtain $H$. These vectors are additive over the settings of $i$. The full blocks ensure that $G$ depends nontrivially on $s_i$ and $H$ on $t_i$. At each fixed word of $i$ they cannot both be nonzero. Otherwise the two everywhere-different tuples on the remaining parties would fail \Th{test} after freezing $i$.

\paragraph{Mutually exclusive additive functions.}
Project $G,H$ separately to real functions $g,h$ using linear functionals that preserve all distinctions among their finitely many values, including zero. Such projections exist by avoiding finitely many proper hyperplanes. We have $gh=0$ at every word. If $g$ had an active setting ignored by $h$, fix the other coordinates with $h\ne0$ and vary that setting. Then $g$ would remain zero. Its setting increment is independent of the other coordinates by additivity, contradicting activity. Thus $g,h$ have the same active settings.

For two distinct active settings $j,l$, the mixed difference of their zero product is
\[
 \Delta_jg\,\Delta_lh+\Delta_lg\,\Delta_jh=0.
\]
On each active setting there is a pair of answers distinguished by both functions. Indeed, if every pair distinguished by one were identified by the other, the latter would be constant. Choose such a pair and set $r_j=\Delta_jg/\Delta_jh\ne0$. The displayed equation gives $r_j=-r_l$. Three active settings would imply both $r_j=r_l$ and $r_j=-r_l$, impossible over $\R$. Here there are at least the two distinct settings $s_i,t_i$, so there are exactly two.

Keeping a fixed distinguishing pair at one setting and varying the pair at the other shows that these slope ratios hold for every pair. After rescaling $h$ and redistributing constants, write $g=U+V$ and $h=U-V$, where $U,V$ depend on the two separate settings. The equality $gh=0$ gives $U(a)^2=V(b)^2=c$ for all $a,b$. Activity gives $c>0$, and each function takes both values $\pm\sqrt c$. Thus each setting's answers split into two nonempty classes. Since the projections preserve equality and zero patterns, the same partitions describe the original vectors. On the two nonzero corners the vector values are opposite because the sum of opposite corners equals the sum of the two zero corners by additivity.

\paragraph{Propagation of settings and answer partitions.}
Both $G$ and $H$ depend on both of these settings, so exchanging $s_i$ and $t_i$ in the opposite pair preserves nonzero full blocks. Repeat this exchange at every party to obtain all $2^k$ blocks of the two-setting cube. Suppose another full block used an outside setting at party $i$. Choose a cube tuple different from it at every party. The vector obtained from this cube tuple on the other parties is already active at both cube settings of $i$, because all cube blocks are nonzero. The vector from the outside tuple is active at the outside setting. Their supports are mutually exclusive by the frozen test, contradicting the two-active-setting conclusion above. There is no outside full block.

Fix a setting of $i$ and a pair of its answers that lie in different classes on one line of the setting cube. Their vector difference is nonzero, so some answer-pair choices at the other parties witness a nonzero full block. Choose a witness for the opposite full block independently. The two witnesses use different settings at every party, so all their answer-pair restrictions can be imposed simultaneously. In this binary restriction all proper freezings still pass the test, and the exchange argument produces a nonzero mixed difference on every cube block. The original answer pair therefore crosses the partition on every parallel line. Reversing the roles of the lines proves equality of their crossing-pair relations, hence equality of the two answer classes, up to their names.

\paragraph{Elimination of residual lower-order dependence.}
Consider a mixed difference using a setting outside the cube or two answers in the same class at some party. We prove that every such difference vanishes by descending induction on the number of differentiated parties. The preceding two paragraphs establish the assertion at full order. For a nonempty proper set $D$, assume the assertion at every higher order. A difference of the indicated type on $D$ has zero difference at every setting of each party outside $D$, so it is a constant $c$ as a function of their words. Choose a tuple of cube settings differing from the given tuple at each party of $D$, and extend it to a full cube block. This block has a nonzero full mixed difference, so for suitable answer pairs its restricted difference on $D$ is nonzero at some freezing of the complement. If $c\ne0$, that same freezing would exhibit two everywhere-different members of $\cS(D,w)$, contrary to \Th{test} and minimality. Thus $c=0$. At $|D|=1$ this removes every dependence on an outside setting and every distinction between answers in the same class. The reduced functional has precisely the two binary settings at each party claimed above.

\subsection{The commutator identity and its scale}
Write $T=1-2F$ and use binary signs $X_i,Y_i$. In the five-dimensional local word space above, evaluation on deterministic signs has kernel spanned by $XY-YX$. By the proof of \Th{test}, freezing any one party makes $T^2-I$ vanish as a formal expression. Intersecting these kernels in the tensor product gives
\begin{equation}\label{commid}
 T^2-I=c\prod_i[X_i,Y_i],\qquad t_s t_{\bar s}=(-1)^{|s|}c ,
\end{equation}
where $t_s$ is the coefficient of the full sign string with setting tuple $s$, $|s|$ counts second settings, and $\bar s$ is the opposite tuple. The second identity follows by comparing ordered words, so $c\ne0$. Taking adjoints forces $k$ even. For opposite strings on the other $k-1$ parties their conditional coefficients on the last party are affine functions $a+bx+dy$ with nonzero slopes. Each vanishes on at most two corners, and their nonzero sets are disjoint. Each must therefore vanish on a diagonal, giving $|b|=|d|$. Flipping one slot at a time gives $|t_s|=\lambda=\sqrt{|c|}$.

Use orthogonal Pauli axes at every party. By \eqref{commid} and $c\ne0$, the product of commutators commutes with $T$. Conjugation by this invertible product multiplies each string by $(-1)$ to the power of its order. Linear independence forces all odd-order coefficients to vanish. To determine $\lambda$, put $W=T/\lambda$. For a fixed tuple on a nonempty set of parties, consider its full coefficient after fixing the $r$ missing parties. Every such value lies in $2^r\Z$. For $r=0$ this follows from the signs of the full coefficients. For $r>0$ a single sign flip changes the value by twice a value at the preceding layer. All values are therefore congruent modulo $2^r$. Some value is zero, since the coefficient of the opposite tuple is nonzero at some freezing and the frozen test forbids overlap there. Indeed, that coefficient as a function of the missing signs has a nonzero full extension by \eqref{commid}, so it cannot vanish identically. This proves the induction. Flipping a sign that changes $W$ now gives $2/\lambda\in 2^k\Z$. A full mixed difference of $T$ is $\pm 2^k\lambda$ and is a nonzero even integer. Thus $2/\lambda=2^k a$ and $2^k\lambda=2b$ for positive integers $a,b$. Their product forces $ab=1$, giving
\[
 \lambda=2^{1-k}.
\]
The stronger restriction on $k$ is proved in \app{parity}.

\subsection{Endpoints and both tight faces}
For arbitrary reflections the commutator norm is at most two, giving $T^2\preceq(1+2^{2-k})I$. Take $X_i=\sigma_x$ and $Y_i=\cos\theta_i\,\sigma_x+\sin\theta_i\,\sigma_y$. On the two parity spaces of $\bigotimes_i\sigma_z$, $T^2$ is scalar with values $1\pm(-1)^{k/2}2^kc\prod_i\sin\theta_i$. The even-order property preserves each space, and the mean eigenvalue of $T$ on each is its constant coefficient, since nonempty strings have zero diagonal. If this coefficient were nonzero, a continuously varying positive square root would have to equal one of finitely many constants obtained by dividing that coefficient by a nonzero normalized multiplicity difference. Thus the coefficient is zero. Both signs occur for a positive square, giving \eqref{endpoints} at right angles.

Let $J$ be a Bell functional vanishing where $F=0$. Freeze any party and denote the resulting pair by $P,J_0$. For every combination of the two Pauli substitutions in \Th{test}, $P$ is a projection and
\[
 \operatorname{tr}J_0(I-P)J_0=\E_{\rm cl}[J_0^2(1-P)]=0
\]
by the same length-three moment identity. Hence $(P-I)J_0=0$ formally by joint injectivity. Consequently $(F-I)J$ is a multiple of the commutator product, hence of $(F-I)F$. With orthogonal Pauli axes the product is invertible. Hence both factors of $(F-I)F$ are invertible in this finite matrix representation. Also the single orthogonal substitution is injective on the space of Bell functionals. Thus $J$ is proportional to $F$. The argument for $1-F$ is identical. Restoring duplicated answers and unused settings preserves facets by lifting \cite{lift}. The measurements can be coarse-grained or extended with zero effects, so the quantum range is unchanged. This finishes \Th{minimal} subject to \app{parity}.

\begin{ex}\label{fourparty}
The following facet is entry~10 in the list of generalizations of the Guess Your Neighbor's Input (GYNI) inequality \cite{gyni} accompanying Bernards and G\"uhne \cite{cone}. For three parties write $A_i=(X_i+Y_i)/2$, $B_i=(X_i-Y_i)/2$. Give a fourth party reflections $U,V$. Set
\[
 T=U A_1A_2A_3+V B_1B_2B_3+A_1B_2+A_2B_3+A_3B_1 .
\]
Exactly one term is active on each deterministic word. The three shorter terms anticommute in pairs and with the two longer terms. The squares of all five terms sum to the identity by $A_i^2+B_i^2=I$. Thus $T^2-I=-4^{-3}[U,V]\prod_{i=1}^3[X_i,Y_i]$. Set $F=(I-T)/2$. After freezing at least one party the commutator product vanishes, so $F$ is a projection for projective measurements at the remaining sites. For general POVMs the score still lies in $[0,1]$ by dilation. The compressed operator need not be a projection. For example, freezing $X_i=Y_i=I$ for $i=1,2,3$ leaves $T=U$, and choosing the two effects $I/2,I/2$ gives $U=0$ and $F=I/2$. With no freezing, orthogonal Pauli axes at all four sites give $T^2-I$ eigenvalues $\pm 1/4$. Thus $F$ is minimal and \Th{minimal} gives $\max\av T=\sqrt5/2$. Testing only two-party sections would miss this violation.

For clarity, in entry~10 of \texttt{gynigensquant.txt} accompanying \cite{cone}, substitute
\[
 (A_1,A_2)=(X_1,Y_1),\quad (B_1,B_2)=(X_2,-Y_2),\quad
 (C_1,C_2)=(X_3,Y_3),\quad (D_1,D_2)=(U,V).
\]
Here the letters on the left denote the observables of that file. Expanding the products above gives their expression $8(1-T)=16F$. Its quantum minimum in that normalization is $8-4\sqrt5$. The calculation gives an operator proof for the published coefficients.
\end{ex}

\subsection{Classification for four parties}\label{fourclass}

For four parties, \Th{minimal} fixes both quantum endpoints and leaves two binary settings per site. The four-site coefficients constrain the lower-order terms. Imposing the two deterministic values on the remaining coefficients yields the following classification.

\begin{thm}\label{orbitsfour}
Up to deletion of unused settings, merging of identical answers and physical relabelling, there are precisely two four-party two-valued scores minimal under freezing. Write $F=(1-T)/2$. The first representative $T_{\rm I}$ is the facet of Bernards and G\"uhne \cite{cone} in Example~\ref{fourparty}, with $(U,V)=(X_4,Y_4)$. For the second put
\[
 R=\begin{pmatrix}
  0&1&1&1\\ -1&0&1&-1\\ -1&-1&0&1\\ -1&1&-1&0
 \end{pmatrix}.
\]
With $K=\{1,2,3,4\}$, its coefficients are
\begin{equation}\label{secondfour}
 8T_{\rm II}=\prod_{i\in K}(X_i+Y_i)-2\sum_{i\in K}Y_i\prod_{j\ne i}X_j
       +2\sum_{i<j}r_{ij}(X_iY_j-Y_iX_j).
\end{equation}
In the reduced labelled scenario each orbit has $2048$ elements and contains both signs of its representative $T$. For both representatives $-1\le T\le 1$ gives two facets. The commuting quantum endpoints are $\pm\sqrt5/2$, attained on four qubits.
\end{thm}

\begin{proof}
By \Th{minimal} we can work with two binary settings at each site. Its proof gives a zero constant term, no odd-order terms and full coefficients $t_S$ of modulus $1/8$, indexed by the set $S$ of sites using $Y$. Put $X_i=x_i$ and $Y_i=u_ix_i$ on deterministic words. The signs $u_i,x_i$ are independent. Then
\begin{equation}\label{fourslices}
 T=a(u)\prod_i x_i+\sum_{i<j}d_{ij}(u_i,u_j)x_ix_j,\qquad
 a(u)=\sum_{S\subseteq K}t_S\prod_{i\in S}u_i .
\end{equation}
Read $d_{ji}(v,w)$ as $d_{ij}(w,v)$. At fixed $u$ we may set $x_4=1$ by evenness. The seven characters in \eqref{fourslices} are then all the nonconstant characters of three signs. The table has four entries of each sign. Its Walsh coefficients are multiples of $1/2$, since the sum over the four positive entries of any nonconstant character is even. Parseval leaves one unit coefficient or four coefficients of modulus $1/2$.

In the latter case the product of the four signed characters is constantly $-1$. Indeed, their sum is $\pm2$, and the converse holds as well. If $|a|=1/2$, the other three characters therefore form a star. Each variable must occur an even number of times in the product. The three edges must therefore have odd degrees at all four vertices, necessarily $3,1,1,1$.

\paragraph{Two parity classes.}
Put $\pi(u)=\prod_i u_i$. By \eqref{commid}, $t_{K\setminus S}=\epsilon(-1)^{|S|}t_S$ for a fixed sign $\epsilon$. Consequently
\[
 a(-u)=\epsilon\pi(u)a(u),\qquad
 \sum_u a(u)^2=4,\qquad
 \sum_u\pi(u)a(u)^2=16\sum_S t_S t_{K\setminus S}=0.
\]
Each parity class has squared mass two. It is either concentrated on one antipodal pair with modulus one, or has modulus $1/2$ at all eight words.

If both classes have modulus $1/2$ throughout, every word has a star. Changing $u_i$ preserves all edges avoiding $i$. These edges determine the centre, since they are empty for centre $i$ and otherwise meet at the centre. Thus the centre is fixed, say $i$. The product rule gives
\[
 2a(u)=-\prod_{j\ne i}\big(2d_{ij}(u_i,u_j)\big).
\]
For fixed $u_i$ each factor is a sign depending on one variable. Their product is a signed character of the other three variables. The two choices of $u_i$ allow at most four Walsh coefficients in total, contradicting the sixteen nonzero $t_S$.

\paragraph{Two concentrated classes.}
The two antipodal pairs have representatives at distance one. Permuting sites and reversing some $Y$ signs, we may assume that $|a|=1$ precisely when $u_1=u_2=u_3$. Here every edge vanishes. Each pair involving site 4 sees all four arguments here, so its coefficient vanishes identically. Every other pair vanishes on equal arguments. At every other word only two edges are available, so exactly one has modulus one. Direct $i$ towards $j$ when $d_{ij}(-1,1)\ne0$. Words with a single minus among the first three give outdegree one at each vertex. Those with a single plus give indegree one. This is a directed triangle.

The full part is the sum of $A_1A_2A_3g_+$ and $B_1B_2B_3g_-$, with $A_i,B_i$ as in Example~\ref{fourparty}. Each $g_\pm$ is one signed observable at site 4, since it is $x_4$ times a sign depending only on $u_4$. They must use different settings by full support. Local relabellings allow independent sign flips of $A_i,B_i$ by swapping $X_i,Y_i$ and reversing both outcomes. Each directed edge uses its own $B_i$ and $A_j$, so its sign can be fixed independently. Relabel site 4 last. This gives $T_{\rm I}$, with existence verified in Example~\ref{fourparty}. There are
\[
 4\cdot4\cdot2\cdot 2^3\cdot8=2048
\]
possibilities, from the free site, the antipodal pair on the other three, the orientation, the edge signs and the ordered pair of distinct signed observables. For counting, use one fixed normalization for each choice of the first two data.

\paragraph{One concentrated class.}
Move the two unit values to the all-plus and all-minus words. For equal arguments every edge contribution vanishes. At a word with a single minus at $i$ the star must be centred at $i$. Write $2d_{ij}(-1,1)=r_{ij}\in\{\pm1\}$ for $i\ne j$ and set $r_{ii}=0$. At a single minus or a single plus, $2a$ is minus the product of the corresponding row or column off the diagonal. At two minuses $i,j$, with remaining sites $k,l$, the product rule reads
\[
 r_{ik}r_{il}r_{jk}r_{jl}=-1 .
\]
Equivalently the rows are orthogonal, so $RR^{\mathsf T}=3I$. Here we use $R$ temporarily for any such conference matrix.

Sign changes of $B_i$ and $A_j$ switch rows and columns independently. Set $r_{1j}=1$ and $r_{j1}=-1$ for $j>1$. In the remaining block the two off-diagonal entries of each row are opposite by orthogonality to row 1. The same holds for columns since $R^{\mathsf T}R=3I$. Thus the positive entries form one of the two directed triangles, interchanged by transposing two labels. This gives the displayed $R$. The row products are now positive and the column products negative. In $16t_\varnothing=\sum_u a(u)$ the eight half-values cancel. The two unit signs must therefore agree. Both signs can be reversed while retaining $R$. Exchange $A_i,B_i$ everywhere, which transposes $R$, interchange sites 2 and 3, then reverse both observables at site 1. We may take the two unit values positive.

For this choice, $8a(u)=\prod_i(1+u_i)-2\sum_i u_i$ and $4d_{ij}=r_{ij}(u_j-u_i)$, giving \eqref{secondfour}. There are $8$ antipodal pairs, $2^6$ choices of the first off-diagonal row and column signs, two normalized triangles and two choices of the common sign. Indeed the six entries can be set freely by switching rows and columns $2,3,4$, with a unique such normalization. This gives $8\cdot 2^6\cdot2\cdot2=2048$.

\paragraph{Verification and separation.}
We verify $T_{\rm II}$ by freezing site 1. The permutation $(234)$ preserves the expression, and after $(12)(34)$ reversing both observables at sites 2 and 3 restores it. These permutations act transitively on the sites. Write $H_{xy}$ for the section at $(X_1,Y_1)=(x,y)$. On the directed cycle $(234)$ put
\[
 h(Z,W)=\tfrac14\left(\sum_i Z_i+\prod_i Z_i+
      \sum_i W_i(1-Z_{i+1})(1+Z_{i+2})\right)
\]
with cyclic indices. Expanding \eqref{secondfour} gives
\begin{equation}\label{fourview}
 H_{++}=h(Y,-X),\qquad H_{+-}=h(X,Y),\qquad
 H_{-x,-y}(X,Y)=H_{xy}(-X,-Y).
\end{equation}
Write $P_s(Z)=(1+sZ)/2$ for $s=\pm1$. Direct expansion yields
\begin{equation}\label{eventfour}
 \frac{1+s h(Z,W)}2
 =\prod_i P_s(Z_i)+\sum_i P_s(W_i)P_-(Z_{i+1})P_+(Z_{i+2}).
\end{equation}
On a deterministic word with equal $Z$ signs, $h$ returns that sign. Otherwise exactly one ordered pair of successive signs is $(-,+)$ and $h$ returns the remaining site's $W$ sign. Thus $T_{\rm II}$ is two-valued. Both right sides of \eqref{eventfour} are sums of event probabilities on every no-signalling behaviour, so the frozen score stays in $[-1,1]$. Without freezing, all sixteen full coefficients are nonzero. Hence \Th{test} gives a violation. This proves minimality.

The sorted numbers of nonzero coefficients on the six pairs are $(0,0,0,4,4,4)$ and $(2,2,2,2,2,2)$. They separate the two orbits. Negating a score $T$ preserves minimality and this invariant, so negation stays in the same orbit. The facet and quantum assertions now follow from \Th{minimal}.
\end{proof}

\subsection{Distinguishing the orbits by their restrictions}\label{fourprior}

The deterministic partitions in \eqref{eventfour} have a familiar realization. With $Z,W$ the Pauli $z,x$ observables, the eight events for the two signs together give the SHIFT product basis, up to relabelling \cite{shiftorigin,shift}. The correspondence between complete product bases and classical processes is studied in \cite{paradoxfree} under an unambiguity hypothesis. The partition into the two levels specifies which four events contribute to each outcome. The identity itself holds for arbitrary observables in the Bell expression.

\begin{cor}\label{fourNS}
Among the two orbits of \Th{orbitsfour}, precisely the second retains both classical bounds on all single-party freezings even for no-signalling behaviours of the remaining parties. None of its one-party freezings defines a three-party facet at either bound.
\end{cor}
\begin{proof}
In \eqref{eventfour} the four event functionals for a given sign are linearly independent, since their full terms involve distinct setting triples. At equality in the opposite bound they must all vanish. Thus the corresponding face has codimension at least four.

In Example~\ref{fourparty} set $U=V=1$. For settings $p_i\in\{0,1\}$ selecting $X_i,Y_i$ respectively and outcomes $b_i=\pm1$, put
\[
 24P(b\mid p)=3+\sum_{i=1}^3(-1)^{p_{i+1}}b_i b_{i+1}
     +2\one[\textstyle\sum_i p_i\ \text{even}]\,b_1b_2b_3
\]
with indices modulo three. For even parity the three signed pair products multiply to one, so their sum is at least $-1$. For odd parity the last term vanishes. The probabilities are therefore nonnegative, sum to one, and every marginal depends only on its own settings by summation. Each short term of $T_{\rm I}$ contributes $1/3$ and the full triple terms together contribute $2/3$. The value is $5/3$.
\end{proof}

\paragraph{Comparison with extension formulas.}
Both representatives are covered by the general recursion of Fan et al.\ \cite[Observations~1 and~2]{fan}. In fact the sections of any score affine in the distinguished site's two observables obey $H_{++}+H_{--}=H_{+-}+H_{-+}$ and recover the score as
\[
 \tfrac12\big[(X+Y)H_{++}+(1-Y)H_{+-}+(1-X)H_{-+}\big].
\]
For \eqref{secondfour} the four sections are related by successive applications of $(X_i,Y_i)\mapsto(-Y_i,X_i)$ at the remaining sites, in the order $++,+-,--,-+$. Thus one can use a single three-party seed. By Corollary~\ref{fourNS} that seed cannot be a facet. In particular no relabelling realizes this orbit by the specialization in \cite[Supplemental Material, Sec.~III B]{fan} that starts with a \'{S}liwa facet \cite{sliwa}.

There is a further obstruction to the eigenspace construction described after Corollary~11 of Fritz \cite{dualFritz}. In that construction the two coefficients of the added observables have opposite eigenvalues under a common involution of the cone of Bell inequalities. For \eqref{secondfour} write $T=C+X_1D+Y_1E$. The one-site terms of $D$ use all three $Y$'s and those of $E$ all three $X$'s. A physical relabelling preserving $D$ and $E$ separately up to sign must preserve the two setting types. It therefore acts by a single sign on the all-$X$ triple. This triple has a nonzero coefficient in both $D$ and $E$, precluding opposite eigenvalues. The argument covers linear cone involutions as well. Dually, a cone automorphism permutes the rays of the homogenized local polytope. By \Th{faceiso} this permutation is physical. After undoing it, the positive ray multipliers agree on every square obtained by varying the two answers of one party, by the unique parallelogram relation. These squares connect all vertices. The residual map is scalar since the rays span, and a positive scalar factor in an involution must be one.

Neither orbit has a fully permutation-invariant representative as in \cite{bgpsym}. For the first this follows from the pair counts. For the second let $K_{ij}$ be the matrix of pair coefficients of $4T$, in site order $i,j$. For distinct $i,j,k$, the product $K_{ij}K_{jk}K_{ki}$ is a nonzero skew-symmetric matrix, since each factor in \eqref{secondfour} is a sign times the same skew-symmetric orthogonal matrix. Local signed permutations conjugate this product at the starting site. Full permutation symmetry would give the cube of a symmetric matrix. For comparisons with the actual coefficient lists \cite{cone,fan,bgpsym} see \app{catalogues}.

\clearpage
\section{Conclusions and open problems}\label{discuss}

Fixing all but one party in a Bell experiment singles out a finite configuration of deterministic responses. Two kinds of linear relations on that configuration govern the passage between scenarios. Ties among the minimizing answers determine which changes of a measurement preserve facetness. Contacts with lower supporting planes determine which completed measurements can reproduce a prescribed facet. The first description gives a sequence of facet-preserving substitutions. The second recovers the full set of circuit sources, including sources for which a prescribed substitution need not factor through facets.

The inverse problem is sensitive to the projection of the tight set onto the fixed parties. When this projection is surjective the source face is projectively a product. Every missing word forces positive dimension, and \eqref{missingbound} measures further contributions from pairs of words and individual settings. On the three-cube, the classification of \cite{zip41,rongou} gives $15$ terminal orbits. Only one of the $41$ reduced classes has more than one labelled source. On the five-cube, a single known facet \cite{sampling} admits more than $5\times10^{15}$ inequivalent sources. For this facet the number of identifications under physical relabelling can be computed exactly even though the total number of sources remains open. It would be useful to characterize, from the tight set alone, when intersections with relabelled source faces have bounded dimension.

Two different forms of rigidity emerge when the measurement scenario varies. With the other sites fixed, the sharp bound $N-D+1$ limits the number of active settings at a single site. A finite-dimensional quantum behaviour witnesses the sharpness of this bound even when the fixed parties remain separate. With both sites allowed to vary, saturation under outcome extension instead distinguishes the entire Collins--Gisin sequence among bipartite binary facets. A corresponding classification for larger outcome sets would require control of the lower cells at both sites simultaneously.

For the quantum problem, the restriction to two labels separates the existence of a violation from the dimension needed for optimality. In the family $J_n$ every two-label restriction has value $(\sqrt2-1)/2$ by \eqref{twolabel}. The unrestricted value tends to $1/3$ by \eqref{globalpir}. At every interior marginal the optimum requires Schmidt rank at least $n$ in a pure spatial realization for $n\ge3$. For balanced separating circuits, \eqref{balanced} identifies the role of opposite labels. A quantitative version would bound the deficit in terms of the distance of a label from the complement of another.

The equality relations also constrain measurements shared by several expressions. The graph construction of \sect{cover} converts compatibility of such relations into a quantum colouring problem. Its proof uses a limit of moments for each fixed graph. It gives no uniform estimate relating a deficit in the facet bound to a loss in the colouring game. Establishing such an estimate would clarify the consequences for Bell facets of Harris's constant promise gap for the synchronous game \cite[arXiv v1, Theorem~6.3]{harrisgap}.

For two-valued scores minimal under freezing, the number of parties determines both quantum endpoints. The two four-party orbits have the same endpoints but differ on their three-party restrictions under nonsignalling tests. The next possible number of parties is eight. Proposition~\ref{factor} explains why the incidence equations over $\Ftwo$ alone cannot decide existence. The remaining question is whether their solutions can satisfy the real coefficient identities of \sect{two} together with the two prescribed deterministic values.

\clearpage
\appendix
\section[Proof of the marginal bound]{Operator certificate for the marginal bound}\label{op}
We prove \eqref{row} and the identities used in \Lem{rowequal}, with the constants of \eqref{const}. For $n=2$ the required estimate follows from the tilted CHSH bound. For $n\ge3$ we compress by the projection $L=\sum E_iB_i$ and reduce positivity to two operator estimates. The last step verifies the scalar inequalities uniformly in $n$.

\subsection{Two outcomes}
For $n=2$ let $X=2T-I$, $D_A=2E_1-I$, $Y_i=2B_i-I$, $C_B=(Y_1+Y_2)/2$, $D_B=(Y_1-Y_2)/2$, and $\mu=2(1-\omega)$. This is the tilted CHSH case \cite{bamps}. We give the normalization explicitly. Then $4(S-\omega T)=K-2\omega I$ with $K=\mu X+2XC_B+2D_A D_B$. Write $U=(XD_A+D_AX)/2$, $V=(XD_A-D_AX)/(2\ii)$. They commute and $U^2+V^2=I$, while $C_B,D_B$ anticommute and their squares sum to $I$. Squaring twice gives
\begin{align*}
 K^2-(4+\mu^2)I&=4\mu C_B+4\mu U D_B+8\ii V C_BD_B,\\
 [K^2-(4+\mu^2)I]^2
 &=16[\mu^2 I+(I-U^2)D_B^2(4C_B^2-\mu^2 I)]
 \preceq (4+\mu^2)^2I .
\end{align*}
Indeed $y(1-x)(4x-\mu^2)\le(4-\mu^2)^2/16$ for $x,y\in[0,1]$ and $|\mu|\le2$. Thus $(\sqrt{8+2\mu^2}-2\omega)/4=a$ is an upper bound.

\subsection{Compression for $n\ge3$}
Use $Q=T$, $P=I-Q$, $A=c^{-1}Q+P(aI+\sum B_i)$, $\beta=1+a$, $m=\beta-t$, $z=t/m=s/(s+d(1-s)^2)\in(0,1)$. We have $A-L=aI+\omega T-S$. The summands of $L$ are mutually orthogonal projections, and $A$ is bounded below by a positive scalar. Conjugating by $A^{-1/2}$ shows that $A\succeq L$ is equivalent to $\|A^{-1/2}L\|\le1$, or $\av{\psi,A^{-1}\psi}\le1$ for all unit $\psi\in\ran L$. On the direct sum of $n$ copies of the Hilbert space put
\[
 \xi=(E_i\psi)_i,\qquad V=(B_1,\ldots,B_n),\qquad Z=aI+V^*V,\qquad
 e=\av{\xi,P(Z-tI)^2 Z^{-1}\xi}.
\]
Operators in Alice's algebra act diagonally and commute with $Z$. The test operators $R,J$ in \eqref{weighted} belong to that algebra. Write $\Delta R=\sum_i E_i R E_i$ and
\[
 \Phi(R)=\av{\xi,R\xi},\quad \Psi(R)=\av{\xi,RZ\xi},\quad
 \mathcal D=\Psi-t\Phi .
\]
Since $B_i E_i\psi=E_i\psi$, $V\xi=\psi$. Pinching and Cauchy--Schwarz give
\begin{equation}\label{weighted}
 \Phi(\Delta R)=\Phi(R),\quad \Psi(\Delta R)=\beta\Phi(R),\quad
 |\mathcal D(PJ)|\le\sqrt{e\,\Psi(J^*J)} .
\end{equation}
For the second identity the off-diagonal terms in the direct sum disappear because the factors $E_i$ are orthogonal and commute with every $B_j$. For the last inequality apply Cauchy--Schwarz to $P(Z-tI)Z^{-1/2}\xi$ and $Z^{1/2}J\xi$. The identity $V^*(aI+VV^*)^{-1}V=I-aZ^{-1}$ gives
\[
 \av{\psi,A^{-1}\psi}
 =c\av{\psi,Q\psi}+\Phi(P)-a\av{\xi,PZ^{-1}\xi}.
\]
Moreover $\Psi(P)=a\Phi(P)+\av{\psi,P\psi}$ and
$e=\Psi(P)-2t\Phi(P)+t^2\av{\xi,PZ^{-1}\xi}$.
Eliminating the inverse term with $a=ct^2$ yields
\[
 \av{\psi,A^{-1}\psi}=c+(1-s)^2(1-\Phi(Q))-ce .
\]
As $mc/(1-s)^2=1/[n(1-z)]$, the desired estimate becomes
\begin{equation}\label{compression}
 m(d-\Phi(Q))\le e/[n(1-z)] .
\end{equation}

Write $x=\Delta Q$, $\delta=x-dI$, $u=n/2$, $g=(I+u\delta)^{-1}$, $f=\delta g$, $D=\delta^2 g$, $B=QfQ$, $A_0=\Delta B$. Here $B$ is an auxiliary operator on Alice's side. On the range of $Q$ put $M_i=QE_iQ$, $\delta_i=M_i-dI_Q$. For a continuous function $h$, $Qh(x)Q=\sum_i M_i h(M_i)$, first for polynomials and then by approximation. Since $vf(v)=d(v-d)+D(v)/2$ and $f$ increases, we have on this range
\begin{equation}\label{ab}
 0\preceq B=\tfrac12\sum_i D(M_i)\preceq k I_Q,\qquad
 k=\frac{2(1-d)}{n+1},\qquad A_0\preceq k x,\qquad \sum_i\delta_i^2\preceq(n+1)B.
\end{equation}
The last inequality follows from $\delta_i^2=(I_Q+n M_i)D(M_i)/2$. Also $F_i^0=\delta_i(I_Q+nM_i)^{-1}$ satisfies
\begin{equation}\label{fi}
 \sum_i F_i^0\delta_i=B,\qquad \sum_i F_i^0=-nB/2,
\end{equation}
by summing $2F_i^0+nF_i^0\delta_i=\delta_i$.

\subsection{Two sufficient estimates}

We factor the cross term in the compression directly on the original Hilbert space. In particular none of the compressions $M_i$ need be invertible. Write $\RR R=(R+R^*)/2$. For $0<w\le1/2$ and $y>0$ put
\[
 Y=y[(1-w)nx+wI]^{-1}A_0,\quad R=f-Y,\quad H=Q(\RR R)Q,
 \qquad R_1=\tfrac n4 R^*(I+nx)R .
\]
On $\mathcal K=\ran Q$ set
\[
 S_i=E_i|_{\mathcal K},\quad
 L_i=M_i[(1-w)nM_i+wI_Q]^{-1},\quad
 K_i=f(M_i)-yB L_i .
\]
Here $S_i$ maps $\mathcal K$ into $\ran E_i$, $M_i=S_i^*S_i$, and $B$ in $K_i$ is restricted to $\mathcal K$. Write $R_2$ for the operator supported on $\mathcal K$ given there by
\[
 R_2=\tfrac n4\sum_i K_i^*(M_i+dI_Q)K_i .
\]
We shall prove the two inequalities
\begin{align}
 uD+\RR Y-z\Delta H&\succeq(1-z^2)R_1,\label{firstest}\\
 H&\succeq(1-z)R_2.\label{secondest}
\end{align}
Denote their left sides minus their right sides by $G_1,G_2$, respectively.

\paragraph{A factorization at singular compressions.}
On $\ran E_i$ we have $x=S_iS_i^*$ and $A_0=S_i B S_i^*$. By polynomial approximation,
$h(S_iS_i^*)S_i=S_i h(M_i)$ for every continuous $h$ on $[0,1]$. Thus
$E_iR^*Q=S_iK_i Q$, where the order of $B$ and $L_i$ is essential. Put
\[
 J=R+R^*Q,\qquad
 C_i=\sqrt n\,S_i^* E_iR-\sqrt d\,K_i Q.
\]
Expanding both squares gives
\begin{equation}\label{crossfactor}
 \frac4n(R_1+R_2)-J^*J=\sum_i C_i^*C_i .
\end{equation}
Indeed the two cross terms on the right sum to $-R^*R^*Q-QRR$. The remaining terms are $nR^*xR+d\sum_i QK_i^*K_iQ$, with the natural inclusion of $\mathcal K$ understood. In particular the term with $dI_Q$ in $R_2$ must be retained even on $\ker M_i$. For instance, let $n=3$ and $Q=E_1\ne0$. Then $M_2=M_3=0$ and $f(0)=-2/3$. These two blocks contribute $2Q/9$ to $R_2$. Replacing $R_2$ by $\tfrac n4 QR(I+d x^+)R^*Q$, with $x^+$ the Moore--Penrose inverse, would lose exactly this contribution.

\paragraph{The compression deficit.}
Since $R=\delta-uD-Y$ is block diagonal, $\Psi(R)=\beta\Phi(R)$. Split $R$ into its four corners with respect to $P,Q$. Since $\mathcal D$ respects adjoints on Alice's algebra,
\[
 m\Phi(\RR R)=\RR\mathcal D(R)
 =\Psi(H)-t\Phi(H)+\RR\mathcal D(PJ).
\]
Substitute $\Phi(H)=\Phi(\Delta H)$, $\Phi(x)=\Phi(Q)$ and $t=mz$ to get
\begin{equation}\label{keyrow}
 m(\Phi(Q)-d)=m\Phi(uD+\RR Y-z\Delta H)+\Psi(H)
                 +\RR\mathcal D(PJ).
\end{equation}
Set $b=n(1-z)>0$ and $\zeta=P(Z-tI)Z^{-1/2}\xi$, so $\|\zeta\|^2=e$ and $\av{\zeta,Z^{1/2}J\xi}=\mathcal D(PJ)$. As $R_1$ is block diagonal and $\beta=m(1+z)$, we obtain the identity
\begin{equation}\label{deficit}
\begin{aligned}
 m(\Phi(Q)-d)+e/b
 &=m\Phi(G_1)+\Psi(G_2)+\tfrac b4\sum_i\Psi(C_i^*C_i)\\
 &\quad+\big\|b^{-1/2}\zeta+\tfrac12 b^{1/2} Z^{1/2}J\xi\big\|^2 .
\end{aligned}
\end{equation}
Here $C_i^*C_i$ acts on the original space and commutes with Bob's operators. All terms on the right are nonnegative once \eqref{firstest} and \eqref{secondest} hold, proving \eqref{compression}.

For use below, expand $R_2$ on $\mathcal K$. The identities
$(M_i+dI_Q) f(M_i)=2d\delta_i$ and
$\sum_i f(M_i)\delta_i=2B$ give
\begin{equation}\label{r2continuous}
 R_2=B-y\RR\sum_i L_iB\delta_i
 +\frac{ny^2}{4}\sum_i L_iB(M_i+dI_Q)B L_i .
\end{equation}
This polynomial and rational functional calculus involves only denominators bounded away from zero for each fixed $n,w$.

\subsection{The compressed estimate}
For $N=n+1$ use the preceding $L_i$ and put
\[
 F_i=L_i-dI_Q=w\delta_i[(1-w)nM_i+wI_Q]^{-1}.
\]
Since $w\le1/2$, functional calculus gives $F_i^2\preceq\delta_i^2(I_Q+nM_i)^{-2}\preceq F_i^0\delta_i$. Hence $\sum_i F_i^2\preceq B$ by \eqref{fi}. Also $QYQ=y\sum_i L_i B M_i$ on $\mathcal K$, by the same intertwining identity. Subtracting $(1-z)R_2$ in \eqref{r2continuous} from $H=B-y\RR\sum_iL_iBM_i$ yields
\begin{align}
 H-(1-z)R_2
 &=zB-y\RR\sum_i L_iB(dI_Q+z\delta_i)\nonumber\\
 &\hspace{8mm}-(1-z)y^2\tfrac n4\sum_i L_iB(M_i+dI_Q)B L_i .\label{r2expand}
\end{align}
Use constants $e_0,j,l$ with
\begin{align*}
 \RR\sum_i L_i B M_i&\succeq-e_0 B,&
 \RR\sum_i L_i B(dI_Q+z\delta_i)&\preceq j B,&
 \tfrac n4\sum_i L_iB(M_i+dI_Q)B L_i&\preceq l B .
\end{align*}
General choices are
\begin{equation}\label{general}
 e_0=\sqrt{dk}-d+k\sqrt N/2,\quad
 j=d+\sqrt{k(d+z^2 kN)},\quad
 l=\tfrac n4(1+d)k(\sqrt d+\sqrt k)^2 .
\end{equation}
For the first bound expand $L_i=dI_Q+F_i$. The term $d\RR\sum F_iB$ is bounded below by $-\sqrt{dk}\,B$ by Cauchy--Schwarz and $B^2\preceq kB$. In $\sum F_iB\delta_i$ subtract $kI_Q/2$ from $B$. The removed term is positive since $F_i\delta_i\succeq0$. For a test vector $\chi$, apply Cauchy--Schwarz to the lists $F_i\chi$ and $(B-kI_Q/2)\delta_i\chi$. Their squared norms are bounded respectively by $\av{\chi,B\chi}$ and $Nk^2\av{\chi,B\chi}/4$ by \eqref{ab}. For the second bound use Cauchy--Schwarz with $\sum F_i B F_i\preceq kB$ and
$\sum(dI_Q+z\delta_i)B(dI_Q+z\delta_i)\preceq(d+z^2 kN)B$.
For the third use $\sum L_i B L_i\preceq(\sqrt d+\sqrt k)^2B$, by the triangle inequality on the direct sum.

For $w=1/2$ we have $F_i=F_i^0$. Then \eqref{fi} gives the improved choices
\begin{equation}\label{improved}
 e_0=\max(0,k\sqrt N/2-d),\qquad
 j=d+zk(1+\sqrt N)/2,\qquad
 l=\tfrac n4(1+d)k(d+k).
\end{equation}
Indeed $d\sum F_iB=-B^2/2$, the centered estimate gives
$\frac k2(1-\sqrt N)B\preceq\RR\sum F_i B\delta_i\preceq\frac k2(1+\sqrt N)B$,
and $\sum L_i B L_i=dB-B^2+\sum F_i B F_i\preceq(d+k)B$. In the first estimate the contribution $-B^2/2$ is bounded below by $-kB/2$, which cancels the $kB/2$ in the centered lower bound.

\subsection{The block diagonal estimate and exact scalar checks}
Using $R_1=uR^*g^{-1}R$ and $Y+2u(1-w)\delta Y=y A_0$, the difference of the two sides of \eqref{firstest} is
\[
 z^2 uD+(y-z)A_0+z\Delta(Q(\RR Y)Q)
 +2u(w-z^2)\RR(\delta Y)-(1-z^2)u Y^*g^{-1}Y .
\]
Discard the positive square $uW^*W$ with
$W=z g^{1/2}\delta+(w-z^2)g^{-1/2}Y/z$.
Here $g$ commutes with $\delta$ and no commutation with $Y$ is needed. Using the first compressed estimate gives the lower bound
\[
 (y-z-zye_0)A_0-u(1-2w+w^2/z^2)Y^*g^{-1}Y .
\]
By $A_0\preceq kx$,
\[
 uY^*g^{-1}Y\preceq
 \frac{y^2 k}{4}\max_{0\le v\le n}
 \frac{v(1+v)}{((1-w)v+w)^2}A_0 .
\]
For instance, bound $A_0 M A_0$ by $\|M^{1/2}A_0M^{1/2}\|A_0$ for the positive middle factor $M$. With $y=hz$, both estimates follow if
\begin{equation}\label{margins}
 h-1-hze_0-\tfrac14 h^2 k V_*>0,\qquad
 1-hj-h^2z(1-z)l>0 ,
\end{equation}
where $V_*=z(1-2w+w^2/z^2)\max_{0\le v\le n}v(1+v)/((1-w)v+w)^2$.

\begin{table}[ht]
\centering
\caption{Rational certificate for \eqref{margins}. All displayed decimals are exact rational choices. The last columns are strict lower bounds in thousandths. Exclude $z=0,1$.}\label{rat}
\begin{tabular}{ccccrr}\toprule
$n$& $z$ interval &$w$&$h$&First&Second\\\midrule
$\ge3$&$[0,.28]$&$2z/3$&1.20&10&12\\
$\ge3$&$[.28,.36]$&$.5$&1.62&7&34\\
$\ge3$&$[.36,.50]$&$.5$&1.42&18&59\\
3&$[.50,.73]$&$.5$&1.21&26&73\\
$\ge4$&$[.50,.73]$&$.5$&1.35&17&90\\
3&$[.73,.85]$&$.5$&1.13&20&87\\
3&$[.85,1]$&$.5$&1.12&27&31\\
4&$[.73,1]$&$.5$&1.24&7&25\\
$\ge5$&$[.73,1]$&$.5$&1.34&10&49\\\bottomrule
\end{tabular}
\end{table}

Use \eqref{general} on the first interval and \eqref{improved} elsewhere. In the first case the maximizing $v$ is $w/(1-3w)$ by differentiation, so $V_*=\frac38(13/9-4z/3)/(1-4z/3)$ is increasing. Elsewhere $V_*=n/((n+1)z)$ is decreasing. For each row of Table~\ref{rat}, bound $ze_0,j,l$ using the upper endpoint, $V_*$ using its maximum, and $z(1-z)$ at the point nearest $1/2$. Substitute each included integer $3\le n\le63$. For the whole tail $n\ge64$ use
\[
 d\le1/64,\quad k\le2/64,\quad nk\le2,\quad
 kN\le130/64,\quad k\sqrt N\le 2\sqrt{65}/64 .
\]
Drop $-d$ from the upper estimate of $e_0$ there and replace $n/(n+1)$ by $1$. For a radical $\sqrt x$ use $(1+\lfloor\sqrt{\lfloor10^{24}x\rfloor}\rfloor)/10^{12}$ as a rational upper bound. These substitutions give the two columns by $306$ finite and five uniform tail comparisons. In particular no sampling of $s$ is involved.

\paragraph{A shorter check of the numerical margins.}
One can also check Table~\ref{rat} with $42$ rational intervals, without reading the numerical certificate. For the five rows with unbounded $n$ (rows $1,2,3,5,9$), start consecutive integer intervals at the following values, extending the last interval to infinity:
\[
\begin{array}{rl@{\qquad}rl}
 1 & 3,4,5,6,8,24 & 2 & 3,4,5,6,8,33 \\
 3 & 3,4,5,6,7,9,17 & 5 & 4,5,6,7,8,9,11,16,74\\
 9 & \multicolumn{3}{l}{5,6,7,8,9,10,11,13,17,35.}
\end{array}
\]
The four fixed-$n$ rows each require one interval. On an interval $A\le n\le B'$ put $p=1/A$, $q=1/B'$ with $1/\infty=0$. Use $q\le d\le p$ and
\[
 k\le\frac{2p(1-p)}{1+p},\qquad
 k\sqrt N\le2(1-q)\sqrt{\frac p{1+p}},\qquad
 kN\le2(1-q),\qquad nk(1+d)\le2(1-q).
\]
The first bound follows by differentiation for $0\le p\le1/3$. In the other three, substitute $k=2d(1-d)/(1+d)$. Bound $-d$ by $-q$ and $n/(n+1)$ by $1/(1+q)$. With the same endpoint choices in $z$ and the preceding upward rounding rule at six decimal places, the floors of the row minima in millionths, in table order, are
\[
\begin{aligned}
 &(10061,7817,18941,26986,17876,20675,27763,7712,10046),\\
 &(12525,34030,59643,73677,90155,87154,31124,25584,49626).
\end{aligned}
\]
These are minima of the lower estimates. Each entry strictly exceeds the corresponding threshold in Table~\ref{rat} after conversion to the same units.

\paragraph{Equality conditions.}
At equality in \eqref{compression}, identity \eqref{deficit} gives $\Phi(G_1)=\Psi(G_2)=0$. If $\mu_1,\mu_2$ denote the positive left sides in \eqref{margins}, the estimates above give $G_1\succeq z\mu_1 A_0$ and $G_2\succeq z\mu_2 B$. Thus $\Phi(A_0)=\Psi(B)=0$, and $\Phi(B)=\Phi(A_0)=0$. Positivity gives $B^{1/2}\xi=0$ and $A_0\xi=0$. In particular $Y\xi=0$.

It remains to control the compression of $Y$, since $Q$ need not commute with $Y$. By $QYQ=y\sum_i L_i B M_i$ and Cauchy--Schwarz,
\[
 |\Phi(QYQ)|^2\le y^2\,\Phi\Big(\sum_i L_i B L_i\Big)
                         \Phi\Big(\sum_i M_i B M_i\Big)=0 .
\]
Indeed the first factor after $y^2$ is bounded by $(\sqrt d+\sqrt k)^2\Phi(B)$. The expansion of $G_1$ at the start of this subsection now gives $0=\Phi(G_1)=z^2u\Phi(D)$. Since $z>0$ and the scalar function defining $D$ vanishes only at $d$, $(x-dI)\xi=0$. Thus $\Phi(Q)=\Phi(x)=d$ and equality in \eqref{compression} forces $e=0$. We have shown
\begin{equation}\label{eqconditions}
 (x-dI)\xi=0,\qquad B^{1/2}\xi=0,\qquad P(Z-tI)\xi=0 .
\end{equation}
The second identity with \eqref{ab} gives $(M_j-dI_Q)Q E_i\psi=0$ for every $i,j$. The third reads $B_iP\psi=(t-a)PE_i\psi$. These are exactly the asserted inputs of \Lem{rowequal}.

\clearpage
\section[The extra outcome]{A row estimate with an extra outcome}\label{vacant}
The facet construction in \sect{cover} requires the extra outcome in \eqref{vacrow}. We prove the estimate for $v=\sqrt n\ge32$. Some restriction on $v$ is necessary for this choice of penalty. Taking $D=I$ and $T=B_i=0$ gives zero on the left, whereas $a-\kappa$ is $-5/24$ at $n=4$ and $-1/24$ at $n=9$. Write $E_0=D$ for the extra answer and suppress the row index. Use the notation of \app{op} with $s=1/(v+1)$, $c=2s$, $t=1/2$, $m=1+a-t$, $z=t/m$, $h=(1-s)^2$. The sums in $V,L,\xi$ still run over $1,\ldots,n$, while $\Delta$ now includes $E_0$.

\paragraph{Compression.}
We need $A\succeq L+\kappa E_0$. Equivalently for $\psi\in\ran L$ and $\epsilon\in\ran E_0$,
\[
 \|\psi\|^2+(a/\kappa)\|\epsilon\|^2-
 \av{\psi+\sqrt a\,\epsilon,A^{-1}(\psi+\sqrt a\,\epsilon)}\ge0 .
\]
Indeed the map $(\psi,\epsilon')\mapsto A^{-1/2}(\psi+\sqrt\kappa\,\epsilon')$ must be a contraction on the external direct sum. For $\psi=0$ use $A\succeq aI$ and $a>\kappa$. Otherwise scale to $\|\psi\|=1$. Put
\[
 w=V^*\epsilon,\quad U=\sqrt c\,P Z^{-1/2}(Z-tI)\xi+P Z^{-1/2}w,\qquad
 \rho=a/\kappa-1 .
\]
The left side becomes
\begin{equation}\label{varexp}
 h(\Phi(Q)-d)+\|U\|^2+(1-s^2)\|Q\epsilon\|^2+\rho\|\epsilon\|^2+
 2\sqrt c(1-s)\RR\av{\epsilon,Q\psi}.
\end{equation}
For the pure $\psi$ term use the compression in \app{op}. For the $\epsilon$ term use $a(aI+VV^*)^{-1}=I-VZ^{-1}V^*$. For the cross term use $\epsilon\perp\psi$, $V\xi=\psi$, $Z^{-1}-cI=(1-s)I/t-(Z-tI)Z^{-1}/t$ and $\sqrt a/t=\sqrt c$. The identities in \eqref{weighted} persist for the pinching, and $\Phi(E_0)=\Psi(E_0)=0$.

\paragraph{Two estimates.}
Use new constants and operators
\[
 u=n/5,\quad b=1-ud=4/5,\quad K=1/u,\quad \theta=b/u,\quad
 \alpha=5/4,\qquad \lambda_0=ub .
\]
On $E_i$ for $i\ge1$ put $x=\Delta Q$, $g=(bI+ux)^{-1}$, $f=(x-dI)g$, $D_*=(x-dI)^2g$. On $E_0$ use $g=D_*=0$, $f=KI$. Put
\[
 B=QfQ,\quad F_0=g(\Delta B)g,\quad R=f-\alpha F_0,\quad
 H=QRQ,\quad U_0=uD_*+\alpha F_0-z\Delta B .
\]
For $M_i=QE_iQ$ on $\ran Q$ let $f_i,D_i$ be the active scalar functions above evaluated at $M_i$, $i\ge1$. The identity $\sum_{i\ge1}(M_i-dI_Q)=-M_0$ implies
\[
 0\preceq B=b\sum_{i\ge1}D_i+\theta M_0\preceq K I_Q,\qquad
 0\preceq F_0\preceq K I/(4ub),
\]
by $f\le K$ and $F_0\preceq Kxg^2$ on active blocks.

On those blocks $U_0\succeq\lambda_0 R^2$. To verify this, set $r=x-dI$ and $A_*=\alpha-z-\alpha^2K/4>1/5$. Expand $\Delta B=(I+ur)F_0(I+ur)$ there. Using $\lambda_0 F_0^2\preceq KF_0/4$ gives
\begin{align*}
 U_0-\lambda_0 R^2
 &\succeq u D_*(I-bg)+A_* F_0+2u\RR[r(\alpha b g-zI) F_0]-zu^2 r F_0 r\\
 &\succeq u D_*(I-bg)\big[I-K\{zI+(\alpha b g-zI)^2/A_*\}\big]\succeq0 .
\end{align*}
For the second step put $J=r(\alpha b g-zI)$. Positivity of $(A_*I+uJ)F_0(A_*I+uJ)$ bounds the middle two terms below by $-u^2 JF_0J/A_*$. Apply $F_0\preceq Kxg^2$ to both negative sandwiches and use $I-bg=uxg$. In fact $A_*\ge1/4-25K/64>1/5$ and $\alpha b=1$. Since $0\preceq g\preceq(5/4)I$ and $z=(v+1)/(v+2)$, we have $|\alpha b g-zI|\preceq I$. The bracket is bounded below by $(1-6K)I\succ0$. Since $\xi$ has no $E_0$ component, $\Psi(R^2)\le\beta\Phi(U_0)/\lambda_0$.

For $X=Qf^2Q$, $Z_0=QF_0Q$ one has
\[
 \sum_{i\ge1}f_i=-uB/b,\qquad b^2\sum_{i\ge1} f_i^2=B-buX,\qquad
 Z_0=\sum_{i\ge1}(dI_Q+b f_i)B(dI_Q+b f_i)\preceq(d+K)B .
\]
For the first identity sum $(bI_Q+uM_i)f_i=M_i-dI_Q$ and use $uK=1$. For the second, sum $b^2 f_i^2+buM_i f_i^2=bD_i$ and use $buK^2=\theta$. The last sum expands to $dB-2duB^2+b^2\sum_{i\ge1} f_i B f_i$. Its upper bound follows from $B\preceq K I_Q$ and the second identity. Define
\[
 \delta=\frac{cm}{\rho\theta}\left(1-\frac{K(1-s)}{2cm}\right)^2
 =\frac{3(2v^2-v-5)^2}{16(v+1)(v+2)(v^2-3v-3)}<\tfrac34 .
\]
The strict inequality reduces to $4v^3-21v^2-70v-49>0$. Thus $\Gamma=H-\delta\theta M_0\succeq(1-\alpha(d+K)-\delta)B\succeq B/5$. In particular
\[
 QR^2Q\preceq 2X+\frac{2\alpha^2K}{4\lambda_0} Z_0
 \preceq 3B/\lambda_0\preceq 15\Gamma/\lambda_0 .
\]

\paragraph{Controlling the cross terms.}
Put $Y=(R+RQ)\xi$, $y=h/(m\sqrt c)$. As in \eqref{keyrow},
$m[\Phi(Q)-d-\Phi(U_0)]=\mathcal D(R)+t\Phi(B)$.
The $Q,Q$ corner satisfies $\mathcal D(H)+t\Phi(B)\ge\Psi(H)$ because $H\preceq B$. The remaining corners give
\begin{align*}
 \frac hm\RR\mathcal D(PR+PRQ)
 &=y\RR\av{U,Z^{1/2}Y}-yK\RR\av{\epsilon,Q\psi}
    +y\RR\av{Q\epsilon,VY}.
\end{align*}
Indeed all components of $w$ lie in $\ran E_0$, where $R=KI$. Thus $\av{w,Y}=K\av{\epsilon,V(I+Q)\xi}=K\av{\epsilon,Q\psi}$, using $\epsilon\perp\psi$. Complete the square in $\epsilon$ against $\rho\|\epsilon\|^2$. The loss is bounded by
\[
 \frac{[2\sqrt c(1-s)-yK]^2}{4\rho}\|E_0Q\psi\|^2
 \le (h/m)\delta\theta\,\Psi(M_0),
\]
since $\Psi(M_0)=\|E_0Q\psi\|^2+a\Phi(M_0)$. This leaves $(h/m)\Psi(\Gamma)$. Complete the other two squares against $\|U\|^2$ and $(1-s^2)\|Q\epsilon\|^2$. Since $PU=U$, $QV=VQ$ and $V^*V\preceq Z$, the combined loss is at most
\[
 \tfrac{y^2}{4}\left(\|Z^{1/2}PY\|^2+
          \frac{\|Z^{1/2}QY\|^2}{1-s^2}\right)
 \le \frac{y^2\|Z^{1/2}Y\|^2}{4(1-s^2)} .
\] Thus \eqref{varexp} is bounded below by
\[
 h\Phi(U_0)+\frac hm\Psi(\Gamma)-
 \frac{y^2}{4(1-s^2)}
 \left(\sqrt{\beta\Phi(U_0)/\lambda_0}+\sqrt{15\Psi(\Gamma)/\lambda_0}\right)^2 .
\]
Weighted Cauchy--Schwarz makes this nonnegative provided
\[
 1+z+15\le 4(1-s^2)\lambda_0 mc/h
 =\tfrac{16}{25}(v+2)(1-1/(v+1)^2) .
\]
The left side is at most $17$ and the right side exceeds $21$ for $v\ge32$. This proves \eqref{vacrow}.

\clearpage
\section[The power-of-two obstruction]{An incidence-algebra obstruction to minimal violations}\label{parity}

To complete the proof of \Th{minimal}, reduce the full coefficients of the binary truth table modulo two. Both signs reduce to one. The resulting incidence equations already impose a restriction on the number of parties.

\subsection{A matrix on the Boolean lattice}
Set $K=[k]$. Work with matrices supported on intervals $A\subseteq B\subseteq K$, with degree $|B\setminus A|$ at that entry. Matrix multiplication adds degrees. Define
\[
 Z_{A,B}=\one[A\subseteq B],\qquad
 (\tau R)_{A,B}=R_{K\setminus B,K\setminus A},\qquad
 (e_S)_{A,B}=\one[A\subseteq B,\ B\setminus A=S].
\]
Unless the integer lift is specified, the arithmetic below is over $\Ftwo$. We have $Z^2=I$, $\tau^2=\Id$, and $\tau(RS)=(\tau S)(\tau R)$ because complementation reverses the intermediate interval in a matrix product. Also $e_Se_T=e_{S\cup T}$ for disjoint sets and is zero otherwise. Call a linear combination of the $e_S$ constant on parallel faces. These matrices form a commutative subalgebra, and $Z=\sum_S e_S$.

Write the deterministic signs as $1-2y_{i,r}$, $r=0,1$. The multilinear polynomial for $F$ in the bits $y$ has integer coefficients by finite differences. Reduce modulo two and put
\[
 R_{A,B}=\left[\prod_{i\in A}y_{i,1}\prod_{i\notin B}y_{i,0}\right] F ,
\]
for $A\subseteq B$, and zero otherwise. Brackets extract a coefficient. The diagonal entries are one since $2^{k-1}\lambda=1$. We claim that
\begin{equation}\label{modsystem}
 RZ=ZR,\qquad R\,\tau R=Z+e_K .
\end{equation}
Indeed the absence of odd sign orders makes $F$ invariant under simultaneously flipping every sign. On bits this replaces each $y$ by $1+y$. Extracting coefficients sums over subintervals, giving $ZRZ=R$, and hence $RZ=ZR$ because $Z^2=I$.

For the second identity put $D=B\setminus A$ and $C=K\setminus D$. On $C$ choose setting one at $A$ and setting zero on $C\setminus A$. Extract its full coefficient from $F$, leaving a polynomial $g$ on $D$, and let $h$ correspond to the opposite settings on $C$. If both $C$ and $D$ are nonempty, each freezing of $D$ leaves an intersecting support on $C$ by minimality and \Th{test}. The corresponding integer coefficients cannot both be nonzero at that freezing, since these are full mixed differences. After reduction we have $gh=0$ in the Boolean ring with $y^2=y$ for every bit $y$. In the product, to obtain $\prod_{i\in D}y_{i,0}$, neither factor may contribute a setting-one variable on $D$, and their setting-zero variable sets must have union $D$. Equivalently, the sets of missing variables are disjoint. With the interval indices in the definition of $R$, this gives
\[
 \sum_{A\subseteq U\subseteq V\subseteq B}
 R_{A,U} R_{K\setminus B,K\setminus V}=(RZ\,\tau R)_{A,B}.
\]
More explicitly, the first factor indexed by $U$ uses the variables in $B\setminus U$, and the second indexed by $V$ uses those in $V\setminus A$. Their union is $D$ exactly when $U\subseteq V$. For $D=\varnothing$ the expression equals one by the two full coefficients. For $D=K$ we have $g=h=F$, and its value is the all-zero-setting full coefficient of $F^2=F$, again one. Therefore $RZ\,\tau R=I+e_K$. Multiplying by $Z$ and using $RZ=ZR$ and $Ze_K=e_K$ gives the second equation of \eqref{modsystem}.

\subsection{A factorization criterion}
\begin{prop}\label{factor}
For $P=\sum_S p_S e_S$ with $p_\varnothing=1$, there exists a unitriangular interval matrix $R$ commuting with $Z$ and satisfying $R\,\tau R=P$ if and only if
\begin{equation}\label{poly}
 \chi(P)=\sum_S p_S t^{|S|}=1\qquad\text{in }\Ftwo[t].
\end{equation}
\end{prop}
\begin{proof}
We first eliminate pairs in a given degree. Write $Si=S\cup\{i\}$ and similarly for two indices. For distinct $i,j\notin S$ take diagonal matrices $(v_i)_{A,A}=\one[i\in A]$ and put $C=v_j e_{Si}+v_i e_{Sj}$, $U=I+C$. Then $\tau C=C+e_{Si}+e_{Sj}$ and $C\,\tau C=0$. For nonempty $S$ the free coordinates overlap. For $S=\varnothing$ any candidate two-step path starts without either $i$ or $j$, making the first coefficient zero. Write $\partial_iP=\sum_{B\ni i}p_B e_{B\setminus\{i\}}$. Since $[v_i,e_B]=\one[i\in B]e_B$,
\begin{align*}
 [C,P]&=e_{Sij}(\partial_iP+\partial_jP),\\
 UP\,\tau U&=P+P(e_{Si}+e_{Sj})+e_{Sij}(\partial_iP+\partial_jP).
\end{align*}
For the second line, $CP\,\tau C=P C\,\tau C+[C,P]\tau C=0$. Indeed each term of the commutator uses both $i$ and $j$, so multiplication by either term of $\tau C$ would repeat a free coordinate.
The commutator vanishes for $P=Z$ because after multiplication by $e_{Sij}$ the two derivatives of $Z$ agree. Thus $U$ commutes with $Z$. If $R\,\tau R=P$, the transformed solution is $UR$, because
\[
 (UR)\tau(UR)=UR(\tau R)(\tau U)=UP\,\tau U.
\]
The unitriangular $U$ is invertible and $U^{-1}$ also commutes with $Z$, so this preserves solvability in both directions. We check preservation of $\chi$ on individual monomials. For a monomial meeting $S$ the change is zero. For one disjoint from $S$ and containing neither $i$ nor $j$, the change is a pair in the same degree. With exactly one of $i,j$, the two contributions cancel. With both, all added products vanish.

At degree $|S|+1$ only the two chosen coefficients change, with no lower changes. Since equicardinal subsets are connected by single exchanges, any pair can be toggled by following a path. If \eqref{poly} holds, every positive degree has an even number of nonzero coefficients. Cancel them in pairs, in increasing degree. In the highest degree there is only the coefficient of $e_K$, and the parity condition already makes it zero. This reduces $P$ to $I$, for which $R=I$ is a solution. Inverse transformations recover a solution for the original $P$. If \eqref{poly} fails, the same process first removes all lower degrees and reduces the first remaining positive degree $r$ to one $e_S$. We show that this is impossible even if a putative $R$ has terms below degree $r$.

Regard degree-$j$ matrices as cochains on $j$-faces of the cube. Define
\[
 \delta B=[\textstyle\sum_i e_{\{i\}},B],\qquad NB=B+\tau B .
\]
The first is the cubical coboundary in characteristic two. It sums the boundary faces of a face of dimension one higher. We have $\delta^2=N^2=0$ and $N\delta=\delta N$. Closed cochains in positive degree are exact on the cube. For instance, induct along the last coordinate by taking a primitive on the bottom, putting zero on vertical faces and taking the bottom primitive plus the values on joining vertical faces at the top. Closedness gives the top equations.

\smallskip\noindent
\emph{Claim 1.} Invariant closed cochains modulo coboundaries of invariant cochains have dimension one in each degree $0\le j\le k$, generated by any $e_S$ of that degree.

Let $\mathcal H_j$ denote this quotient. In degree zero the only closed cochains are constants. For $1\le j\le k$ define the connecting map
\[
 \mathcal H_{j-1}\longrightarrow\mathcal H_j,\qquad
 [B]\longmapsto[\delta H],\quad NH=B .
\]
In every degree below $k$, antipodal faces form distinct pairs and $N(x,y)=(x+y,x+y)$ on a pair. Thus $\ker N=\operatorname{im}N$ in degree $j-1$, including $j=k$. The image $\delta H$ is closed and invariant since $N\delta H=\delta B=0$. Two lifts differ by an invariant cochain. Changing $B$ by $\delta D$ with $D$ invariant changes a lift by $\delta E$ with $NE=D$, hence leaves its image unchanged. This last check is vacuous at $j=1$.

For surjectivity write an invariant cocycle as $\delta H$ by ordinary exactness. Then $NH$ is an invariant cocycle mapping to it. For injectivity suppose $\delta H=\delta G$ with $NG=0$. In positive degree $H+G=\delta E$, so $NH=\delta(NE)$. In degree zero $H+G$ is constant and $NH=0$. Thus the map is an isomorphism. For $i\notin T$ the lift $H=v_i e_T$ satisfies $NH=e_T$ and $\delta H=e_{Ti}$. Induction from $e_\varnothing=I$ proves Claim~1 in all degrees.

\smallskip\noindent
\emph{Claim 2.} Every invariant closed $B$ of degree $j\ge1$ lifts to
\[
 L=I+B+\text{terms of degree greater than }j,\quad LZ=ZL,\quad L\,\tau L=I .
\]
By Claim~1, $B$ is the sum of a term $\epsilon e_S$, $\epsilon\in\Ftwo$, and invariant boundaries $\delta H$. Decompose each invariant $H$ into antipodal orbit indicators. Products of lifts still satisfy the norm equation, since the anti-automorphism reverses the order and hence
\[
 (L_1L_2)\tau(L_1L_2)=L_1L_2(\tau L_2)(\tau L_1)=I.
\]
If both lifts start in degree $j\ge1$, their degree-$j$ terms add and no lower term is introduced. It therefore suffices to lift the listed generators. For $e_S$ use $I+e_S$, since $S\ne\varnothing$, $e_S^2=0$ and $\tau e_S=e_S$. For a boundary put $D_0=Z+I$ and $Q=D_0H+HD_0$. Then $D_0^2=0$, $\tau Q=Q$, $[Q,Z]=0$, and the degree-$j$ term is $\delta H$. If $j>1$, the two faces of the orbit have the same nonempty set of free coordinates. Every interval contributing to $Q$ still contains that set, and two such intervals cannot be concatenated because a coordinate cannot be added twice. Thus $Q^2=0$ and $I+Q$ is the required lift.

For $j=1$ we may omit the pair $\varnothing,K$. The sum of all vertex-pair indicators is $I$, whose coboundary is zero, so the boundary of this pair is a sum of boundaries of the others. Each remaining pair consists of incomparable vertices. Therefore $HD_0H=0$ and $H^2=H$. Expanding the four products in $(D_0H+HD_0)^2$ gives
\[
 Q^2=D_0HD_0,\qquad Q^4=0.
\]
Let $H_v$ indicate one vertex of the pair and put $B_0=I+D_0H_vD_0$. Since $\tau H_v$ indicates its antipode and $D_0^2=0$,
\[
 B_0\,\tau B_0=I+D_0(H_v+\tau H_v)D_0=I+Q^2.
\]
The correction $B_0$ commutes with $Z$ and has no degree-one term. Set $L=(I+Q)B_0$. Since $\tau$ reverses the order,
\[
 \tau L=(\tau B_0)(I+Q),\qquad
 L\,\tau L=(I+Q)B_0(\tau B_0)(I+Q)
           =(I+Q)(I+Q^2)(I+Q)=I+Q^4=I.
\]
When $k=1$ there are no vertex pairs left after the omitted pair, so this boundary case contributes no generator. Claim~2 follows in all dimensions.

\paragraph{Removal of lower terms without changing the norm.}
Recall that the pair transformations have arranged $P=I+e_S+$ terms of degree greater than $r=|S|$. Suppose a solution $R$ has first positive term $B$ in degree $j<r$. The degree $j+1$ part of $[R,Z]=0$ gives $\delta B=0$, and the degree $j$ part of $R\,\tau R=P$ gives $NB=0$. Choose the lift $L=I+B+$ higher terms from Claim~2 and multiply on the right:
\[
 R'=RL,\qquad
 R'\tau R'=R L(\tau L)(\tau R)=R\,\tau R=P.
\]
Both factors commute with $Z$, so $R'$ does too. The two copies of $B$ cancel in degree $j$, and no lower term appears. The cancellation uses right multiplication, which leaves $P$ fixed.

Repeat until $R$ has no positive terms below degree $r$. Its degree-$r$ part $B$ satisfies $NB=e_S$ and $\delta B=0$. The latter condition is automatic if $r=k$. Ordinary positive-degree cubical exactness gives $B=\delta H$. Hence
\[
 e_S=NB=\delta(NH),
\]
where $NH$ is invariant. This contradicts the nonzero class of $e_S$ in Claim~1. For $r=k$ the contradiction can also be read directly from $N=0$ in top degree. Necessity is proved.
\end{proof}

Applying Proposition~\ref{factor} to \eqref{modsystem} yields $(1+t)^k+t^k=1$ over $\Ftwo$. Each nonzero binary digit of $k$ contributes one factor $1+t^{2^a}$ to $(1+t)^k$. If two or more digits are present, the lowest positive degree is strictly below $k$ and cannot cancel. This proves \Th{minimal}. Conversely the matrix system alone is solvable for every power of two. Its solvability does not supply a real two-valued Bell functional.

\section[Comparison with published lists]{Comparison with published facet catalogues}\label{catalogues}

\subsection{Bipartite coefficients and lifting conventions}
We specify the ordering conventions because a single reduced class can occur in several positions in a list for a larger scenario. In the cyclic construction of \sect{cap} with three binary settings, order the five cells by the free coordinates $1,2,3$, followed by $000,111$. Write $X_i=2x_i-1$, $Y_j=2b_j-1$. In the notation of Quintino, V\'ertesi and Brunner \cite[arXiv v4, Eq.~(A2)]{qvb}, the substitution
\[
 (A_1,A_2,A_3)=(X_1,-X_2,-X_3),\qquad
 (B_1,\ldots,B_5)=(-Y_5,-Y_3,Y_1,-Y_2,-Y_4)
\]
gives $6-I_{3522}=4F$ for the slack in \eqref{part}. Thus the first binary case beyond CHSH in this construction is a known facet. Here the settings are in cell order. The map in \sect{pullback} uses the sorted representative C35 instead.

The three-cube in \sect{cubeinverse} has $167$ labelled minimal positive relations among its fan rays \cite{rongou}. The $25$ with only binary answers give CHSH, $I_{3322}$, $I_{3422}^{\,1}$ and $I_{3522}$ with multiplicities $3,12,6,4$, respectively, after unused settings are deleted and relabellings are allowed \cite{collins,qvb}. The remaining $142$ sources form eleven orbits. For five of them the following table identifies representatives after lifting in the thesis of Jesus \cite{jjthesis}. We list all matches in the indicated table.
\[
\begin{array}{c|r|l}
 \text{answer counts at }B & \text{sources} & \text{table and entries in \cite{jjthesis}}\\ \hline
 (2,3)&8&\mathrm{A.12}:\ 2,3\\
 (2,3,3)&12&\mathrm{A.13}:\ 16,17\\
 (2,2,2,3)&24&\mathrm{A.15}:\ 24\text{--}27,37,38\\
 (2,2,3,3)&12&\mathrm{A.15}:\ 47,48,59\\
 (3,3,3,3)&6&\mathrm{A.15}:\ 79
\end{array}
\]
The first row gives $J_3$ of \cite{pir}. The other six mixed orbits require five active settings, at least one with three answers. They cannot occur by relabelling and lifting in those tables. All six occur in the finite construction of \cite[Theorem~2]{zfinite}. The same holds for C23, C32 and C33, the other three classes absent from the seven tables below. By \Th{order} and Corollary~\ref{alphabet}, only C23 among these nine can be obtained by a single use of binary measurements in the source expression.

Across Tables A.3--A.5 and A.12--A.15 of \cite{jjthesis}, the $282$ entries represent lifts of $32$ of the $41$ classes in \Th{cubeclasses}. In A.14, entry~33, the coefficients have local maximum $1$, although the last component reads $-1$. Direct evaluation gives the scores $-2,-1,0,1$ with multiplicities $60,172,180,100$. We retain the printed vector and use the maximum for comparison. The $156$ representatives in the $(3,3,4,2)$ data file of \cite{sampling} match the $159$ classes after omitting entries $17,23,129$ of A.14 and including positivity. In the opposite ordering, $(3,3,2,3)$, rows $14$ and $19$ of the Cope--Colbeck list \cite{cope} give the two lifts in the second row above. In the $(3,4,3,2)$ catalogue of Ashurst \cite{ash}, the same lifts with one unused binary setting occur at positions $368$ and $594$. The singleton codes in Table~\ref{orbits} give the known family \eqref{pir}. The table counts classes of codes.

For the bipartite four-setting classification \cite{zclist} we use the list distributed with \cite{oudot}. We also compare with the larger binary data of \cite{sampling}. The file checksums are those in \cite{tkmt}. After removing terms fixed by normalization and no-signalling, we compare the integer coefficients of the constant, the single-site expectations and their products. Independent sign changes and permutations at each site, interchange of the sites and positive rescaling are allowed. The file \texttt{anc/CATALOGUES.md} specifies the lists, row numbers and limits of the comparison.

\subsection{Cross-checks against the public cube enumerations}

The two public programs \cite{zip41,rongou} give the same $159$ lists of contact masks, primitive coefficients and tight indices for $(3,3,4,2)$ in their common low-bit-first convention. We also compared their full-cube directions before partitioning. For \cite{zip41} negate the upper heights after setting the basis heights to zero. For \cite{rongou} project any one nonnegative column of each row modulo affine functions. In both cases normalize each ray to a primitive integer vector, transferring its scale to its weight. After a common primitive rescaling of the weights all $167$ weighted supports agree. Taking a circuit orbit as a possible source of a prescribed target requires the additional test of \Th{anc}.

The $41$ primitive representatives from \cite{zip41} agree bijectively with the $41$ keys of \sect{cubecomplete}. We use the affine coefficients to evaluate every joint word, check the reported masks against the zero sets and compute the rank of the tight rows. Exactly one reduced class, C18, has nonzero residual, supported on a single cube vertex. Thus the use of the entire cube in the generation argument does not require the target to be tight above every vertex.

The two tables of Omar \cite{omar23,omar34} give $10$ classes for $(2,3,4,2)$ and $159$ for $(3,3,4,2)$, including positivity. Each representative matches exactly one lifted key, with the same orbit size. Summing the orbit sizes gives $24\,840$ and $23\,973\,264$ facets, respectively. The accompanying two-qubit strategies yield a positive violation for all $9+158$ nontrivial rows. In the primitive normalization of the files, $128$ violations equal $(\sqrt2-1)/2$ and $39$ equal $\sqrt2-1$. These are values of the reported strategies. They need not be optimal.

The rank tests for facetness use reduction modulo $1\,000\,003$. Full rank within the displayed hyperplane gives a lower bound on the rational rank, and the nonzero normal gives the matching upper bound. The strategy check evaluates the probabilities in $\mathbb Q(\sqrt2)$ using the specified projectors and a maximally entangled pair.

\subsection{Four-party comparisons and reproducibility}
For Example~\ref{fourparty} the coefficient match is with entry~10 of the list of Bernards and G\"uhne \cite{cone}. The coefficient tests on the lists specified in \texttt{anc/CATALOGUES.md} include $23$ entries from \cite{cone}, $392$ from \cite{bgpsym} and $8\,678$ four-party expressions from \cite{fan}. We also tested $30\,440$ restrictions of five-party expressions from the last source. Among these inputs the only match with the two orbits is the one just described. This comparison is limited to those data. The arguments in \sect{fourprior} treat the general recursion and the restrictions of particular constructions separately.

The ancillary files contain the data and programs for Tables~\ref{orbits} and~\ref{rat}. Independent enumerations by bipartitions and by cube hyperplanes agree on all $16\,513$ classes for $3\le v\le7$. For three parties with two binary settings each, the mixed-difference test agrees with exact Pauli calculations on all $51\,678$ admissible Boolean tables. Finite numerical tests of the row bounds serve as checks on the formulas. Appendices~\ref{op} and~\ref{vacant} give the operator proofs for arbitrary Hilbert spaces. The four-party check reconstructs all $4096$ labelled completions of the coefficient constraints in \sect{two} and compares them with the two orbits in \Th{orbitsfour}. The ancillary file \texttt{METHODS.txt} gives further details.

\clearpage
\section[Counting sources on the five-cube]{Counting sources on the five-cube}\label{fivecount}

After a separate check of the edge example, we prove \Th{bigsource}. The two parts use different features of the inverse problem. A lower bound can be obtained by prescribing a small number of directions in each setting cone. To count identifications under relabelling, it suffices to determine the intersections of the source face with its translates. In the present example the nontrivial intersections have much smaller dimension than the source face itself.

\subsection{An independent cell count for the three-party example}

First consider the edge height in \sect{cubeinverse}. On fixing $a,b$, a supporting plane restricts to an affine function $p_{ab}$ on the three-cube. The four functions arise from a single admissible plane precisely when
\[
 p_{00}-p_{01}-p_{10}+p_{11}=0
\]
as affine functions. For $b=1$ the contact set is a face of the cube, possibly empty. There are $28$ choices. For $b=0$ put $s=p_{a0}(001)\le1$. If $s\le0$, the function is nonpositive on the cube and the contact set is its zero face with $001$ removed. If $s>0$, all three neighbours of $001$ have value at most zero, so $p_{a0}\le s(1-d)$ by affinity. Contacts are obtained by intersecting the equality face of this last inequality with $d\le1$ when $s=1$, or with $d=1$ when $s<1$. These intersections, together with the first case, give $36$ candidate sets after removing repetitions.

On each contact set solve the affine interpolation equations. The sum of the four nullities cannot exceed four if the compatibility equation is to determine the four functions uniquely. Enumerating the four-tuples of candidate sets leaves $27\,605$ satisfying this necessary condition. Solving for a unique compatible tuple of planes and testing all contact sets for equality gives $32$ solutions. Their coefficients and contacts agree with the homogeneous cone calculation.

\subsection{Four cones and a degree equation}\label{fourcones}

Use the word order in \sect{fivecase} and let $E_U=4\sum_{x\in U}e_x$, writing $E_x$ for a singleton. We omit brackets on heights when working modulo affine functions. The tie rows on $T$ at each setting have rank five. The two interpolants in \eqref{filter} therefore differ by a multiple of $g_j$. The winners on $T$ fix the sign of the multiple. After subtracting their average we obtain
\begin{equation}\label{degreecone}
 K_j=\left\{tH_j+\sum_{x\in M}y_x E_x:t\ge0,\quad y_x\ge0\right\}.
\end{equation}
Indeed, the height agrees with the maximum of the two planes on $T$ and dominates it elsewhere. These conditions also suffice. The eleven generators in each cone are independent by restriction to $T$. We call the part $t>0$ sector $j$. The part $t=0$ is common to the four cones.

In the notation of \sect{fivecase}, write $Q$ for the map from the fourteen coefficient coordinates to height classes. Its kernel is generated by
\[
 b=(1,1,2,2,1,1,1,2,1,1\,;\,1,1,1,1)^{\mathsf T}.
\]
Choose one nonnegative coefficient vector per allowed ray in \eqref{degreecone}, identifying common rays only once. Let $C$ be the matrix of these columns. A nonzero nonnegative dependence has $Cw=c b$ with $c>0$. Setting $c=1$ gives a section of the same cone of dependencies as the source face. In particular, each source uses at least one ray from each sector. A subset $S$ gives a source precisely when $C_S$ has independent columns and $C_S w_S=b$ has a strictly positive solution. This gives an exact counting formula
\begin{equation}\label{degsum}
 L=\sum_{\substack{S\subseteq\operatorname{cols}(C)\\4\le |S|\le14\\
                         \det(C_S^{\mathsf T}C_S)>0}}
 \one\{C_S u_S=b,\ u_S>0\},\qquad
 u_S=(C_S^{\mathsf T}C_S)^{-1}C_S^{\mathsf T}b .
\end{equation}
The comparison $u_S>0$ is entrywise. The formula requires the complete set of rays in the four cones. We do not evaluate this sum. The orbit correction below avoids constructing that full set.

\subsection{A lower bound using triples of directions}\label{triples}

Write $b_M$ for the first ten entries of $b$. For $1\le j\le4$ let $Y_j$ consist of the integer vectors $0\le y\le b_M$ for which $H_j+\sum_x y_x E_x$ is a fan ray. The four cardinalities, in setting order, are
\[
                1657,\qquad 1540,\qquad 467,\qquad 1798.
\]
Here and below the finite tests use the following rank criterion. For each maximal lower cell choose a row basis and equate the height at each further contact to its interpolated value on that basis. A perturbation in the span of the minimal cone satisfies these equations. Conversely, all inequalities away from the contacts are strict, so every such perturbation is possible in both signs for a sufficiently small step. The minimal cone lies in $K_j$, which is a union of cones of the fan. In the section $t=1$ of \eqref{degreecone} only the positive coordinates of $y$ can vary in both signs. Thus the ray test is full column rank of the contact equations on those coordinates. There are $2^7 3^3$ vectors to test per sector.

Choose an unordered triple of distinct members of $Y_j$ in each sector, with sum $s_j$. Restrict to profiles $(s_1,s_2,s_3,s_4)$ satisfying
\[
 \sum_j s_j=3b_M,\qquad
 (s_j)_x\in\{b_x-1,b_x\},\qquad (s_3)_{10}=0 .
\]
The subscript $10$ denotes the word with code $10$. Each of the twelve rays then has weight $1/3$ in the degree equation. The four sector coordinates reduce independence of these columns to independence of eight differences, two within each triple. Independence modulo two suffices. Discard a triple if its two differences span less than a plane over $\mathbb F_2$. For each retained triple $U$, denote this binary plane by $D(U)$. It is independent of the choice of reference member.

For a fixed profile let $a_j(\xi)$ be the number of retained triples in sector $j$ with sum $s_j$ such that $\xi\in\mathbb F_2^{10}$ annihilates $D(U)$. Put
\[
 B=\prod_{j=1}^4 a_j(0),\qquad
 R=\frac14\sum_{\xi\in\mathbb F_2^{10}}\prod_{j=1}^4 a_j(\xi).
\]
A quadruple whose eight differences have rank $r$ has an annihilator of dimension $10-r$ and contributes $2^{10-r}/4=2^{8-r}$ to $R$. It contributes one to $B$. Thus $R-B$ bounds the number of deficient quadruples from above. At least $2B-R$ independent quadruples remain. Each gives a different support, since the sector and the vector $y$ are recovered from each normalized ray. The support also determines the profile.

For clarity, the arithmetic in this bound can be reproduced as follows. In each of the six single-demand coordinates other than word $10$, choose which of the four sums is zero. At word $10$ the zero is prescribed. At each of the three double-demand coordinates choose the two sums equal to two. This gives $4^6 6^3$ profiles. For one sector and one prescribed sum, enumerate the triples by taking two vectors in increasing ternary code and testing whether the difference between the sum and these vectors is a third member of larger code. The test for $a_j(\xi)$ is equality of the three scalar products with $\xi$ modulo two. There are $611\,184$ profiles with $B>0$. The resulting sums are
\[
 \sum B=7\,753\,529\,269\,914\,174,\qquad
 \sum(R-B)=2\,221\,539\,850\,919\,194 .
\]
Their difference gives the claimed lower bound for sources with twelve settings. Only a sufficient independence test was used.

\subsection{Which changes of labels can identify sources?}\label{translates}

Let $G$ consist of the $2^5 5!$ signed coordinate permutations of the fixed cube. It acts on the ambient set of sources. Write $\mathcal A$ for the set of labelled sources of our target, where permutations of settings and outcomes at $B$ have already been factored out. We seek the number of $G$-orbits meeting $\mathcal A$. The set $\mathcal A$ need not be invariant under $G$.

A party exchange could identify two representatives only if the source itself had five binary settings at both sites. A binary sector ray has precisely two maximal lower planes. Both prescribed planes must occur, so its height is their maximum, up to an affine function. Hence its direction is $H_j$. All four are required. The only possible fifth direction is then the residual $r$, which has six maximal lower planes, by \eqref{plane}. This rules out party exchange. All five fixed settings are active since the target uses them.

For $\gamma\in G$ use $(\gamma h)(u)=h(\gamma u)$ and put $T'=\gamma^{-1}T$ and $I=T\cap T'$. For a common source of the two targets, every ray lies in some $K_j\cap\gamma K_k$. Restrict to $I$ and take classes modulo affine functions there. Every nonzero projected direction of an $H_j$ must be a positive multiple of some projected $\gamma H_k$, and conversely, since every sector occurs. Equal directions are counted once in this test.

Here are the details of the small elimination over $G$. Encode $\gamma$ by the image of zero and the five images of the unit words after removing that translation by bitwise exclusive or. On $I$ row-reduce the matrix with columns $(1,u)$, the four $H_j$, and the four $\gamma H_k$, pivoting only on the first six columns. In the rows left below the pivots, compare the two sets of nonzero last-column directions after division by their positive greatest common divisors. The complete list passing this necessary test is
\[
\begin{array}{c|c|rr}
 \gamma(0)&\text{permuted bits}&|I|&\rank\Phi_I\\ \hline
 0 &(1,2,4,8,16)&22&6\\
 15&(1,4,2,8,16)&14&6\\
 31&(1,4,2,8,16)&12&6\\
 0 &(2,1,4,8,16)&15&5\\
 0 &(4,8,1,2,16)&15&6
\end{array}
\]
To exclude the translations $15,31$, take a ray in sector $2$ and normalize its $H_2$ coefficient to one. For some $k$, scalar $\lambda\ge0$ and affine $a$ we must have
\[
 a+\lambda\gamma H_k=H_2\ \text{on }I,\qquad
 a+\lambda\gamma H_k\le H_2\ \text{on }T\setminus T',\qquad
 a+\lambda\gamma H_k\ge H_2\ \text{on }T'\setminus T .
\]
All eight systems are inconsistent. This test uses ordinary elimination of the equalities, followed, if necessary, by pairing each lower bound on a free variable with each upper bound. The case $\lambda=0$ includes a common ray for the second target.

The last two rows are the involutions $\alpha=(1\,2)$ and $\beta=(1\,3)(2\,4)$ on coordinate positions. No member of $\mathcal A$ belongs to both intersections. Otherwise its two images would lie in $\mathcal A$ and would be related by $\beta\alpha$, excluded by the table. The same argument rules out any orbit containing three different members of $\mathcal A$.

\subsection{The two intersection fans}\label{jointfans}

We give coordinates for the common rays. Each row below is an ordered list of eight heights, read modulo affine functions. For a subset of their indices we take the nonnegative span. The notation $E_U$ is that of \eqref{degreecone}.
\[
\begin{aligned}
 A_1,A_2,A_3,A_4
   &= E_3,\ E_9,\ E_{10},\ E_{\{1,5,9,13,17,21,25,29\}},\\
 A_5,A_6,A_7,A_8
   &=H_1,\ H_2,\ H_3+E_{\{5,21\}},\ H_4,\\[2pt]
 B_1,B_2,B_3&=E_5,\ E_{21},\ E_{10},\\
 B_4,B_5&=E_{\{6,7,22,23\}},\ E_{\{9,13,25,29\}},\\
 B_6,B_7,B_8&=H_1+E_{\{1,3,9,17\}},\ H_2,\ H_4 .
\end{aligned}
\]
The allowed directions common to the target and its $\alpha$-translate are the fan rays in the four cones with indices $\{1,2,3,4,i\}$ for $5\le i\le8$ in the $A$ list. For $\beta$ the corresponding cones have indices $\{1,2,3,4,5\}$ and $\{1,2,3,i\}$ for $6\le i\le8$ in the $B$ list.

To verify this description, first take $\alpha$. On $I$ the four directions are nonzero, distinct and fixed. Thus corresponding sector coefficients $t$ must agree, including the case $t=0$. The affine difference of the two representatives vanishes on $I$, so it is $2c(u_1-u_2)$ for some $c$. On $M\setminus\alpha^{-1}M$ the first two signs are $(1,-1)$. In sectors $1,2,4$ the heights $H_j$ are invariant and the excess coefficients there must be $c$. At word $9$ the coefficient is at least $c$, and at $3,10$ it is arbitrary nonnegative. This yields the first four generators. In sector $3$ the difference $H_3-\alpha H_3$ on the same exclusive set is $2$ except at $5,21$, where it is $-2$. At $9$ it is $2$. Consequently $c\ge t/2$, the common amount on the exclusive set is $c-t/2$ with an additional $t$ at $5,21$, and the excess at $9$ is at least $c-t/2$. The remaining freedom is again precisely the first four generators. This calculation also shows sufficiency. The involution exchanges $A_2,A_3$ and fixes the other classes.

For $\beta$ the common missing words are $5,10,21$, each fixed. On $I$ only the third sector projects to zero. Modulo affine functions $H_3=B_4$ and $\beta H_3=B_5$, since $H_3-g_3$ is four times the indicator of the negative set of $g_3$. Thus when both projections vanish the two nonnegative sector coefficients can be chosen independently, together with the three common point coefficients. In the other sectors the projected directions are distinct and invariant. The corresponding coefficients agree. The affine difference is unique since $\rank\Phi_I=6$. For unit sector coefficient this difference is $u_1-u_3$ in sector $1$ and zero in sectors $2,4$. Substitution on the exclusive words forces the additional term of $B_6$ and no further terms. The involution exchanges $B_4,B_5$ and fixes all other classes.

Each list has rank seven modulo affine functions. Its positive kernel is generated respectively by $(1,1,1,1,1,1,1,1)$ and $(2,2,1,1,1,1,1,1)$, by substitution in $Q$. In either case the common source problem is thus a degree equation with eight rows. In particular any source identified by a nonidentity relabelling has at most eight settings.

\subsection{Enumeration in the intersections}\label{jointcount}

For completeness we describe a finite subdivision procedure that lists the fan rays in each indicated cone. The generators of any one cone are independent. Use their nonnegative coordinates and start with its coordinate rays. For a current region with extreme generators $v_i$, form the height corresponding to their sum. For each maximal lower cell of this height, fix a row basis and interpolate a plane on that basis. Every residual at a word is a linear form in the coordinates of the region.

If some residual is negative at a generator, it is positive at another, since their sum has nonnegative residual. Cut the region into its two closed parts along the zero hyperplane. The new extreme rays are found on the two-dimensional faces crossing the cut, as in \sect{fivecase}. Recurse on both parts. There are finitely many basis residuals and no cut can recur on a branch. If all residuals are nonnegative at every generator, contacts of the sum hold throughout the region, since the corresponding residuals sum to zero. The region is then contained in one secondary cone. A fan ray meeting it is extreme in that cone and hence in the region. Testing the resulting rays by the contact equations and discarding repetitions is therefore exhaustive. It suffices to use the contact equations in the current span with zero coordinates fixed, since each initial cone is an intersection of unions of fan cones. Equivalently one can require rank $32-6-1=25$ of the contact equations on unrestricted heights.

For $\alpha$ the four cones yield $75,20,9,28$ rays and their union has $117$. For $\beta$ the corresponding counts are $17,19,12,10$ and $46$. To count positive independent representations of the two degree vectors, separate four disjoint groups of columns. In the $A$ list use the groups having a positive coordinate in positions $5,6,7,8$, respectively. In the $B$ list use the sum of positions $4,5$ for the first group and positions $6,7,8$ for the others. No column meets two groups. Normalize each grouped column so that its entry in the chosen row equals the demand in that row. Its coefficient now represents a fraction of that demand.

Choose the first positive column of each group in any fixed order. The four group equations express their coefficients as one minus the sum of the remaining coefficients in their respective groups. This leaves four equations. Each further grouped column contributes its difference from the chosen column, and ungrouped columns enter unchanged. Enumerate all subsets of at most four further columns. Keep precisely the independent systems with a solution satisfying all four equations and strict positivity of every selected coefficient, including the four eliminated ones. This counts each support once. The involution fixes a vertex if and only if it preserves the support, since the weights on an independent support are unique.

\[
\begin{array}{c|r|rrrrr|r}
 & &\multicolumn{5}{c|}{\text{number of settings}}&\\[-2pt]
 & &4&5&6&7&8&\text{total}\\\hline
 \alpha&\text{all}&141&1055&16878&493008&19101768&19612850\\
       &\text{fixed}&51&257&2360&29038&117310&149016\\
 \beta &\text{all}&78&506&2248&16254&60444&79530\\
       &\text{fixed}&78&308&1534&11188&16970&30078
\end{array}
\]
The number of identifications is consequently
\[
 \frac{19\,612\,850-149\,016}{2}+
 \frac{79\,530-30\,078}{2}=9\,756\,643.
\]
Every twelve-setting source counted in \sect{triples} is outside these intersections. Adding their disjoint contributions gives both inequalities in \Th{bigsource}.

\paragraph{Reproducibility.}
The supplementary files in \texttt{anc} contain the integer grids, intersection rays and exact enumeration procedures. The grid and character calculations are in \texttt{sector\_grid.py} and \texttt{triple\_bound.py}. The tests of the cube permutations and the subdivision procedure are in \texttt{intersections.py}. The independent-column enumeration uses checked integer arithmetic in \texttt{orbits/Count.cs}. Reversing the order within each group gives the same counts. The four-block calculation is in \texttt{four\_blocks.py}. The two enumerations of the matching face are in \texttt{source\_packing.py} and \texttt{independent/packing\_by\_cycles.py}.

\clearpage
\phantomsection

\end{document}